\documentclass{fundam}

\publyear{22}
\papernumber{2102}
\volume{185}
\issue{1}

\usepackage{macros}
\usepackage{import}
\usepackage[subpreambles=true]{standalone}
\usepackage{url} 
\usepackage{hyperref}
\usepackage{cleveref} 
\usepackage[ruled,lined]{algorithm2e}
\usepackage{graphicx} 
\usepackage{tikz}
\usetikzlibrary{automata, positioning, arrows}

\newtheorem{notation}[definition]{Notation}
\newtheorem{observation}[definition]{Observation}

\begin{document}

\title{Thin Coalgebras}
\address{26 Richmond Street, Glasgow, G1 1XH, UK}

\author{Anton Chernev\\
University of Groningen, Netherlands \\ 
a.d.chernev{@}gmail.com
\and Corina C\^{i}rstea
\\
University of Southampton, United Kingdom \\ 
cc2{@}ecs.soton.ac.uk
\and Helle~Hvid Hansen
\\ 
University of Groningen, Netherlands \\ 
h.h.hansen{@}rug.nl
\and Clemens Kupke
\\
University of Strathclyde, United Kingdom \\ 
clemens.kupke{@}strath.ac.uk} 

\maketitle

\runninghead{A. Chernev et al.}{Thin Coalgebras}

\begin{abstract}
    Coalgebras for analytic functors uniformly model graph-like systems where the successors of a state may admit certain symmetries. Examples of successor structure include ordered tuples, cyclic lists and multisets. Motivated by goals in automata-based verification and results on thin trees, we introduce thin coalgebras as those coalgebras with only countably many infinite paths from each state. Our main result is an inductive characterisation of thinness via an initial algebra. To this end, we develop a syntax for thin behaviours and capture with a single equation when two terms represent the same thin behaviour. Finally, for the special case of polynomial functors, we retrieve from our syntax the notion of Cantor-Bendixson rank of a thin tree.
\end{abstract}


\section{Introduction}

\paragraph*{Background and Motivation}
Coalgebra allows for modelling and reasoning about a wide variety of state-based systems (see, e.g., \cite{Rutten:UniversalCoalgebra}). The framework uniformly captures different types of structures: finite words, infinite words, finite and infinite trees of various signatures. This has led to the development of automata-based verification techniques~\cite{CirsteaShimizuHasuo:ParityAutomataForLTLs} parametric in the system type. Recent work in this direction \cite{CirsteaKupke:MeasureTheoreticSemanticsForQuantitativeParityAutomata} has shown that automata-based verification of quantitative properties smoothly generalises to a large class of coalgebraic models, provided that the automata used to capture correctness properties are assumed to be unambiguous. However, for many coalgebra types, e.g., infinite trees, there are regular languages of coalgebras that are not accepted by an unambiguous automaton. That is, unambiguous automata are strictly less expressive than arbitrary nondeterministic automata over coalgebras. One way to regain expressive power of unambiguous automata over trees is to restrict the input to \emph{thin trees}. These are infinite trees with only countably many infinite branches, or equivalently, trees that do not have the full binary tree as a minor.
In 
\cite{Skrzypczak:2016,BojanczykEtAl2016:RegularLanguagesOfThinTrees},
the authors show that every regular language of thin trees is accepted by an unambiguous automaton. This theorem relies on the fact that thin trees have a well-understood inductive structure that facilitates a convenient algebraic characterisation via the so called \emph{thin algebras}.

\paragraph*{Aim}
We are driven by the aim of identifying a class of coalgebras that retain the desirable properties of thin trees and facilitate richer, coalgebraic verification techniques. Thus we ask the question: 
\emph{To what extent can results for thin trees be generalised to structures beyond trees, using coalgebra?}

To answer this question, we must find a sweet spot between a high level of generality for the types of structures we consider, and ensuring that key properties such as
admitting an inductive structure
(crucial for retaining the tractability of thin trees)
are maintained. From a modelling perspective, we are interested in structures that describe executions of a state-based system: these include words and trees,
but also graph-like structures where successor states are organised according to some abstract data type. Examples of this are structures where the successors of each state are partially ordered, e.g., the execution trace of a server spawning multiple subprocesses, partially ordered by priority.

\paragraph*{Contributions}
In this paper, we define and study \emph{thin coalgebras for analytic functors}.
We summarise our main contributions:
\begin{itemize}[wide]
    \item We identify analytic functors~\cite{Joyal:FoncteursAnalytiques} (see also \cite{Hasegawa:AnalyticFunctors}) as a suitable restriction on coalgebra types for which a theory of thin structures can be developed.
    An analytic functor $F$ specifies a type of successor structure that may admit certain symmetries; that is, elements of $F(X)$ are invariant under certain permutations.
    At one extreme are polynomial functors, which describe structures where there are no symmetries between the successors of a state, such as ordered trees. 
    At the other extreme is the bag functor, where successors admit all possible symmetries, e.g., in unordered trees.
    In between, one finds, for instance,
    the type of cyclic lists (successors are invariant under shifts), or the type of posets (successors are partially ordered, as in the  server example above).
    Coalgebras for analytic functors thus capture a wide variety of graph-like structures.
    At the same time, they support a generic notion of an \emph{infinite path} 
    (generalising the notion of an infinite branch in a tree) 
    and crucially, the number of infinite paths is invariant under coalgebra morphisms.
    \item For an analytic functor $F$, we define a notion of a thin state in an $F$-coalgebra.
    A state is \emph{thin} if there are at most countably many infinite paths from it, and a coalgebra is thin if all its states are thin.
    This yields a notion of \emph{thin behaviour} as a thin state in the final coalgebra.
    Thin coalgebras generalise thin trees in two ways: on the one hand, they allow for more general transition types (thin trees are coalgebras for polynomial functors); on the other hand, they may contain cycles, leading to more efficient representations (e.g., a finite representation of regular trees). We provide a criterion for when a finite coalgebra is thin which can be verified in linear time (\propref{prop:thin-cycles}).
    \item We show that the inductive structure of thin trees generalises to thin coalgebras. To this end, we define a syntax of \emph{thin terms} for thin behaviours.
    Given an analytic functor $F$, the syntax is given by two operations: an operation for constructing a new node by specifying its children and an operation for constructing an infinite path from infinitely many contexts. Here the type of contexts is given by the \emph{functor derivative} $F'$~\cite{AbbottEtAl:DifferentiatingDataStructures}, a notion used in foundations of programming languages. Formally, the syntax is constructed as an initial algebra for the functor $F + G$, where $F$ corresponds to the first operation and $G \coloneqq F'(-)^\omega$ corresponds to the second operation.
    We equip thin terms with equivalent operational and denotational semantics $\interpr-$, mapping thin terms to behaviours in the final $F$-coalgebra. We show that a behaviour is thin precisely when it is represented by some thin term (\thmref{thm:thinIFFrepresentable}). Furthermore, we axiomatise with a single \emph{coherence equation} when two thin terms have the same semantics (Soundness, \thmref{thm:soundnessOfQuot} and Completeness, \thmref{thm:completeness}). As a consequence, we obtain our inductive characterisation of thinness: thin behaviours form an initial coherent $(F+G)$-algebra (\corref{cor:thinImageAndQuotientIsomorphic}).

    \item In order to prove the above results, we identify a key tool for reasoning about thin behaviours, called \emph{normal thin terms}. Intuitively, these are thin terms of least nesting depth. The crucial property is that every thin behaviour has a unique normal representative (Existence, \thmref{thm:existenceOfNormalTerms}, and Uniqueness, \thmref{thm:uniquenessOfNormalTerms}). Hence we can measure the complexity of a thin behaviour by the nesting depth, or \emph{rank}, of its normal representative. This allows us to prove properties of thin behaviours by induction on their rank, in analogy with the \emph{Cantor-Bendixson rank}~\cite{kechris:descriptiveSetTheory} for thin trees. Moreover, for polynomial functors $F$, we establish a connection between the Cantor-Bendixson rank of a thin tree and the rank of its normal representative (\corref{cor:ranks}).
\end{itemize}

\paragraph*{Related Work}

We briefly discuss how our results relate to similar results for thin trees.
Thin trees have mostly been studied in the setting of 
ordered trees \cite{Idziaszek:PhD,BojanczykEtAl2013:RegularLanguagesOfThinTrees,BilkowskiSkrzypczak2013:UnambiguityAndUniformisation,BojanczykEtAl2016:RegularLanguagesOfThinTrees,Skrzypczak:2016} (more recently, \cite{LehtinenLohte2025} considered an unordered variant). 
As already mentioned, thin coalgebras for analytic functors are a strict generalisation of thin trees as they allow for
a wide range of successor types (the type of trees is a special case), as well as cyclic representations of structures.
We also note that the generated behaviour of a state cannot, in general, be seen as a tree due to the symmetries in the successor structure. A behaviour could be represented as some equivalence class of trees, but that is cumbersome to work with.

Thin trees are characterised algebraically via thin algebras \cite{BojanczykEtAl2013:RegularLanguagesOfThinTrees,Skrzypczak:2016},
which are two-sorted generalisations of $\omega$-semigroups and Wilke algebras, with one sort for trees and the other for contexts of arbitrary depth. 
Our coherent $(F+G)$-algebras have only one sort (for behaviours) and 
use only contexts of depth $1$, modelled by the functor derivative. 
This one-step structure is the basis for the coalgebraic semantics and the axiomatisation with a single equation, which generalises the $\omega$-semigroup coherence axiom. 

The terms of our syntax show some similarities with the notion of a skeleton for thin trees.
For example, a tree is thin if and only if it has a skeleton. However, there are also notable differences.
A skeleton of a tree is a subset of vertices (that satisfies certain conditions) which has no internal structure,
whereas our terms are defined uniformly in the functor $F$ and admit algebraic structure, arising from the $F$ and $G$ operations.
Moreover, every tree skeleton necessarily requires certain arbitrary choices,
whereas our syntax has canonically defined normal terms.

Finally, we mention related work on analytic functors as a basis for specifying \emph{abstract data types} \cite{AbbottEtAl2004:QuotientDatatypes,CaretteUszkay:SpeciesMakingAnalyticFunctorsPractical}.
In this context, coalgebras for analytic functors provide semantics for coinductive types, so our inductive characterisation of thin coalgebras can be interpreted as: thin $F$-behaviours are an inductive subtype of the coinductive type of all $F$-behaviours (assuming that the type system supports streams).


\section{Preliminaries}
\label{sec:prelims}

In this section, we briefly recall the basic definitions of algebras, coalgebras and analytic functors.

\subsection{Categories, algebras, coalgebras}
\label{ssec:cats-alg-coalg}

We assume familiarity with basic category theory, 
see e.g.~\cite{Awodey:CategoryTheory,AdaHerStr:JoyOfCats,MacLane_1971}
We denote with $\Set$ the category of sets and functions.
Given sets $X, Y \in \Set$, we write $Y^X$ for the set of functions $\phi: X \to Y$. We write $X + Y$ for the coproduct of $X$ and $Y$, and let $\inj[X+Y]{1}: X \to X+Y$ and $\inj[X+Y]{2}: Y \to X+Y$ denote the coproduct injections. For coproducts over an arbitrary index set $I$, we write $\bigsqcup_{i \in I}X_i$ and let $(i, x)$ with $i \in I$ and $x \in X_i$ denote an arbitrary element of the coproduct.

Let $F$ be a $\Set$-endofunctor, i.e., $F\colon \Set \to\Set$. 
An \emph{$F$-algebra} is a pair $(C, \gamma)$ where $C$ is a set and $\gamma: F(C) \to C$ is a function, called the \emph{algebra structure}. A morphism between two $F$-algebras $(C,\gamma)$ and $(D,\delta)$ is a map $f: C \to D$ such that $f \circ \gamma = \delta \circ Ff$. The category of $F$-algebras and $F$-algebra morphisms is denoted by $\Alg(F)$. An \emph{initial $F$-algebra} is an $F$-algebra $(A,\alpha)$ such that for all $F$-algebras $(C,\gamma)$ there is a unique $F$-algebra morphism $\ev \colon (A,\alpha) \to (C,\gamma)$. The algebra structure of an initial $F$-algebra is an isomorphism. An initial algebra can be seen as an algebra of terms and the initial morphism $\ev$ evaluates terms in $(C,\gamma)$.

The dual notion of algebra is \emph{coalgebra} \cite{Rutten:UniversalCoalgebra}.
An \emph{$F$-coalgebra} is a pair $(X,\xi)$ where $X$ is a set and $\xi: X \to F(X)$ is a function, called the \emph{coalgebra structure}. A morphism between two $F$-coalgebras $(X,\xi)$ and $(Y,\delta)$ is a map $f: X \to Y$ such that $Ff \circ \xi = \delta \circ f$. A \emph{final $F$-coalgebra} is an $F$-coalgebra $(Z,\zeta)$ such that for all $F$-coalgebras $(X,\xi)$ there is a unique $F$-coalgebra morphism $\beh \colon (X,\xi) \to (Z,\zeta)$. The final coalgebra structure $\zeta$ is again an isomorphism. $F$-coalgebras can be seen as state-based systems, and a final $F$-coalgebra can then be seen as a domain of abstract, observable \emph{behaviours}. The final morphism $\beh$ maps a state to its behaviour.
A final $F$-coalgebra gives rise to a coinduction principle. To this end, we define the notion of $F$-bisimulation (for $\Set$-functors $F$).
Let $(X_1,\xi_1)$ and $(X_2,\xi_2)$ be $F$-coalgebras. A relation $R \subseteq X_1 \times X_2$ is an \emph{$F$-bisimulation} if there exists a coalgebra structure $\rho \colon R \to F(R)$ such that the projection maps $\pi_i \colon R \to X_i$, $i\in\{1,2\}$, are $F$-coalgebra morphisms. We say that $x_1 \in X_1$ and $x_2 \in X_2$ are \emph{$F$-bisimilar} if there exists an $F$-bisimulation $R$ with $\tup{x_1,x_2} \in R$. $F$-bisimilar states have the same behaviour. Hence exhibiting a bisimulation relation gives us a method for proving equality in a final coalgebra.

\begin{theorem}[$F$-coinduction]\label{thm:F-coinduction}
Let $(Z,\zeta)$ be a final $F$-coalgebra. 
If $R \subseteq Z \times Z$ is a bisimulation on $(Z,\zeta)$ 
then for all $z_1, z_2 \in Z$, if $\tup{z_1,z_2} \in R$ then $z_1=z_2$.  
\end{theorem}

A classic example of a final coalgebra, which will also be used in this paper, is given by the set of streams over some set $A$.
\begin{example}[Stream coinduction]\label{ex:stream-coind}
Let $F(X) = A \times X$. An $F$-coalgebra $\xi = \tup{o,t} \colon X \to A \times X$ can be seen as a deterministic transition system where each state $x \in X$ is labeled with an output value $o(x) \in A$ and the unique next state is given by $t(x) \in X$. The set $A^\omega$ of streams over $A$ is a final $F$-coalgebra with coalgebra structure given by the head and tail maps $\tup{\head,\tail} : A^\omega \to A \times A^\omega$.
For this functor, $F$-bisimilarity is  often referred to as \emph{stream bisimilarity} and it instantiates as follows.
Let $(X_1,\tup{o_1,t_1})$ and $(X_2,\tup{o_2,t_2})$ be $F$-coalgebras.
A relation $R \subseteq X_1 \times X_2$ is a \emph{stream bisimulation} if for all $\tup{x_1,x_2} \in R$, we have $o_1(x_1)=o_2(x_2)$ and $\tup{t_1(x_1),t_2(x_2)} \in R$. The \emph{stream coinduction} principle then says that for all streams $\sigma,\tau \in A^\omega$, 
to prove $\sigma=\tau$ it suffices to exhibit a stream bisimulation $R$ on $(A^\omega, \tup{\head,\tail})$ such that $\tup{\sigma, \tau} \in R$.
\end{example}

We will work with the factorisation system $(\cal E,\cal M)$ for the category $\Set$, where $\cal E$ consists of all epis and $\cal M$ consists of all monos. In $\Set$, these are precisely the surjective and injective functions, respectively.
This yields a factorisation system for the category $\Alg(F)$ consisting of the surjective and injective morphisms
(since all $\Set$-functors preserve epis), see e.g.~\cite{wissmann:MinimalityNotionsViaFactorizationSystems}.
Given an $F$-algebra morphism $f: (C, \gamma) \to (D,\delta)$ and its factorisation
\begin{tikzcd}
	{(C,\gamma)} & {(E,\epsilon)} & {(D,\delta)}
	\arrow["e", two heads, from=1-1, to=1-2]
	\arrow["m", tail, from=1-2, to=1-3]
\end{tikzcd}, we have that $(E,\epsilon)$ is isomorphic to the subalgebra of $(D, \delta)$ with carrier $\Im(f)$.

\subsection{Analytic functors and their derivatives}
\label{ssec:analytic-fctrs}

In this paper,
we work with coalgebras for \textit{analytic functors} \cite{Joyal:FoncteursAnalytiques} (see also \cite{Hasegawa:AnalyticFunctors}). Analytic functors were introduced in the context of enumerative combinatorics to give a foundation to generating functions. In computer science, they serve as a formalisation of data types with symmetries~\cite{Yorgey2010:SpeciesAndFunctorsAndTypes}, i.e., data types whose elements are invariant under certain permutations. 
Before giving the definition of analytic functors, we recall basics of \textit{permutation groups}. Given a set $U$, let $\Sym(U)$ denote the group of permutations over $U$, i.e., bijections $\sigma \colon U \to U$. Subgroups of $\Sym(U)$ are called \emph{permutation groups}. Permutation groups over $U$ have the following \emph{(left) group action} on functions with domain $U$. Given sets $U, X$ and a subgroup $H \leq \Sym(U)$, $H$ acts on $X^U$ by $\sigma \cdot \phi \coloneqq \phi \circ \sigma^{-1}$, for $\sigma \in H, \phi \in X^U$. Under this action, each element $\phi \in X^U$ has an \emph{orbit} defined as:
\begin{equation*}
    [\phi]_H \coloneqq \{ \psi \in X^U \mid \exists \sigma \in H \colon \psi = \sigma \cdot \phi \}.
\end{equation*}
This is the collection of elements obtained from $\phi$ by applying the action. We write $X^U / H$ for the set of orbits under the action of $H$ on $X^U$. Note that orbits are the equivalence classes of the equivalence relation where $\phi$ and $\psi$ are related if $\psi = \sigma \cdot \phi$ for some $\sigma \in H$.

\begin{definition}[Analytic functor {\cite{Joyal:FoncteursAnalytiques}}]
    An \emph{analytic functor} is a functor $F \colon \Set \to \Set$ of the form:
    \begin{equation*}
        F(X) = \bigsqcup_{i \in I} X^{U_i} / H_i, \quad F(f)([\phi]_{H_i}) = [f \circ \phi]_{H_i},
    \end{equation*}
    where, for every $i \in I$, $U_i$ is finite and $H_i \leq \Sym(U_i)$. We write elements of $F(X)$ as $(i, [\phi]_H)$ where $i \in I$ and $\phi \colon U_i \to X$.
\end{definition}

In the above definition, $F(f)$ is well-defined, because if $[\psi]_H = [\phi]_H$, witnessed by $\sigma \in H$, then $[f \circ \phi]_H = [f \circ \psi]_H$, witnessed by $\sigma$. That is, if $\psi = \sigma \cdot \phi$, then $f \circ \psi = \sigma \cdot (f \circ \phi)$.

It will simplify our presentation to work with functors $F$ that are inclusion
preserving, i.e., we will assume that $F$ maps an inclusion $\iota: X \to Y$ (witnessing that $X \subseteq Y$) to the inclusion $F (\iota): F (X) \to F(Y)$, which means, in particular, that $F(X) \subseteq F(Y)$. All analytic functors are inclusion preserving if we identity functions $f \in X^U$ with their graph. In this way $X \subseteq Y$ implies $X^U \subseteq Y^U$ for arbitrary sets $X,Y$ and $U$ with $X \subseteq Y$. Similarly, with this approach we have
$X^U / H \subseteq Y^U / H$ for $H \leq Sym(U)$ as each equivalence class will only contain functions that have the same range.

\begin{example}[Polynomial functor, $F$-trees]
\label{ex:polyn-functors}
    By requiring all groups $H_i$ in the definition of an analytic functor to be the trivial group, one obtains the class of polynomial functors. Indeed, $H_i$ contains only the identity permutation, so the orbits of the action are singleton sets and hence $X^{U_i} / H_i \cong X^{U_i}$. A polynomial functor thus corresponds to an algebraic signature $I$ where $i \in I$ is an operation symbol of arity $n_i = |U_i|$. 
    Behaviours for a polynomial functor $F$, i.e., elements of the final $F$-coalgebra, can be seen as ranked, ordered trees, called \emph{$F$-trees} \cite{AdamekPorst:OnTreeCoalgebras}. An $F$-tree $t$ consists of a root, labelled by some $i \in I$, and $n_i$-many immediate subtrees $t_0, \dotsc, t_{n_i-1}$. The final coalgebra structure maps $t$ to $(i, \phi)$, where $\phi(j) = t_j$ for all $0 \leq j < n_i$. We discuss $F$-trees further in \Cref{sec:CBrankVsNormalTerms}.
\end{example}

\begin{example}
\label{ex:polynomialFunctor}
    As a concrete example of a polynomial functor, consider $F(X) \coloneqq X + X^2$, i.e., $F$ corresponds to a signature with a unary operation symbol $\op_1$ and a binary operation symbol $\op_2$.
    In an $F$-tree, a node labelled with $\op_1$ has one child, and a node labelled with $\op_2$ has two children.
\end{example}

\begin{example}
    The \emph{bag functor} $\Bag (X) \coloneqq \bigsqcup_{n\in\omega}X^{n} / \Sym(n)$ is a well-known example of an analytic functor. An element $\bar x = (n, [\phi]) \in \Bag(X)$ can be identified with a multiset of cardinality $n$. We thus sometimes use the notation $\bar x = \{ \phi(0), \dotsc, \phi(n-1) \}_m$. If $x \in U_i$, the value $|\phi^{-1}(\{x\})|$ is the \emph{multiplicity} of $x$. Behaviours for the bag functor can be seen as unordered, ranked trees where each edge is labelled by a multiplicity and the order of successors does not matter.
\end{example}

\begin{example}
    Polynomial functors and the bag functor can be seen as two extremes, with the former performing no quotienting and the latter performing complete quotienting. An example of a functor in between is the type of cyclic lists, i.e., lists without a fixed initial index. This functor  can be written as $\mathcal{C}(X) = \bigsqcup_{n\in\omega}X^{n} / H_n$, where $H_n$ is generated by the permutation $\sigma_n(i) \coloneqq i + 1 \: (\text{mod } n)$. This permutation shifts lists to the right, so lists that are shifts of each other are indistinguishable.
\end{example}

\begin{example}
    An arbitrary finite preorder $(P, \leq)$ can be represented as an analytic functor $F(X) = X^{|P|} / H$ where $H$ is the permutation group of symmetries of $(P, \leq)$. That is, $H$ includes all permutations $\sigma$ such that $p_1 \leq p_2$ if and only if $\sigma(p_1) \leq \sigma(p_2)$. 
    For instance, for the preorder 
    where $P=\{x,y,z\}$ and $x \leq y$ and $x \leq z$ (together with the refexive pairs),
    the group $H$ contains the trivial permutation and the permutation that swaps $y$ and $z$.
\end{example}

For the purpose of defining algebraic structures for thin coalgebras, similar to thin algebras for thin trees \cite{BojanczykEtAl2016:RegularLanguagesOfThinTrees},
we need the notion of a context. For the instance of trees, a context can be seen as a tree in which one leaf is replaced by a hole.
Here it will suffice to define the contexts of depth $1$, i.e., contexts where the hole is located at a child of the root. Given an analytic functor $F$, the \emph{functor derivative}~\cite{Joyal1981:UneTheorieCombinatoireDesSeriesFormelles,AbbottEtAl:DifferentiatingDataStructures} $F'$ captures the type of one-hole contexts of depth $1$ over $F$.
Informally, elements of $F'(X)$ are elements of $F(X)$ where one piece of data is missing. To make this precise, 
we extend the action of a permutation group to the set $\bigsqcup_{u \in U} X^{U \setminus \{u\}}$. Its elements are of the form $(u, \phi \colon U \setminus \{ u \} \to X)$ and represent partial functions that are undefined at precisely one element $u$. Given $\sigma \in H \leq \Sym(U)$, $u \in U$ and $\phi: U \setminus \{u\} \to X$, we define $\sigma \cdot (u, \phi) \coloneqq (\sigma(u), \phi \circ (\sigma^{-1}|_{U \setminus \{\sigma(u)\}}))$. We write an orbit of this action as $[u, \phi]_H$, for $(u, \phi) \in \bigsqcup_{u \in U}X^{U \setminus \{u\}}$.

\begin{definition}[Functor derivative] 
Given an analytic functor $F = \bigsqcup_{i \in I} (-)^{U_i}/H_i$, define its \emph{functor derivative} $F' \colon \Set \to \Set$ with:
    \begin{equation*}
        F'(X) = \bigsqcup_{i \in I}\Big(\bigsqcup_{u \in U_i}X^{U_i \setminus \{u\}}\Big) / H_i.
    \end{equation*}
    Elements of $F'(X)$, called \emph{($F$-)contexts}, are pairs $(i, [u,\phi]_{H_i})$, where $i \in I$, $u \in U_i$, $\phi \colon U_i \setminus \{u\} \to X$.
\end{definition}

\begin{notation}
    Given a set $X$, we usually write $x \in X$ for elements of $X$, $\bar x \in F(X)$ for elements of $F(X)$ and $\bar x' \in F'(X)$ for $F$-contexts.
\end{notation}

Somewhat remarkably, the functor derivative of a polynomial functor has the same shape as the standard derivative of a polynomial function.

\begin{example}
\label{ex:polynomialFunctorDerivative}
    For the polynomial functor $F(X) \coloneqq X^2 + X$ (\exref{ex:polynomialFunctor}), its derivative is $F'(X) = X^1 + X^1 + X^0 \cong 2 \times X + 1$.
    An $F$-context represents
    either a vertex with two children, one of which is a hole, or a vertex with a hole as its only child. In the former case, the index of the hole is given by an element of $2 = \{ 0, 1 \}$.
\end{example}

\begin{example}
    For the bag functor $\Bag$, we have $\Bag' \cong \Bag$, because a one-hole bag of size $n$ is simply a bag of size $n - 1$.
\end{example}

Given a context $\bar x' \in F'(X)$ and an element of $x \in X$, one can plug $x$ into $\bar x'$, thus obtaining an element of $F(X)$. Formally, we define the \emph{plug-in} natural transformation 
$\trig \colon F' \times \Id \Rightarrow F$ by:
\begin{equation*}
    \trig_X((i, [u,\phi]_{H_i}), x) \coloneqq (i, [\phi \cup \{ \langle u, x \rangle \}]_{H_i}).
\end{equation*}
In words, the plug-in $\trig_X$ chooses a representative $(u, \phi)$, extends the function $\phi$ by assigning to the hole $u$ a new element $x$, then quotients the result by $H_i$. The definition is independent of the representative $(u, \phi)$ of $[u, \phi]_{H_i}$.

The elementary properties of the plug-in operation are expressed in \propref{prop:elemPropertiesOfDerivative} below. 
These properties make use of the notion of \emph{base} for an endofunctor $F$.
Before introducing the base we list  
two additional nice properties of analytic functors. Every analytic functor $F$
preserves filtered colimits and arbitrary weak pullbacks \cite[Theorem~1.6]{Hasegawa:AnalyticFunctors}.
Preservation of filtered colimits means that $F$ is $\omega$-accessible aka finitary.
Hence the initial $F$-algebra and the final $F$-coalgebra exist (see \cite[Theorem~6.10]{AdamekMiliusMoss2018:FixedPointsOfFunctors} and also \cite{Worrell2005:FinalSeq}).
Weak pullback preservation implies that
all analytic functors preserve intersections, cf.~\cite[Lemma C.3.17]{adamek_milius_moss2025}.
\begin{fact}\label{fact:finintersect}
  Let $F: \Set \to \Set$ be an inclusion preserving and weak pullback preserving functor. Then $F$ preserves arbitrary finite intersections, i.e., for any finite collection of sets $\{U_1,\dots,U_n\}$ we have
  \[ F\Big(\bigcap_{1\leq i \leq n} U_i\Big) = \bigcap_{1\leq i \leq n} F U_i .\]
\end{fact}
Note that in the above fact, preservation of inclusions is only needed for simplifying the statement of what it means to be intersection preserving - without the assumption one would need to formulate intersections as certain pullback diagrams first, which would add no value to this paper. We will need Fact~\ref{fact:finintersect} when defining the notion of base which is in turn needed to define the notion of a successor of a coalgebra state.

\begin{definition}[Base]
  Let $F : \Set \to \Set$ be an inclusion preserving,  finitary and  weak pullback preserving functor.
  For $X \in \Set$, the \emph{base of $y \in F(X)$} is given by $\Base_F(y) \coloneqq \bigcap_{X' \subseteq X, y \in F X'}X'$. In particular, $\Base_F(y) \subseteq X$.
\end{definition}

We will use two well-known key properties of the base of an analytic functor. To help the reader we provide a simple proof argument for the first property.
\begin{fact}
  Let $F : \Set \to \Set$ be an analytic functor, let $X \in \Set$ and $y \in X$. The set $\Base_F(y) \subseteq X$
  is the smallest set $Y$ such that $y \in F Y$. 
\end{fact}
\begin{proof}
  As $F$ is finitary, there exists a finite set $Y$ such set
  $y \in F Y$. Therefore
  \begin{align*}
    \bigcap_{X' \subseteq X, y \in F X'}X'& =  \bigcap_{X' \subseteq X, y \in F X'}X'\cap Y = \bigcap_{X' \in \mathcal{F}} X' 
  \end{align*}
  for some suitable {\em finite} collection of sets $\mathcal{F} \subseteq
  \{X' \subseteq X, y \in F X'\}$. Consequently we have
  \[ F(\bigcap_{X' \subseteq X, y \in F X'}X') = F (\bigcap_{X' \in \mathcal{F}}X') = \bigcap_{X' \in \mathcal{F}} F X' \]
  where the last equation is a consequence of Fact~\ref{fact:finintersect} and the fact that any analytic set functor is
  inclusion preserving, finitary and weak pullback preserving.
  Therefore $y \in F \Base_F(y)$ as required and $\Base_F(y)$ is by definition the smallest set
  with that property.
\end{proof}

The second property we need is that $\Base$ is a natural transformation. The fact itself is well-known, the proof relies again on the fact
that every analytic functor is inclusion preserving, finitary and weak pullback preserving (cf. e.g.~\cite[Prop.~2.14(2)]{kukuve}).

\begin{fact}
  Let $F : \Set \to \Set$ be an analytic functor and let $\powerset$ be the covariant power set functor. Then
  $\Base_F: F \to \powerset$ is a natural transformation.
\end{fact}

Under the assumption that $F$ is analytic,
the definition of base instantiates to $\Base_F(i,[\phi]_{H_i}) = \Im(\phi)$ for $i \in I$ and $\phi \in X^{U_i}$. Similarly, $\Base_{F'}(i,[u,\phi]_{H_i}) = \Im(\phi)$ for every context $(i,[u,\phi]_{H_i})$. Hence bases for $F$ and $F'$ are finite.

\begin{proposition}
\label{prop:elemPropertiesOfDerivative}
    Let $F$ be an analytic functor and $X$ be a set.
    \begin{enumerate}[label=(\roman*)]
        \item\label{item:baseOfPlugin} If $x \in X$, $\bar x' \in F'(X)$, then $\Base_F(\trig_X(\bar x', x)) = \Base_{F'}(\bar x') \cup \{ x \}$.
        \item\label{item:existenceForPlugin} If $\bar x \in F(X)$ and $x \in \Base_F(\bar x)$, then there exists $\bar x' \in F'(X)$ with $\trig_X(\bar x', x) = \bar x$.
        \item\label{item:headInjectivityForPlugin} If $\bar x', \bar y' \in F'(X)$, $x \in X \setminus \Base_{F'}(\bar x')$ and $\trig_X(\bar x', x) = \trig_X(\bar y', x)$, then $\bar x' = \bar y'$.
    \end{enumerate}
\end{proposition}
\begin{proof}
    {(i).} Suppose $\bar x' = (i, [u, \phi]_{H_i})$ for some $i \in I$, $u \in U_i$, $\phi \colon U_i \setminus \{u\} \to X$ and let $\psi \coloneqq \phi \cup \{\langle u, x \rangle\}$. Then:
    \begin{equation*}
        \Base_F(\trig_X(\bar x', x)) = \Base_F(i, [\psi]_{H_i}) = \Im(\psi) = \Im(\phi) \cup \{ x \} = \Base_{F'}(\bar x') \cup \{ x \}.
    \end{equation*}

    {(ii).} Suppose $\bar x = (i, [\phi]_{H_i})$. The condition $x \in \Base(\bar x)$ means $x \in \Im(\phi)$. Let $u$ be any element in the non-empty set $\phi^{-1}(\{x\})$ and define $\psi =\phi \setminus \{ \langle u, x \rangle \}$. Then the context $\bar x' \coloneqq (i, [u, \psi]_{H_i})$ satisfies the condition $\trig_X(\bar x', x) = \bar x$.

    {(iii).} Suppose $\trig_X(\bar x', x) = \trig_X(\bar y', x) = (i, [\phi]_{H_i}) \in F(X)$. Then $\bar x' = (i, [u, \psi]_{H_i})$ for some $u \in U_i$ and $\psi \colon U_i \setminus \{ u \} \to X$ such that $\psi \cup \{\langle {u, x} \rangle \} = \phi$. Since $x \notin \Base_{F'}(\bar x') = \Im(\psi)$, it follows that $\phi^{-1}(\{x\}) = \{u\}$ and $\psi = \phi \setminus {\langle u,x \rangle }$,
    so $\bar x'$ is uniquely determined by $\phi$. Analogously, $\bar y'$ is uniquely determined by $\phi$, and thus $\bar x' = \bar y'$.
\end{proof}

For the remainder of this paper, we fix an analytic functor $F(X) = \bigsqcup_{i \in I} X^{U_i} / H_i$,
and we denote the final $F$-coalgebra with $(\Z,\z)$.


\section{Thin Coalgebras}
\label{sec:thin-coalgebras}

In this section, we introduce the central notion of the paper: thin coalgebras for analytic functors. We draw inspiration from the definition of thin trees and define thin coalgebras via infinite paths. This definition is combinatorial in nature and allows for graph-theoretic reasoning. We begin with a formal definition of paths in an $F$-coalgebra.

\begin{definition}
    Let $(X,\xi)$ be an $F$-coalgebra (for an analytic functor). Given $x, y \in X$ with $\xi(x) = (i, [\phi]_{H_i})$ and $y \in \Im(\phi)$, we say $y$ is a \emph{successor} of $x$ with \emph{multiplicity} $|\phi^{-1}(y)|$. We write:
    \begin{equation*}
        \Suc(x) \coloneqq \{ (y, k) \mid \text{$k \geq 0$ and $y$ is a successor of $x$ with multiplicity $l > k$} \}.
    \end{equation*}
\end{definition}

The notion of successor with multiplicity implicitly defines a directed multigraph on $X$, which we refer to as the \emph{successor-multigraph} of $(X,\xi)$. 
The next definition of infinite path through a coalgebra allows us to distinguish between different paths in the successor-multigraph.
\begin{definition}
    Let $(X, \xi)$ be an $F$-coalgebra and $x_0 \in X$. An \emph{infinite path} from $x_0$ is an infinite sequence $(x_0k_1x_1k_2x_2 \dotsc) \in (X \times \omega)^\omega$ where $(x_{i+1}, k_{i+1}) \in \Suc(x_i)$ for every $i\in \omega$. We write $\InfPath(x_0)$ for the set of infinite paths from $x_0$. A \emph{finite path} from $x_0$ to $x_n$ is a finite sequence $x_0k_1x_1 \dotsc k_nx_n \in X \times (\omega \times X)^n$ where $(x_{i+1}, k_{i+1}) \in \Suc(x_i)$ for every $i < n$.
\end{definition}

Hence (finite/infinite) paths refer to sequences of states with additional information to account for the different ways to transition from one state to another.
Note that it is important for the definition of path to be independent of the choices of representatives $\psi \in [\phi]_{H_i}$. 
Thus paths do not record positions $u \in U_i$, which are dependent on the choice of representative.

\begin{definition}[Thin coalgebra]
\label{def:thinCoalgebra}
    Let $(X, \xi)$ be an $F$-coalgebra. An element $x \in X$ is \emph{thin} if there are at most countably many infinite paths from $x$. The coalgebra $(X,\xi)$ is \emph{thin} if all its elements are thin.
\end{definition}

\begin{figure}[ht]
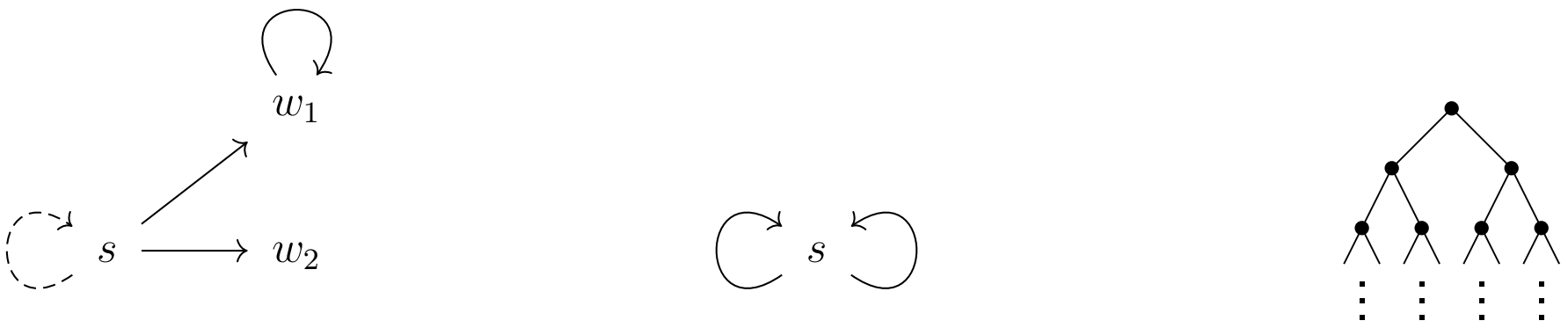

    \centering
    \begin{subfigure}[b]{0.30\textwidth}
        \centering
        \scalebox{0.8}{\import{tikz}{thin-coalgebra1.tex}}
        \caption{Thin}
        \label{fig:thinCoalgThin}
    \end{subfigure}
    \begin{subfigure}[b]{0.30\textwidth}
        \centering
        \scalebox{0.8}{\import{tikz}{thin-coalgebra2.tex}}
        \caption{Non-thin}
        \label{fig:thinCoalgNonThin}
    \end{subfigure}
    \begin{subfigure}[b]{0.30\textwidth}
        \centering
        \scalebox{0.9}{\sffamily
\large
\begin{tikzpicture}
    \filldraw (6, 9) circle (1.5pt);
    \filldraw (5.5, 8.5) circle (1.5pt);
    \filldraw (6.5, 8.5) circle (1.5pt);
    \filldraw (5.25, 8.) circle (1.5pt);
    \filldraw (5.75, 8.) circle (1.5pt);
    \filldraw (6.25, 8.) circle (1.5pt);
    \filldraw (6.75, 8.) circle (1.5pt);
    \draw (6, 9) -- (5.5, 8.5);
    \draw (6, 9) -- (6.5, 8.5);
    \draw (5.5, 8.5) -- (5.25, 8.0);
    \draw (5.5, 8.5) -- (5.75, 8.0);
    \draw (6.5, 8.5) -- (6.25, 8.0);
    \draw (6.5, 8.5) -- (6.75, 8.0);
    \draw (5.25, 8.0) -- (5.1, 7.7);
    \draw (5.25, 8.0) -- (5.4, 7.7);
    \draw (5.75, 8.0) -- (5.6, 7.7);
    \draw (5.75, 8.0) -- (5.9, 7.7);
    \draw (6.25, 8.0) -- (6.1, 7.7);
    \draw (6.25, 8.0) -- (6.4, 7.7);
    \draw (6.75, 8.0) -- (6.6, 7.7);
    \draw (6.75, 8.0) -- (6.9, 7.7);
    \node at (5.25, 7.5) {$\vdots$};
    \node at (5.75, 7.5) {$\vdots$};
    \node at (6.25, 7.5) {$\vdots$};
    \node at (6.75, 7.5) {$\vdots$};
\end{tikzpicture}}
        \caption{Non-thin}
        \label{fig:thinCoalgBinaryTree}
    \end{subfigure}
    \caption{Examples of thin and non-thin coalgebras}
    \label{fig:thinCoalg}
\end{figure}

\begin{example}
    Consider the analytic functor $F(X) = 1 + X + X^3 / H$, where $H$ is generated by $\sigma \in \Sym(3)$ with $\sigma(0) \coloneqq 0, \sigma(1) \coloneqq 2, \sigma(2) \coloneqq 1$. A state in an $F$-coalgebra has either no successors, one successor, or three unordered successors with one of them ``marked''.
    An example of a thin $F$-coalgebra is depicted in \Cref{fig:thinCoalgThin}. It represents the execution of a server process $s$ which, at every step, spawns two worker processes $w_1$ and $w_2$ and returns to itself. The marked successor, designated by a dashed arrow, is the server. An infinite path from $s$ is either equal to $s(0s)^\omega$ or of the form $s(0s)^n(0w_1)^\omega$. 
    Hence there are countably many of them and so $s$ is thin. The other states $w_1$ and $w_2$ are also thin, so the whole coalgebra is thin.
\end{example}

\begin{example}
    In \Cref{fig:thinCoalgNonThin} we see an example of a non-thin coalgebra for the bag functor $\Bag$. The transition at $s$ is a bag that contains two copies of $s$. For all infinite sequences $(k_n)_{n\in\omega} \in \{ 0, 1 \}^\omega$, we have that $s k_0 s k_1 s \dotsc$ is a distinct path. Hence there are uncountably many paths from $s$. This coalgebra is behaviourally equivalent to the full binary tree (\Cref{fig:thinCoalgBinaryTree}), the canonical example of a non-thin tree.
\end{example}

\begin{lemma}
    Let $(X, \xi)$ be an $F$-coalgebra and let $x \in X$ be a thin element
    of $X$. Then all elements $y \in \Suc(x)$ are also thin. 
    Consequently, 
    the coalgebra $(\thin{X},\thin{\xi})$ with $\thin{X} \subseteq X$ denoting the collection of thin elements of $X$ and $\thin{\xi}$ the restriction of $\xi$ to that set, is a well-defined subcoalgebra
    of $(X,\xi)$.
\end{lemma}
\begin{proof}
The lemma is a direct consequence of the definition of a thin element and of $\Suc(x)$.
\end{proof}
\begin{remark}
    The letter \emph{thorn} {\TH}, {\th} (capital and small, respectively) was present in several old Germanic alphabets, in particular, in Old English, and has survived in modern Icelandic. In Old English it denoted a voiced or voiceless dental fricative~\cite[Chapter~3]{Hogg:CambridgeHistoryOfEnglish}, e.g., the first sound in the word ``thin''. Eventually, it was replaced by the digraph ``th''.
    The intended pronunciation of the letter thorn is ``thin''.
  \end{remark}
  
The subcoalgebra $(\thin{\Z},\thin{\z})$ of $(\Z,\z)$ consisting of the thin elements of the final $F$-coalgebra will play a central role in the remainder of the paper. In order to see that this subcoalgebra is final among all thin $F$-coalgebras, we first show that thinness is preserved by coalgebra morphsims. This is implied by the following proposition which expresses that the number of infinite paths from a state is invariant under coalgebra morphisms.

\begin{proposition}
\label{prop:morphismsPreservePathCount}
    If $f \colon (X,\xi) \to (Y,\upsilon)$ is an $F$-coalgebra morphism then for all $x \in X$, $|\InfPath(x)| = |\InfPath(f(x))|$.
\end{proposition}
\begin{proof}
    It can be verified from the definition of analytic functors that if $x_0$ is a successor of $x$, then $f(x_0)$ is a successor of $f(x)$. Moreover, if $y_0$ is a successor of $f(x)$ with multiplicity $k$, and $x_1, \dotsc, x_n$ are all the successors of $x$ that get mapped to $y_0$ by $f$, then $k$ is the sum of the multiplicities of $x_1, \dotsc, x_n$. These properties together imply that there is a bijection between infinite paths from $x$ and infinite paths from $f(x)$.
\end{proof}

It follows from the last proposition that thin coalgebras are closed under $F$-morphic images. It is straightforward to verify that thin coalgebras are also closed under subcoalgebras and coproducts, therefore they form a covariety~\cite{Rutten:UniversalCoalgebra}.
This covariety is characterised by the coalgebra $(\thin \Z, \thin \z)$ which has the following universal property.

\begin{corollary}\label{cor:thinbeh}
    The $F$-coalgebra $(\thin\Z, \thin\z)$ is a final thin $F$-coalgebra. That is, for every thin $F$-coalgebra $(X, \xi)$, there exists a unique $F$-coalgebra morphism $\tbeh_{(X,\xi)}\colon (X,\xi) \to (\thin\Z, \thin\z)$.
  \end{corollary}
  \begin{proof}
    This is a direct consequence of the definition of $(\thin\Z, \thin\z)$ and
    Proposition~\ref{prop:morphismsPreservePathCount}.
  \end{proof}

\begin{example}
\label{ex:morphismPreservationFailure}
    Consider the finitary covariant power set functor $\finpowerset$ defined as $\finpowerset(X) \coloneqq \{ Y \subseteq X \mid \text{$Y$ is finite}\}$ and $\finpowerset(f)(Y) \coloneqq \{ f(y) \mid y \in Y \}$. Although this is a non-analytic functor, one could analogously define a path in a $\finpowerset$-coalgebra (note that all multiplicities would be $1$) and thin $\finpowerset$-coalgebras. There exists a $\finpowerset$-coalgebra morphism from the full binary tree (with uncountably many infinite paths) to a single reflexive point (with only a single infinite path). This shows that \propref{prop:morphismsPreservePathCount} fails for $\finpowerset$, hence thin $\finpowerset$-coalgebras would not form a covariety. This justifies excluding $\finpowerset$ from the scope of our definitions and indicates that analytic functors provide a good level of generality.
\end{example}

We finish the section with a description of finite thin coalgebras via \emph{cycles}. 

\begin{definition}
    Let $(X,\xi)$ be an $F$-coalgebra and $x \in X$. A \emph{cycle} through $x$ is a finite path from $x$ to $x$. Two cycles are \emph{comparable} if one is a prefix of the other.
\end{definition}

\begin{proposition}
\label{prop:thin-cycles}
    Let $(X,\xi)$ be a \emph{finite} coalgebra and $x \in X$. Then $x$ is thin if and only if for all $x' \in X$ that are reachable from $x$ by a finite path, all cycles through $x'$ are comparable. This condition can be checked in linear time in the number of vertices and edges in the successor-multigraph of  $(X,\xi)$.
\end{proposition}
\begin{proof}
    We first prove the equivalence.
    
    ($\Rightarrow$) We reason by contraposition. Assume there is a finite path $\pi$ from $x$ to some $x'$ and $\pi_1$, $\pi_2$
    are two incomparable cycles through $x' \in X$. For any infinite sequence $(n_i)_{i \in \omega} \in \{1, 2\}^\omega$, we can construct an infinite path from $x$ by composing $\pi, \pi_{n_0}, \pi_{n_1}, \pi_{n_2}, \dotsc$. The assumption that $\pi_1$ and $\pi_2$ are incomparable guarantees that for each sequence $(n_i)_{i \in \omega}$ we get a distinct infinite path. Hence we have constructed uncountably many infinite paths from $x$, and so $x$ is not thin.

    ($\Leftarrow$) Assume that for every vertex $x'$ reachable from $x$, all cycles through $x'$ are comparable. We will show that every infinite path from $x$ is uniquely determined by some finite prefix thereof. Since there are countably many finite prefixes, this will imply that there are countably many infinite paths from $x$.

    Recall from graph theory that two vertices are \emph{strongly connected} if there exists a path from one vertex to the other and vice-versa. Every graph can be partitioned into \emph{strongly connected components}, which are maximal sets of strongly connected vertices. 
    Note that this definition applies readily to the successor-multigraph.
    
    Consider any infinite path $\pi$ from $x$. Since $X$ is finite and the set of strongly connected components is partially ordered, we know that after a certain point $i$, all vertices in $\pi$ belong to the same strongly connected component $C$. Let $y$ be the $i$-th vertex in $\pi$ and $\pi_0$ be the shortest cycle through $y$ in $C$. There is a unique shortest cycle due to the assumption of comparability of cycles.
    The assumption also implies that all other cycles through $y$ in $C$ are comparable to $\pi_0$, so they are obtained by composing $\pi_0$ finitely many times. Therefore, there exists only one infinite path from $y$ in $C$, obtained by composing $\pi_0$ infinitely many times. In other words, $\pi$ is uniquely determined by its prefix up to $i$.

    The condition that all cycles through a vertex are comparable can be verified in linear time in the size of 
    the successor-multigraph of $(X,\xi)$, i.e., the number of vertices plus the number of edges. It suffices to check that for all strongly connected components $C$ reachable from $x$, all cycles in $C$ through the same vertex are comparable. Strongly connected components can be found in linear time (e.g., using Tarjan's algorithm~\cite{Tarjan1971:DepthFirstSearchAndLinearGraphAlgorithms}). For each connected component, comparability of all cycles through the same vertex is equivalent to the property that every vertex has at most one edge to a vertex in the same component. 
    The latter property can be checked in linear time with a simple graph traversal.
\end{proof}


\section{Thin Terms}
\label{sec:alg-thin-rep}

Thin coalgebras can alternatively be characterised via the syntax of \emph{thin terms} (or \emph{terms}, for short). Thin terms form an infinitary well-founded syntax, arising as an initial algebra for a suitable $\Set$-endofunctor, and are used for representing thin elements of the final $F$-coalgebra. This representation is achieved by equipping thin terms with equivalent \emph{operational} and \emph{denotational semantics}, which interpret terms as elements of the final $F$-coalgebra. We show that the two semantics coincide in \propref{prop:interprIsCoalgMorphism}. An element of the final $F$-coalgebra is a term behaviour if it has a term representative, i.e., if it is the semantics of some term.
After developing the necessary machinery, we show in \Cref{sec:thinCoalgVsThinTermBehaviour} that behaviours of thin coalgebras are precisely the term behaviours (\thmref{thm:thinIFFrepresentable}), hence obtaining a syntactic characterisation of thinness.

We start with the definition of the syntax of thin terms. Each term is assembled from simpler terms using two possible constructors. The first constructor corresponds to the given functor $F$, while the second constructor is an infinite product of $F$-contexts, which will be interpreted as an infinite branch.

\begin{definition}[Thin terms]
\label{def:FplusG}
    We define the $\Set$-endofunctor $G$ as the composition $G \coloneqq (-)^\omega \circ F'$. That is, for a set $X$, $G(X) \coloneqq F'(X)^\omega$ is the set of all streams (i.e., infinite sequences) of contexts over $X$. Define \emph{thin terms} as the elements of the initial $(F+G)$-algebra.
\end{definition}
Note that while we will refer to our terms as thin terms, we have not established a connection to thin behaviours yet at this stage. Therefore we will refer to the behaviour of thin terms simply as term behaviour.

\begin{notation}
    Given an $(F+G)$-algebra $(C,\gamma)$, we write $\gamma = [\gamma_0, \gamma_1]$ where $\gamma_0 \colon F(C) \to C$ and $\gamma_1 \colon G(C) \to C$. 
    We write $(\A,\a)$ for the initial $(F+G)$-algebra.
    Since $\a$ is bijective, $\Im(\a_0)$ and $\Im(\a_1)$ partition $\A$, so we define the set $\Branch \coloneqq \Im(\a_0)$ of \emph{$F$-terms}, and the set $\Stream \coloneqq \Im(\a_1)$ of \emph{$G$-terms}. 
\end{notation}

\begin{remark}
    The initial $(F+G)$-algebra and the final $F$-coalgebra exist by \cite[Theorem~6.10]{AdamekMiliusMoss2018:FixedPointsOfFunctors}, because $F$ and $G$ are bounded (hence accessible) set functors.
\end{remark}

Note that, technically speaking, thin terms are not purely syntactic objects, but rather equivalence classes (orbits) under the permutation group actions given by the analytic functor $F$.

\begin{figure}
    \centering
    \scalebox{0.8}{
        \sffamily
\large
\begin{tikzpicture}
    \node at (0 + 0.3, 0.1) {$\sigma_0$};
    \filldraw (0,0) circle (2pt);
    \node at (-1,-0.9) (v2) {$\Box$};
    \node at (1,-0.9) (v3) {$a_1$};
    \draw (0,0) -- (v2);
    \draw (0,0) -- (v3);

    \node at (0 + 0.3, -1.3 + 0.1) {$\sigma_1$};
    \filldraw (0,-1.3) circle (2pt);
    \node at (-1,-2.2) (v2) {$a_2$};
    \node at (1,-2.2) (v3) {$\Box$};
    \draw (0,-1.3) -- (v2);
    \draw (0,-1.3) -- (v3);

    \node at (0 + 0.3, -2.6 + 0.1) {$\sigma_2$};
    \filldraw (0,-2.6) circle (2pt);
    \node at (0, -2.6 -0.9) (v4) {$\Box$};
    \draw (0, -2.6) -- (v4);

    \node at (0, -4) {$\vdots$};

    \node at (1.8 + 1, -1.5) (lb) {$\Rightarrow$};

    \node at (4.5 + 0.3 + 1.9, 0.1) {$\sigma_0$};
    \filldraw (4.5 + 1.9,0) circle (2pt);
    \node at (3.5 - 0.3 + 1.9, -0.9 + 0.1) {$\sigma_1$};
    \filldraw (3.5 + 1.9, -0.9) circle (2pt);
    \node at (5.5 + 1.9,-0.9) (v3) {$a_1$};
    \draw (4.5 + 1.9,0) -- (3.5 + 1.9, -0.9);
    \draw (4.5 + 1.9,0) -- (v3);

    \node at (2.5 + 1.9,-1.8) (v2) {$a_2$};
    \filldraw (4.5 + 1.9,-1.8) circle (2pt);
    \draw (3.5 + 1.9, -0.9) -- (v2);
    \draw (3.5 + 1.9, -0.9) -- (4.5 + 1.9,-1.8);

    \node at (4.5 + 0.3 + 1.9, -1.8 + 0.1) {$\sigma_2$};
    \draw (4.5 + 1.9, -1.8) -- (4.5 + 1.9, -2.7);

    \node at (4.5 + 1.9, -3) {$\vdots$};
\end{tikzpicture}
    }
    \caption{Interpreting a $G$-term}
    \label{fig:Goperation}
\end{figure}
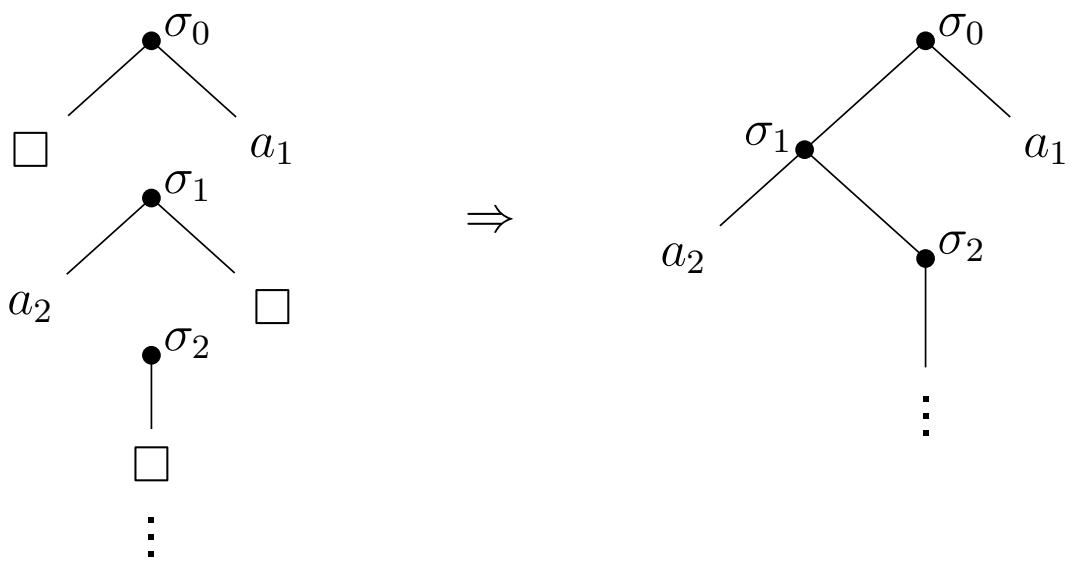

Our aim is to interpret elements of $\A$ (the syntactic objects) in $\Z$ (the semantic objects), guided by the following intuition. Each $F$-term is constructed from some $\bar a \in F(\A)$, so there is an obvious way to interpret it as a state with transition type $F$. A $G$-term is constructed from a stream of contexts $(\bar a_n')_{n \in \omega} \in F'(\A)^\omega = G(\A)$ and its $F$-behaviour is obtained by plugging, for each $n \in \omega$, the interpretation of the stream $(\bar a'_m)_{m > n}$ into the context $\bar a'_n$, thus forming an infinite path along the context holes. In other words, we compose sequentially all contexts in the stream via the holes to give rise to a new infinite path, with the contexts lying off the path. An example of this is given for the polynomial functor $F(X) = \Sigma \times X^2 + \Sigma \times X$ in \Cref{fig:Goperation}.

The above amounts to defining an \emph{operational semantics}, i.e., semantics that arises from the behaviour of terms in the syntax. It is defined by coinduction, i.e., by defining an $F$-coalgebra structure $\y \colon \A \to F(\A)$ and using finality of $(\Z,\z)$ to obtain a map $(\A, \y) \to (\Z,\z)$. While the definition of $\y$ on $F$-terms is straightforward, in order to define $\y$ on $G$-terms, we use the fact that in every $(F+G)$-algebra $(C,\gamma)$ there is a natural way to move from $G(C)$ to $F(C)$ by plugging the evaluation of the tail into the head.

\begin{definition}\label{def:branch}
    For an $(F+G)$-algebra $(C,\gamma = [\gamma_0, \gamma_1])$, the define the function $\branch_\gamma \colon G(C) \to F(C)$ by:
    \begin{equation}\label{eq:branch}
        \branch_\gamma \coloneqq \trig_C \circ \langle \head, \gamma_1 \circ \tail \rangle,
    \end{equation}
    depicted in the diagram:
    \begin{equation*}
        \begin{tikzcd}
        	& {F'(C)} & \\
        	{G(C)} & {F'(C)\times C} & {F(C)} \\
        	{G(C)} & C
        	\arrow["\head", from=2-1, to=1-2]
        	\arrow["{\langle \head, \gamma_1 \circ \tail \rangle}"', dashed, from=2-1, to=2-2]
        	\arrow["\tail"', from=2-1, to=3-1]
        	\arrow["{\prj{1}}"', from=2-2, to=1-2]
        	\arrow["{\trig_C}"', from=2-2, to=2-3]
        	\arrow["{\prj{2}}", from=2-2, to=3-2]
        	\arrow["{\gamma_1}"', from=3-1, to=3-2]
        \end{tikzcd}
    \end{equation*}
\end{definition}

\begin{definition}[Operational semantics]
\label{def:FcoalgebraOnA}
    Define an $F$-coalgebra structure $\y$ on $\A$ as follows:
    \begin{align*}
        \y &\coloneqq \A \xrightarrow{\a^{-1}} F(\A) + G(\A) \xrightarrow{[\id_{F(\A)}, \branch_\a]} F(\A).
    \end{align*}
    We write $\interprop- \coloneqq \beh_{(\A,\y)}$ for the unique $F$-coalgebra morphism from $(\A, \y)$ to $(\Z, \z)$ and call it the \emph{operational semantics}.
\end{definition}

\begin{definition}
    A thin term $a \in \A$ is a \emph{representative} of a behaviour $z \in \Z$ if $\interprop a = z$.
    The set $\terbe \subseteq \Z$ of \emph{term behaviours} consists of all elements of $\Z$ that have a representative.
\end{definition}

\begin{example}
\label{ex:thinTermBehaviourAndRepresentatives}
    Consider again $F(X) \coloneqq X^2 + X$ and $F'(X) \coloneqq 2 \times X + 1$ from \exref{ex:polynomialFunctorDerivative}. \Cref{fig:representatives} depicts a term behaviour (drawn as a tree) and two of its representatives. Note that the trees in \Cref{fig:someRepresentative,fig:normalRepresentative} are not the syntax trees of the representatives.
    They are annotated versions of the tree in \Cref{fig:thinTree} where the annotations indicate how the tree is obtained from two different representatives. A vertex annotated with $G$ is the root of a subtree that is represented as an infinite product of contexts (with context holes indicated using squares and non-hole successors indicated with dashed lines). As described prior to \defref{def:branch}, an infinite product of contexts is interpreted as tree by composing the contexts via the plug-in (i.e., context $n+1$ is plugged into the hole of context $n$). A vertex annotated with $F$ is the root of a subtree that is represented using an $F$-operation.

    The term representatives are given more concretely as follows.
    We use the following notation for the three types of context elements in $F'(X)$.
    Let 
    $c_0 \coloneq (\op_1,0)$ (unary node with hole as the only child), 
    let $c_l(x) \coloneq (\op_2,0,x)$ (binary node with hole as the left child and $x$ as the right child), and
    let $c_r(x) \coloneq (\op_2,1,x)$ (binary node with hole as the right child and $x$ as the left child).
    Furthermore, let $s \in \A$ be the $G$-term $s \coloneq c_0^\omega = \a_1(c_0,c_0, \ldots)$, and let
    $t \in \A$ be the $G$-term $t \coloneq c_r(s)^\omega = \a_1(c_r(s), c_r(s), \ldots)$, and let
    $v \in \A$ be the $F$-term $v \coloneq \a_0(\op_2,s,s)$
    The term representatives illustrated in \Cref{fig:someRepresentative} and \Cref{fig:normalRepresentative} are 
    the terms 
    $\a_0(\op_2, t, \a_0(\op_2,\a_0(\op_1,s),s))$ and 
    $\a_1(c_l(v), c_r(s), c_r(s), c_r(s), \ldots)$, respectively.
\end{example}

\begin{figure}
    \centering
    \begin{subfigure}[b]{0.32\textwidth}
        \centering
        \scalebox{0.45}{
            \hspace{-30px}
            \sffamily
\large
\begin{tikzpicture}
    \draw (5, 7) -- (2.5, 6);
    \draw (5, 7) -- (7.5, 6);
    \draw (2.5, 6) -- (1.5, 5);
    \draw (2.5, 6) -- (3.5, 5);
    \draw (1.5, 5) -- (1., 4.5);
    \draw (3.5, 5) -- (2.5, 4);
    \draw (2.5, 4) -- (2., 3.5);
    \draw (3.5, 5) -- (4.5, 4);
    \draw (4.5, 4) -- (3.5, 3.);
    \draw (3.5, 3) -- (3.0, 2.5);
    \draw (4.5, 4) -- (5., 3.5);
    \draw (7.5, 6) -- (6.5, 5);
    \draw (7.5, 6) -- (8.5, 5);
    \draw (6.5, 5) -- (6.5, 4);
    \draw (6.5, 4) -- (6.5, 3.5);
    \draw (6.5, 4) -- (6.5, 3);
    \draw (6.5, 3) -- (6.5, 2.5);
    \draw (8.5, 5) -- (8.5, 4);
    \draw (8.5, 4) -- (8.5, 3.5);
    \draw (8.5, 4) -- (8.5, 3);
    \draw (8.5, 3) -- (8.5, 2.5);
    \filldraw (5, 7) circle (2pt);
    \filldraw (2.5, 6) circle (2pt);
    \filldraw (1.5, 5) circle (2pt);
    \filldraw (3.5, 5) circle (2pt);
    \filldraw (4.5, 4) circle (2pt);
    \filldraw (3.5, 3) circle (2pt);
    \filldraw (2.5, 4) circle (2pt);
    \filldraw (7.5, 6) circle (2pt);
    \filldraw (6.5, 5) circle (2pt);
    \filldraw (6.5, 4) circle (2pt);
    \filldraw (6.5, 3) circle (2pt);
    \filldraw (8.5, 5) circle (2pt);
    \filldraw (8.5, 4) circle (2pt);
    \filldraw (8.5, 3) circle (2pt);
    \node at (0.7, 4.2) {$ \rotatebox[origin=c]{-45}{\vdots}$};
    \node at (1.7, 3.2) {$ \rotatebox[origin=c]{-45}{\vdots}$};
    \node at (2.7, 2.2) {$ \rotatebox[origin=c]{-45}{\vdots}$};
    \node at (4.7, 2.8) {$ \rotatebox[origin=c]{45}{\vdots}$};
    \node at (5.3, 3.2) {$ \rotatebox[origin=c]{45}{\vdots}$};
    \node at (6.5, 2.2) {$ \rotatebox[origin=c]{0}{\vdots}$};
    \node at (8.5, 2.2) {$ \rotatebox[origin=c]{0}{\vdots}$};
\end{tikzpicture}
        }
        \caption{Term behaviour}
        \label{fig:thinTree}
    \end{subfigure}
    \begin{subfigure}[b]{0.32\textwidth}
        \centering
        \scalebox{0.45}{
            \sffamily
\large
\begin{tikzpicture}
    \draw[branchLine] (5, 7) -- (2.5, 6);
    \draw[branchLine] (5, 7) -- (7.5, 6);
    \draw[dashed] (2.5, 6) -- (1.5, 5);
    \draw[streamLine] (2.5, 6) -- (3.5, 5);
    \draw[streamLine] (1.5, 5) -- (1., 4.5);
    \draw[dashed] (3.5, 5) -- (2.5, 4);
    \draw[streamLine] (2.5, 4) -- (2., 3.5);
    \draw[streamLine] (3.5, 5) -- (4.5, 4);
    \draw[dashed] (4.5, 4) -- (3.5, 3.);
    \draw[streamLine] (3.5, 3) -- (3, 2.5);
    \draw[streamLine] (4.5, 4) -- (5., 3.5);
    \draw[branchLine] (7.5, 6) -- (6.5, 5);
    \draw[branchLine] (7.5, 6) -- (8.5, 5);
    \draw[branchLine] (6.5, 5) -- (6.5, 4);
    \draw[streamLine] (6.5, 4) -- (6.5, 3.5);
    \draw[streamLine] (6.5, 4) -- (6.5, 3);
    \draw[streamLine] (6.5, 3) -- (6.5, 2.5);
    \draw[streamLine] (8.5, 5) -- (8.5, 4);
    \draw[streamLine] (8.5, 4) -- (8.5, 3.5);
    \draw[streamLine] (8.5, 4) -- (8.5, 3);
    \draw[streamLine] (8.5, 3) -- (8.5, 2.5);
    \node[branch] at (5, 7) {$F$};
    \node[stream] at (2.5, 6) {$G$};
    \node[stream] at (1.5, 5) {$G$};
    \filldraw[color=white] (3.5-0.1,5-0.1) rectangle ++(0.2,0.2);
    \draw[draw=blue] (3.5-0.1,5-0.1) rectangle ++(0.2,0.2);
    \filldraw[color=white] (4.5-0.1,4-0.1) rectangle ++(0.2,0.2);
    \draw[draw=blue] (4.5-0.1,4-0.1) rectangle ++(0.2,0.2);
    \node[stream] at (2.5, 4) {$G$};
    \node[stream] at (3.5, 3) {$G$};
    \node[branch] at (7.5, 6) {$F$};
    \node[branch] at (6.5, 5) {$F$};
    \node[stream] at (6.5, 4) {$G$};
    \filldraw[color=white] (6.5-0.1,3-0.1) rectangle ++(0.2,0.2);
    \draw[draw=blue] (6.5-0.1,3-0.1) rectangle ++(0.2,0.2);
    \node[stream] at (8.5, 5) {$G$};
    \filldraw[color=white] (8.5-0.1,4-0.1) rectangle ++(0.2,0.2);
    \draw[draw=blue] (8.5-0.1,4-0.1) rectangle ++(0.2,0.2);
    \filldraw[color=white] (8.5-0.1,3-0.1) rectangle ++(0.2,0.2);
    \draw[draw=blue] (8.5-0.1,3-0.1) rectangle ++(0.2,0.2);
    \node at (0.7, 4.2) {$ \rotatebox[origin=c]{-45}{\vdots}$};
    \node at (1.7, 3.2) {$ \rotatebox[origin=c]{-45}{\vdots}$};
    \node at (2.7, 2.2) {$ \rotatebox[origin=c]{-45}{\vdots}$};
    \node at (4.7, 2.8) {$ \rotatebox[origin=c]{45}{\vdots}$};
    \node at (5.3, 3.2) {$ \rotatebox[origin=c]{45}{\vdots}$};
    \node at (6.5, 2.2) {$ \rotatebox[origin=c]{0}{\vdots}$};
    \node at (8.5, 2.2) {$ \rotatebox[origin=c]{0}{\vdots}$};
\end{tikzpicture}
        }
        \caption{Representative 1}
        \label{fig:someRepresentative}
    \end{subfigure}
    \begin{subfigure}[b]{0.32\textwidth}
        \centering
        \scalebox{0.45}{
            \hspace{4px}
            \sffamily
\large
\begin{tikzpicture}
    \draw[streamLine] (5, 7) -- (2.5, 6);
    \draw[dashed] (5, 7) -- (7.5, 6);
    \draw[dashed] (2.5, 6) -- (1.5, 5);
    \draw[streamLine] (2.5, 6) -- (3.5, 5);
    \draw[streamLine] (1.5, 5) -- (1., 4.5);
    \draw[dashed] (3.5, 5) -- (2.5, 4);
    \draw[streamLine] (2.5, 4) -- (2., 3.5);
    \draw[streamLine] (3.5, 5) -- (4.5, 4);
    \draw[dashed] (4.5, 4) -- (3.5, 3.);
    \draw[streamLine] (3.5, 3) -- (3, 2.5);
    \draw[streamLine] (4.5, 4) -- (5., 3.5);
    \draw[branchLine] (7.5, 6) -- (6.5, 5);
    \draw[branchLine] (7.5, 6) -- (8.5, 5);
    \draw[streamLine] (6.5, 5) -- (6.5, 4);
    \draw[streamLine] (6.5, 4) -- (6.5, 3.5);
    \draw[streamLine] (6.5, 4) -- (6.5, 3);
    \draw[streamLine] (6.5, 3) -- (6.5, 2.5);
    \draw[streamLine] (8.5, 5) -- (8.5, 4);
    \draw[streamLine] (8.5, 4) -- (8.5, 3.5);
    \draw[streamLine] (8.5, 4) -- (8.5, 3);
    \draw[streamLine] (8.5, 3) -- (8.5, 2.5);
    \node[stream] at (5, 7) {$G$};
    \filldraw[color=white] (2.5-0.1,6-0.1) rectangle ++(0.2,0.2);
    \draw[draw=blue] (2.5-0.1,6-0.1) rectangle ++(0.2,0.2);
    \node[stream] at (1.5, 5) {$G$};
    \filldraw[color=white] (3.5-0.1,5-0.1) rectangle ++(0.2,0.2);
    \draw[draw=blue] (3.5-0.1,5-0.1) rectangle ++(0.2,0.2);
    \filldraw[color=white] (4.5-0.1,4-0.1) rectangle ++(0.2,0.2);
    \draw[draw=blue] (4.5-0.1,4-0.1) rectangle ++(0.2,0.2);
    \node[stream] at (2.5, 4) {$G$};
    \node[stream] at (3.5, 3) {$G$};
    \node[branch] at (7.5, 6) {$F$};
    \node[stream] at (6.5, 5) {$G$};
    \filldraw[color=white] (6.5-0.1,4-0.1) rectangle ++(0.2,0.2);
    \draw[draw=blue] (6.5-0.1,4-0.1) rectangle ++(0.2,0.2);
    \filldraw[color=white] (6.5-0.1,3-0.1) rectangle ++(0.2,0.2);
    \draw[draw=blue] (6.5-0.1,3-0.1) rectangle ++(0.2,0.2);
    \node[stream] at (8.5, 5) {$G$};
    \filldraw[color=white] (8.5-0.1,4-0.1) rectangle ++(0.2,0.2);
    \draw[draw=blue] (8.5-0.1,4-0.1) rectangle ++(0.2,0.2);
    \filldraw[color=white] (8.5-0.1,3-0.1) rectangle ++(0.2,0.2);
    \draw[draw=blue] (8.5-0.1,3-0.1) rectangle ++(0.2,0.2);
    \node at (0.7, 4.2) {$ \rotatebox[origin=c]{-45}{\vdots}$};
    \node at (1.7, 3.2) {$ \rotatebox[origin=c]{-45}{\vdots}$};
    \node at (2.7, 2.2) {$ \rotatebox[origin=c]{-45}{\vdots}$};
    \node at (4.7, 2.8) {$ \rotatebox[origin=c]{45}{\vdots}$};
    \node at (5.3, 3.2) {$ \rotatebox[origin=c]{45}{\vdots}$};
    \node at (6.5, 2.2) {$ \rotatebox[origin=c]{0}{\vdots}$};
    \node at (8.5, 2.2) {$ \rotatebox[origin=c]{0}{\vdots}$};
\end{tikzpicture}
        }
        \caption{Representative 2}
        \label{fig:normalRepresentative}
    \end{subfigure}
    \caption{A term behaviour and two representatives thereof, see \exref{ex:thinTermBehaviourAndRepresentatives}.}
    \label{fig:representatives}
\end{figure}

There is another natural way to interpret thin terms as behaviours: by defining an inductive \emph{denotational semantics}. This is done by equipping $\Z$ with an $(F+G)$-algebra structure $\balg = [\balg_0,\balg_1] \colon F(\Z) + G(\Z) \to \Z$ and taking the initial map $\ev_{(\Z, \balg)}$ from $(\A, \a)$.
The map $\balg_0 \colon F(\Z) \to \Z$ can immediately be defined as $\z^{-1}$, while the definition of $\balg_1 \colon G(\Z) \to \Z$ is more involved. It is obtained by \emph{corecursion}~\cite{VeneUustalu1999:FunctionalProgrammingWithApomorphisms}, i.e., by endowing the set $\Z + G(\Z)$ with $F$-coalgebra structure, and then exploiting the finality of $(\Z,\z)$. (The more direct attempt to endow $G(\Z)$ by itself with an $F$-coalgebra structure fails.)

\begin{definition}[Denotational semantics]
\label{def:F+GalgebraOnZ}
Consider the $F$-coalgebra $(\Z + G(\Z),\xi)$ with $\xi \coloneqq [\xi_0, \xi_1]$ given by:
\begin{align*}
    \xi_0 &\coloneqq \Z \xrightarrow{\z} F(\Z) \xrightarrow{F(\inj[\Z+G(\Z)]1)} F(\Z + G(\Z)), \\
    \xi_1 &\coloneqq G(\Z) \xrightarrow{\langle \head,\tail\rangle} F'(\Z) \times G(\Z) \xrightarrow{F' (\inj[\Z+G(\Z)]1) \times \inj[\Z+G(\Z)]2}   \\
    & \hspace{15px} F'(\Z+G(\Z)) \times (\Z+G(\Z)) \xrightarrow{\triangleright_{\Z + G(\Z)}} F(\Z+G(\Z)).
\end{align*}

Consider the unique $F$-coalgebra morphism $\beh_{(\Z+G(\Z), \xi)} \colon (\Z + G(\Z),\xi) \to (\Z,\z)$ arising from finality of $(\Z,\z)$. This morphism is of the form $[\id_\Z,\balg_1]$, for some map $\balg_1 \colon G(\Z) \to \Z$. We have the following diagram:
\begin{equation*}
    \begin{tikzcd}
    	{\Z +G(\Z)} & {F(\Z+G(\Z))} \\
    	\Z & {F(\Z)}
    	\arrow["\xi", from=1-1, to=1-2]
    	\arrow["{[\id_\Z,\balg_1]}"', from=1-1, to=2-1]
    	\arrow["{F([\id_\Z, \balg_1])}", from=1-2, to=2-2]
    	\arrow["\z"', from=2-1, to=2-2]
    \end{tikzcd}
\end{equation*}
Now define an $(F+G)$-algebra structure $\balg \coloneqq [\balg_0,\balg_1]$ on $\Z$ by taking $\balg_0 \coloneqq \z^{-1}$ and $\balg_1$ as defined above. We write $\interprden- \coloneqq \ev_{(\Z,\balg)}$ for the unique $(F+G)$-algebra morphism from $(\A, \a)$ to $(\Z, \balg)$ and call it the \emph{denotational semantics}. 
\end{definition}

Given a stream of contexts in $G(\Z)$, the map $\xi_1$ extracts the required $F$-structure by plugging the tail of the stream, viewed as an element of $\Z + G(\Z)$, into the head of the stream, viewed as a context over $\Z + G(\Z)$. The move to $\Z + G(\Z)$ is needed in order to ensure compatibility of the two arguments to the plug-in operation.

\begin{remark}
    In the above \defref{def:F+GalgebraOnZ}, $\balg_1$ arises as the \emph{apomorphism}~\cite{VeneUustalu1999:FunctionalProgrammingWithApomorphisms} corresponding to the map $\xi_1$. That is, $\balg_1$ is the unique arrow from $G(\Z)$ to $\Z$ making the following diagram commute:
    \begin{equation}
    \label{eq:apomorphismProp}
        \begin{tikzcd}
        	{G(\Z)} & {F(\Z+G(\Z))} \\
        	\Z & {F(\Z)}
        	\arrow["{\xi_1}", from=1-1, to=1-2]
        	\arrow["{\balg_1}"', from=1-1, to=2-1]
        	\arrow["{F([\id_{\Z}, \balg_1])}", from=1-2, to=2-2]
        	\arrow["\z"', from=2-1, to=2-2]
        \end{tikzcd}
    \end{equation}
    In the context of categorical semantics of functional programs, apomorphisms capture definitions by corecursion~\cite{VeneUustalu1999:FunctionalProgrammingWithApomorphisms}. This justifies why we refer to the definition of $\balg_1$ as a corecursive definition.
\end{remark}

So far, we have constructed the following maps:
\begin{equation*}
    \begin{tikzcd}
    	{F(\A) + G(\A)} && {F(\Z) + G(\Z)} \\
    	\A && \Z \\
    	F(\A) && F(\Z)
    	\arrow["{(F+G)(\interprden-)}", from=1-1, to=1-3]
    	\arrow["\a"', from=1-1, to=2-1]
    	\arrow["\balg", from=1-3, to=2-3]
    	\arrow["{\interprden-}", shift left, from=2-1, to=2-3]
        \arrow["{\interprop-}"', shift right, from=2-1, to=2-3]
    	\arrow["\y"', from=2-1, to=3-1]
    	\arrow["\z", from=2-3, to=3-3]
    	\arrow["{F(\interprop-)}"', from=3-1, to=3-3]
    \end{tikzcd}
\end{equation*}
where the upper and the lower rectangles commute. We now show that the two semantics coincide, i.e., $\interprop- = \interprden-$, by proving that $\interprden- \colon (\A, \a) \to (\Z,\balg)$ is also an $F$-coalgebra morphism $\interprden- \colon (\A,\y) \to (\Z,\z)$.
The proof relies on the fact that the $(F+G)$-algebra structure on $\Z$ is \emph{coherent}, in the following sense:
\begin{definition}[Coherence]
\label{def:coherence}
    An $(F+G)$-algebra $(C,\gamma=[\gamma_0,\gamma_1])$ is \emph{coherent} if it satisfies the equation:
    \begin{equation}\label{eq:plugging}
    \gamma_1 = \gamma_0 \circ \branch_\gamma. \tag{$\dagger$}
    \end{equation}
    That is, the following diagram commutes:
    
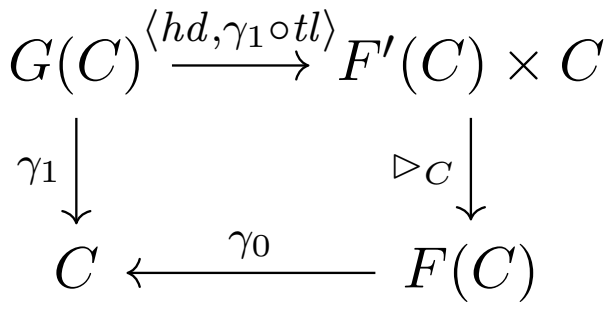
\begin{equation*}   
        \begin{tikzcd}
        	{G(C)} & F'(C) \times C \\
        	{C} & {F(C)}
        	\arrow["{\langle \head, \gamma_1 \circ \tail \rangle}", from=1-1, to=1-2]
        	\arrow["{\gamma_1}"', from=1-1, to=2-1]
        	\arrow["{\gamma_0}"', from=2-2, to=2-1]
        	\arrow["{\trig_C}"', from=1-2, to=2-2]
        \end{tikzcd}
    \end{equation*}
\end{definition}
Thus, for each infinite stream of contexts $(\bar c'_n)_{n \in \omega} \in G(C)$, the equation identifies the infinite product of these contexts $\gamma_1((\bar c'_n)_{n \in \omega})$ with the result of plugging the infinite product of the tail $\gamma_1((\bar c'_n)_{n > 0})$ into the head $\bar c'_0$.
This is similar to the $\omega$-semigroup coherence axiom $c_0 \times \pi(c_1,c_2, \ldots) = \pi(c_0, c_1,c_2, \ldots)$ \cite[Sec.~II.4]{PerrinPin:InfiniteWords}.

\begin{lemma}
\label{lem:Z-beta-coh}
    The algebra $(\Z,\balg)$ is coherent.
\end{lemma}
\begin{proof}
    Using the fact that $\balg_0 = \z^{-1} \colon F(\Z) \to \Z$ is an isomorphism, coherence of $(\Z,\balg)$ amounts to commutativity of the outer rectangle in the following diagram:
    
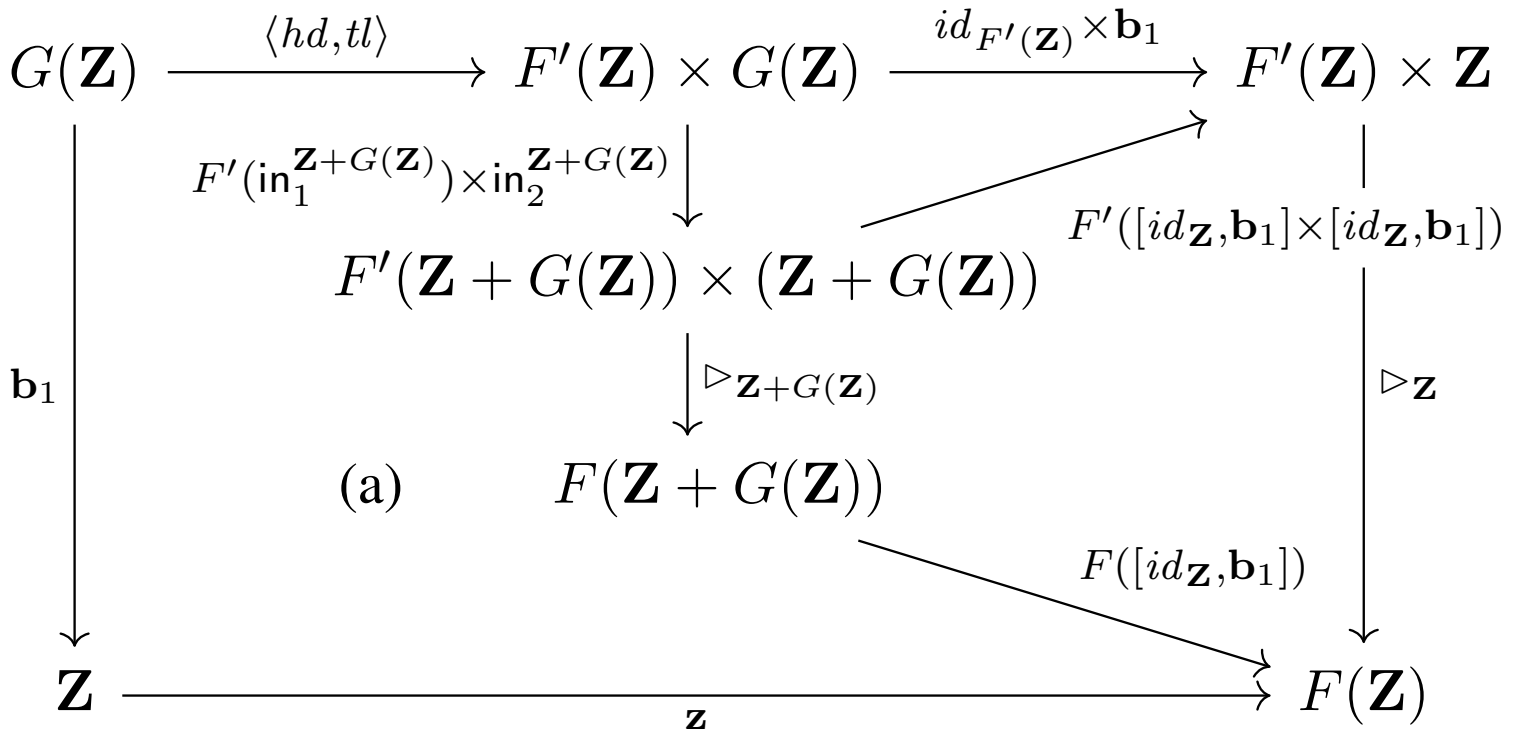
\[\begin{tikzcd}
        G(\Z) & {F'(\Z) \times G(\Z)} & {F'(\Z) \times \Z} \\
        & {F'(\Z + G(\Z)) \times (\Z + G(\Z))} \\
        & {\text{(a)}\hspace{28px} F(\Z+G(\Z))\hspace{28px}} \\
        \Z && F(\Z)
        \arrow["{\langle \head,\tail\rangle}", from=1-1, to=1-2]
        \arrow["{\balg_1}"', from=1-1, to=4-1]
        \arrow["{\id_{F'(\Z)} \times \balg_1}", from=1-2, to=1-3]
        \arrow["{F'(\inj[\Z+G(\Z)]1) \times \inj[\Z+G(\Z)]2}"', from=1-2, to=2-2]
        \arrow["{\trig_\Z}", from=1-3, to=4-3]
        \arrow["\fcolorbox{white}{white}{$F'([\id_\Z,\balg_1] \times [\id_\Z,\balg_1])$}"', from=2-2, to=1-3]
        \arrow["{\trig_{\Z+G(\Z)}}", from=2-2, to=3-2]
        \arrow["{F([\id_\Z, \balg_1])}", from=3-2, to=4-3]
        \arrow["\z"', from=4-1, to=4-3]
    \end{tikzcd}\]
    Here, subdiagram (a) commutes by the apomorphism property \labelcref{eq:apomorphismProp} of $\balg_1$, the upper-right triangle commutes by simple properties of products and coproducts, and the trapezium commutes by the naturality of $\triangleright$. Consequently, the outer rectangle commutes. 
 \end{proof}

The following lemma expresses that $\branch$ commutes with $(F+G)$-algebra morphisms.
\begin{lemma}
\label{lem:branchFG}
    Let $(C, \gamma)$ and $(D, \delta)$ be $(F+G)$-algebras and $f \colon (C, \gamma) \to (D, \delta)$
    be an $(F+G)$-algebra morphism. We have $\branch_\delta \circ G(f) = F(f) \circ \branch_\gamma$.
\end{lemma}
\begin{proof}
    Consider the following diagram:
    
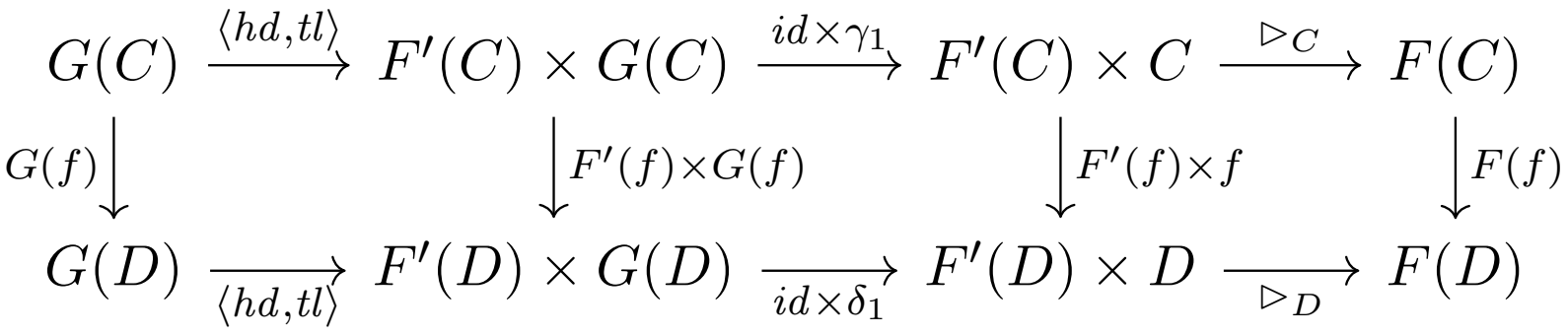
\begin{equation*}
        \begin{tikzcd}
        	{G(C)} & {F'(C)\times G(C)} & {F'(C) \times C} & {F(C)} \\
        	{G(D)} & {F'(D)\times G(D)} & {F'(D)\times D} & {F(D)}
        	\arrow["{\langle \head,\tail\rangle}", from=1-1, to=1-2]
        	\arrow["{G(f)}"', from=1-1, to=2-1]
        	\arrow["{\id\times\gamma_1}", from=1-2, to=1-3]
        	\arrow["{F'(f)\times G(f)}", from=1-2, to=2-2]
        	\arrow["{\trig_C}", from=1-3, to=1-4]
        	\arrow["{F'(f)\times f}", from=1-3, to=2-3]
        	\arrow["{F(f)}", from=1-4, to=2-4]
        	\arrow["{\langle \head,\tail\rangle}"', from=2-1, to=2-2]
        	\arrow["{\id\times\delta_1}"', from=2-2, to=2-3]
        	\arrow["{\trig_D}"', from=2-3, to=2-4]
        \end{tikzcd}
    \end{equation*}
    The left square commutes by the definition of $G(f)$, the right square commutes by naturality 
    of $\trig$ and the middle square commutes because $f$ is an $(F+G)$-algebra morphism. The outer rectangle implies immediately the claim of the lemma as the upper horizontal arrows compose to 
    $\branch_{\gamma}$ while the lower ones compose to $\branch_{\delta}$. 
\end{proof}

We are ready to prove that the two semantics coincide.

\begin{proposition}
\label{prop:interprIsCoalgMorphism}
The map $\interprden - \colon (\A, \y) \to (\Z, \z)$ is an $F$-coalgebra morphism. Therefore, $\interprden- = \interprop-$.
\end{proposition}
\begin{proof}
    The statement follows from the commutativity of outer shape of the following diagram:
    
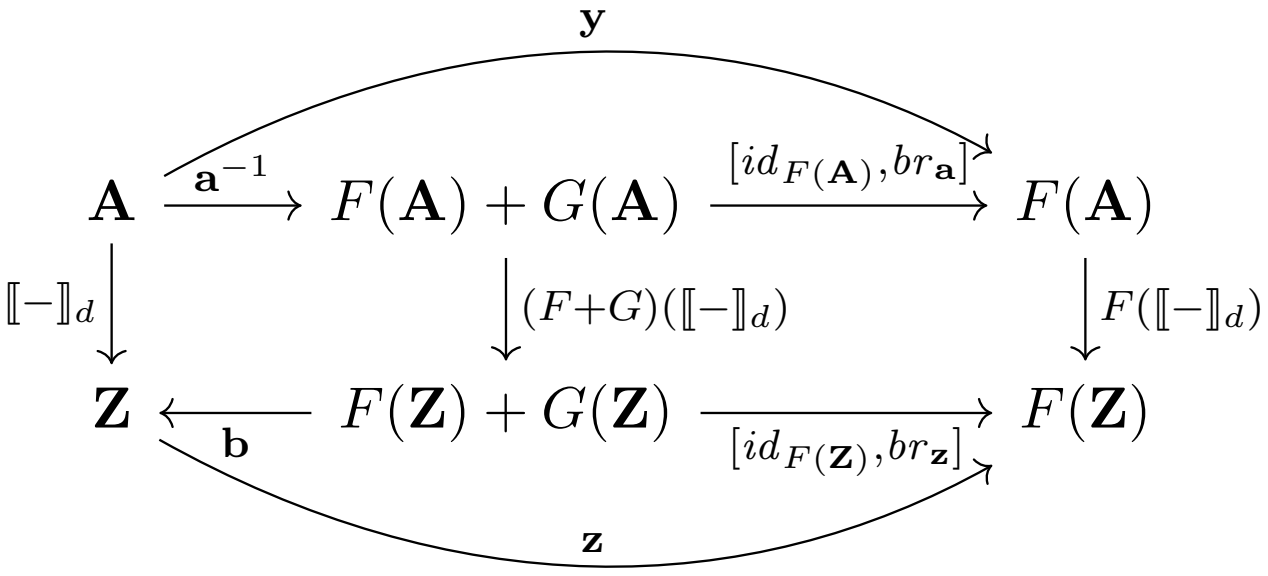
\begin{equation*}
        \begin{tikzcd}
        	\A & {F(\A)+G(\A)} && {F(\A)} \\
        	\Z & {F(\Z)+G(\Z)} && {F(\Z)}
        	\arrow["{\interprden-}"', from=1-1, to=2-1]
        	\arrow["\a^{-1}", from=1-1, to=1-2]
        	\arrow["{[\id_{F(\A)},\branch_\a]}", from=1-2, to=1-4]
        	\arrow["{(F+G)(\interprden-)}", from=1-2, to=2-2]
        	\arrow["{F(\interprden-)}", from=1-4, to=2-4]
        	\arrow["\z", curve={height=36pt}, from=2-1, to=2-4]
            \arrow["\y", curve={height=-36pt}, from=1-1, to=1-4]
        	\arrow["\balg", from=2-2, to=2-1]
        	\arrow["{[\id_{F(\Z)},\branch_\z]}"', from=2-2, to=2-4]
        \end{tikzcd}
    \end{equation*}
    The left square commutes since $\interprden -$ is an $(F+G)$-algebra morphism. Commutativity of the right square follows from \lemref{lem:branchFG}. Commutativity of the upper crescent follows from the definition of $\y$.
    Finally, commutativity of the lower crescent follows from $\balg_0 = \z^{-1}$ and the fact that $(\Z,\balg)$ is coherent.
\end{proof}

By the above proposition, from now on we simply write $\interpr-$ for $\interprden-$ or $\interprop-$ and call it the \emph{semantics map}.
The fact that $\interpr-$ is an $(F+G)$-algebra morphism implies that $\Im(\interpr-)$ is an $(F+G)$-subalgebra of $(\Z,\balg)$. This is because $\Im(\interpr-)$ is obtained from an epi-mono factorisation of $\interpr-$, and over $\Set$ epi-mono factorisations lift to categories of algebras (see, e.g., \cite{wissmann:MinimalityNotionsViaFactorizationSystems}).

 \begin{definition}
 \label{def:thinTermBehaviours}
      Let $(\terbe, \bterm)$ denote the $(F+G)$-subalgebra of $(\Z,\balg)$ determined by the image of $\A$ under $\interpr-$. It is an $(F+G)$-algebra of term behaviours. 
 \end{definition}

In \Cref{sec:axiomatisationThinBeh} we will see that the coherence equation \labelcref{eq:plugging} serves as an axiomatisation of $(\terbe, \bterm)$, i.e., two terms have the same semantics precisely when they are identified by that equation.


\section{Normal Terms}
\label{sec:normal}

A term behaviour generally has many representatives, i.e,
for an element $z \in \terbe$, there are many $a \in \A$ with $\interpr a = z$. In this section, we present a way to choose a canonical representative for each $z \in \terbe$. We call these canonical terms \emph{normal}. We show that every term behaviour has a unique normal representative. This statement is split into the Existence of normal representatives (\thmref{thm:existenceOfNormalTerms}) and the Uniqueness of normal representatives (\thmref{thm:uniquenessOfNormalTerms}). Thus the collection of normal thin terms is in one-to-one correspondence with term behaviours. The theory of normal thin terms is essential for proving the axiomatisation of term behaviours in \Cref{sec:axiomatisationThinBeh}.

The definition of normality is based on the notion of a \emph{rank} of a term, which measures the nesting depth of the term. The rank is a pair consisting of a \emph{major rank} and a \emph{minor rank}. The major rank is the maximal number of nested $G$-constructors, while the minor rank is the maximal number of nested $F$-constructors before reaching a $G$-constructor. In preparation, we first define what a \emph{subterm} is.

\begin{definition}
    For $a \in \A$, we define the set $\subterm(a) \subseteq \A$ of \emph{subterms of $a$} as
    $\subterm(a) \coloneq \Base_{F+G}(\a^{-1}(a))$.
\end{definition}

Note that the ``subterm of'' relation on $\A$ is well-founded. This can be seen by noting that the initial algebra $(\A,\a)$ is constructed as colimit of a certain \emph{initial sequence} indexed by ordinals. If $a$ is a subterm of $b$, then $a$ appears at an earlier ordinal step in the initial sequence than $b$. The result now follows from well-foundedness of the ordinals. This allows us to give the following recursive definition of rank.

\begin{definition}
\label{def:majorAndMinorRank}
    The \emph{major rank} of $a \in \A$ is an ordinal $\majrk(a)$ defined as:
    \begin{equation*}
        \majrk(a) \coloneqq \begin{dcases}
            \sup\{\majrk(b)\mid b \in \subterm(a) \} + 1 & \text{$a \in \Stream$} \\
            \sup\{\majrk(b)\mid b \in \subterm(a) \}& \text{$a \in \Branch$}.
        \end{dcases}
    \end{equation*}
    The \emph{minor rank} of $a$ is an ordinal $\minrk(a)$ defined as:
    \begin{equation*}
        \minrk(a) \coloneqq \begin{dcases}
            0 & a \in \Stream \\
            \sup\{ \minrk(b) \mid {b \in \subterm(a)} \} + 1 &  a \in \Branch.
        \end{dcases}
    \end{equation*}
    The \emph{rank} of $a$ is the pair of ordinals $\rk(a) \coloneqq (\majrk(a), \minrk(a))$.
\end{definition}

\begin{notation} 
We write $\preceq$ for the lexicographic ordering on pairs of ordinals,
and $\prec$ for the corresponding strict order. 
We use the following notation:
\begin{align*}
    \Majrk_i &\coloneqq \{ a \in \A \mid \majrk(a) = i \}, \\
    \Rk_{(i,j)} &\coloneqq \{ a \in \A \mid \rk(a) = (i, j) \}.
\end{align*}%
Analogously, we write $\Majrk_{\leq i}$, $\Majrk_{<i}$, $\Rk_{\preceq(i,j)}$ and $\Rk_{\prec(i,j)}$ with the obvious denotations.
\end{notation}

\begin{example}
    Consider again the representatives in \Cref{fig:representatives}. The term illustrated in \Cref{fig:someRepresentative} has rank $(2, 3)$: its major rank is $2$, because the left successor of the root is represented using two nested $G$-constructors; its minor rank is $3$ because there are three consecutive $F$-constructors from the root. The term illustrated in \Cref{fig:normalRepresentative} has rank $(2, 0)$: here the major rank is $2$ for the same reason, while the minor rank is $0$, because the top-most constructor is $G$. 
\end{example}

\begin{observation}
\label{obs:majorRankInclusions}
    We have the following useful relations between ranks:
    \begin{enumerate}[label=(\roman*)]
        \item\label{item:majorRankIncl1} $\forall \bar{a} \in F(\A) \colon \a_0(\bar a) \in \Rk_{(i,j)} \implies \bar a \in F(\Rk_{\prec(i,j)})$;
        \item\label{item:majorRankIncl2} $\forall \bar{a} \in G(\A) \colon \a_1(\bar a) \in \Majrk_i \implies \bar a \in G(\Majrk_{< i})$;
        \item\label{item:majorRankIncl3} $\forall a \in \A \colon a \in \Rk_{(i,j)} \implies \subterm(a) \subseteq \Rk_{\prec(i,j)}$;
        \item\label{item:majorRankIncl4} $\a_0[F(\Majrk_{\leq i})] \subseteq \Majrk_{\leq i}$;
        \item\label{item:majorRankIncl5} $\a_1[G(\Majrk_{\leq i})] \subseteq \Majrk_{\leq i + 1}$.
    \end{enumerate}
    These follow directly from the definitions of the ranks.
\end{observation}

We are ready to define normal terms. A representative of a given term behaviour is normal if it is the lowest-ranked representative of that behaviour that is composed of normal subterms.

\begin{definition}[Normal term]
\label{def:normalTerm}
    Define the set of \emph{normal terms} $\Normal \subseteq \A$ by induction on the rank. A term $a \in \Rk_{(i,j)}$ is said to be normal if:
    \begin{enumerate}[label=(\roman*)]
        \item \label{item:normalitySubterms} every subterm in $\subterm(a) \subseteq \Rk_{\prec(i,j)}$ is normal, and
        \item \label{item:normalityRank} there is no $b \in \Rk_{\prec(i,j)} \cap \Normal$ with $\interpr b = \interpr a$.
    \end{enumerate}
\end{definition}

Note that to define a normal term of rank $(i, j)$, we only refer to terms of rank smaller than $(i, j)$, hence the definition is sound.

\begin{example}
    The term illustrated in \Cref{fig:normalRepresentative} is normal, while the term illustrated in  \Cref{fig:someRepresentative} is not, because it has a higher rank.
\end{example}

We proceed with the key properties of normal thin terms: Existence and Uniqueness of normal representatives.

\subsection{Existence of Normal Representatives}
We begin with a technical lemma. In algebraic terms, it says that if $f$ is a function of $\A$, $g$ is a morphism with domain $(\A, \a)$ and $(b, f(b)) \in \ker(g)$ for all $b \in B \subseteq \A$, then $(a, f(a)) \in \ker(g)$ for all $a \in \A$ constructed from subterms in $B$.

\begin{lemma}
\label{lem:subtermPreservationImpliesTermPreservation}
    Let $f \colon \A \to \A$ and $B \subseteq \A$. Let $(C,\gamma)$ be an $(F+G)$-algebra and $g \colon (\A,\a) \to (C,\gamma)$ be an $(F+G)$-algebra morphism such that $g(b) = g(f(b))$ for all $b \in B$. Then for all $\bar b \in F(B) + G(B)$ we have $(g\circ \a)(\bar b) = (g \circ \a \circ (F+G)(f)) (\bar b)$.
\end{lemma}
\begin{proof}
     Without loss of generality, assume $B = \A$. For, otherwise, we could take:
    \begin{equation*}
            f'(a) \coloneqq \begin{cases}
                f(a) & \text{if $a \in B$} \\
                a & \text{otherwise}.
            \end{cases}
        \end{equation*}
    instead of $f$ and use the fact that, since $F+G$ preserves inclusions, $(F+G)(f)(\bar b) = (F+G)(f')(\bar b)$ for all $\bar b \in F(B) + G(B)$. Consider the following diagram:
    
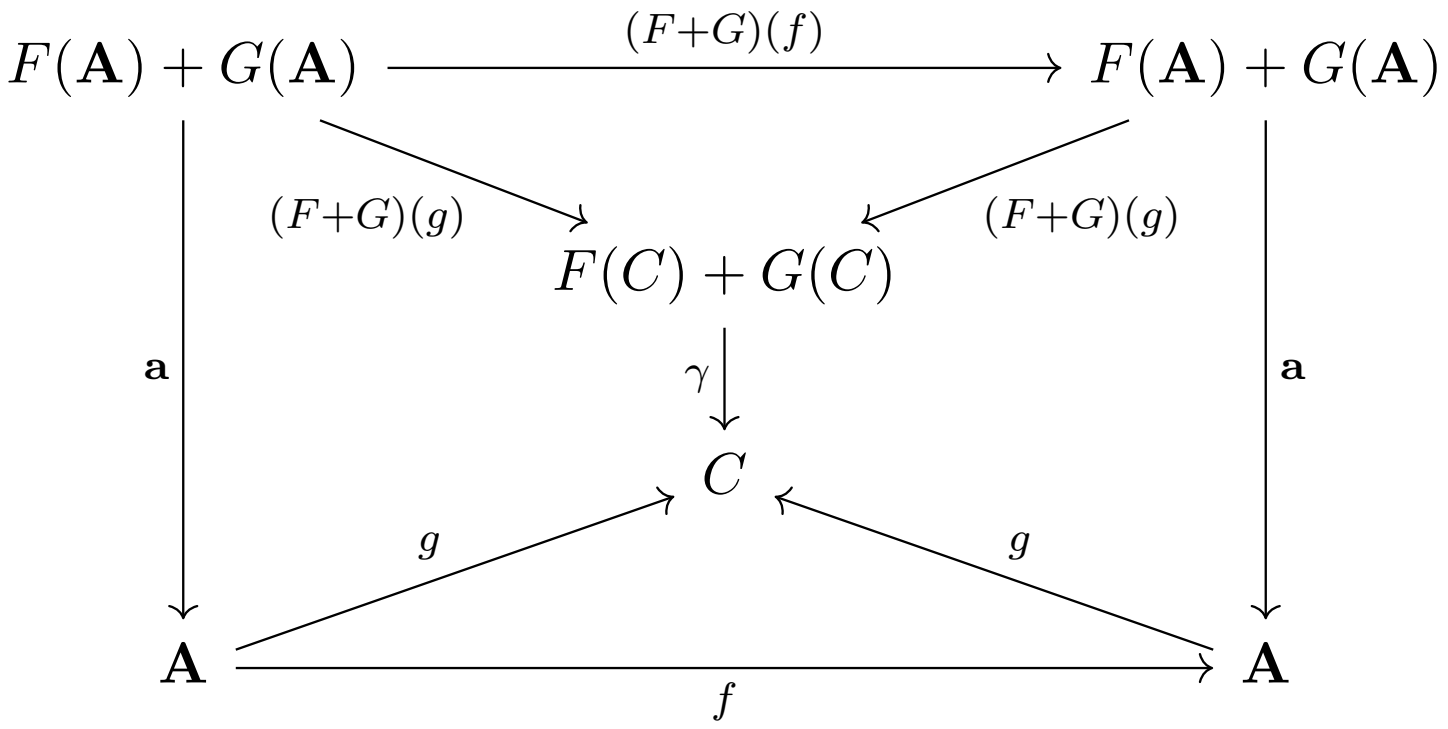
\begin{equation*}
        \begin{tikzcd} %
            {F(\A)+G(\A)} && {F(\A)+G(\A)} \\
            & {F(C)+G(C)} \\
            & C \\
            \A && \A
            \arrow["{(F+G)(g)}"'{pos=0.6}, from=1-1, to=2-2]
            \arrow["{(F+G)(g)}"{pos=0.6}, from=1-3, to=2-2]
            \arrow["{(F+G)(f)}", from=1-1, to=1-3]
            \arrow["g", from=4-1, to=3-2]
            \arrow["g"', from=4-3, to=3-2]
            \arrow["{f}"', from=4-1, to=4-3]
            \arrow["\gamma"', from=2-2, to=3-2]
            \arrow["\a", from=1-3, to=4-3]
            \arrow["\a"', from=1-1, to=4-1]
        \end{tikzcd}
    \end{equation*}
    The triangles commute by the assumption on $f$ and functoriality of $F+G$. The trapezia commute since $g$ is an $(F+G)$-algebra morphism. Hence all paths from the top-left $F(\A)+G(\A)$ to $C$ commute, from which the lemma follows. Note that the outer rectangle might not commute, because $f$ is not assumed to be an $(F+G)$-algebra morphism.
\end{proof}
We often apply this lemma with $g \coloneqq \interpr-$. In this case, the lemma says that if $f$ preserves the interpretation on $B$, then it preserves the interpretation of terms constructed from $B$.

\begin{theorem}[Existence of normal representatives]
\label{thm:existenceOfNormalTerms}
    There is a map $\normal\colon \A \to \Normal$ such that for all $a \in \A$, $\interpr a = \interpr{\normal(a)}$. Moreover, for all $a \in \A$, $\majrk(\normal(a)) \leq \majrk(a)$.
\end{theorem}
\begin{proof}
    For each pair of ordinals $(i, j)$, we define by induction on $(i, j)$ a map:
    \begin{equation*}
        \normal_{(i,j)}\colon \Rk_{(i,j)} \to \Majrk_{\leq i} \cap \Normal
    \end{equation*}
    with the property $\forall a \in \Rk_{(i,j)} \colon \interpr a = \interpr{\normal_{(i,j)}(a)}$. Suppose we have defined $\normal_{(i',j')}$ for every $(i',j') < (i,j)$. Let $a \in \Rk_{(i,j)}$ with $a = \a(\bar a)$ for some $\bar a \in (F+G)(\Rk_{\prec(i,j)})$. Define the function:
    \begin{align*}
        \normal_{\prec(i,j)}&\colon \Rk_{\prec(i,j)} \to \Majrk_{\leq i} \cap \Normal, \\
        \normal_{\prec(i,j)}(c) &\coloneqq \normal_{(i',j')}(c) \quad \text{where} \quad (i',j') \coloneqq \rk(c).
    \end{align*}
    Take $b \coloneqq (\a \circ (F+G)(\normal_{\prec(i,j)}))(\bar a)$. Then $b \in \a[(F+G)(\Normal)]$, so $b$ satisfies condition \labelcref{item:normalitySubterms} of normality. In order to show that $\interpr a = \interpr b$, we apply \lemref{lem:subtermPreservationImpliesTermPreservation} with $B \coloneqq \Rk_{\prec(i,j)}, f \coloneqq \normal_{\prec(i,j)}, g \coloneqq \interpr-$ to get:
    \begin{equation*}
        \interpr{a} = (\interpr- \circ \a)(\bar a) = (\interpr- \circ \a \circ (F+G)(\normal_{\prec(i,j)}))(\bar a) = \interpr{b}.
    \end{equation*}
    Next, we show that $b \in \Majrk_{\leq i}$. We consider two cases.
    \begin{itemize}
        \item Case 1, $a \in \Branch$. Then $\bar a \in F(\Rk_{\prec(i,j)})$ and $b = (\a_0 \circ F(\normal_{\prec(i,j)}))(\bar a)$. Since $F$ preserves inclusions, we know $F(\normal_{\prec(i,j)})(\bar a) \in F(\Majrk_{\leq i})$, while \obsref{obs:majorRankInclusions}~\labelcref{item:majorRankIncl4} gives us $\a_0[F(\Majrk_{\leq i})] \subseteq \Majrk_{\leq i}$, therefore $b \in \Majrk_{\leq i}$.
        \item Case 2, $a \in \Stream$. Then $\bar a \in G(\Majrk_{<i})$ and $b = (\a_1 \circ G(\normal_{\prec(i,j)}))(\bar a)$. Notice that $i = k + 1$ for some ordinal $k$. Now $G(\normal_{\prec(i,j)})(\bar a) \in G(\Majrk_{\leq k})$ and by \obsref{obs:majorRankInclusions}~\labelcref{item:majorRankIncl5}, $\a_1[G(\Majrk_{\leq k})] \subseteq \Majrk_{\leq k + 1} = \Majrk_{\leq i}$, therefore $b \in \Majrk_{\leq i}$.
    \end{itemize}
    
    We have proven that there exists an element $b \in \Majrk_{\leq i}$ with $\interpr b = \interpr a$ satisfying condition \labelcref{item:normalitySubterms} of normality, so we can define $\normal_{(i,j)}(a)$ to be any such $b$ of least rank.
    
    Finally, $\normal$ is taken to be the union of all $\normal_{(i,j)}$.
\end{proof}

\subsection{Uniqueness of Normal Representatives}

We first prove a lemma stating that if a stream of contexts evaluates to a normal term, then its tail also evaluates to a normal term with the same major rank.

\begin{lemma}
\label{lem:tailIsNormalWithSameMajRank}
    If $\a_1(\bar a) \in \Normal$, for $\bar a \in G(\A)$, then $\majrk(\a_1(\tail(\bar a))) = \majrk(\a_1(\bar a))$ and $\a_1(\tail (\bar a)) \in \Normal$.
\end{lemma}
\begin{proof}
    Assume towards a contradiction that there exists $b \in \A$ with $\interpr b = \interpr{\a_1 (\tail(\bar a))}$ and $\majrk(b) < \majrk(\a_1(\bar a))$. We have:
    \begin{align*}
        &\interpr{\a_1(\bar a)} \\
        & \hspace{5px} = (\interpr- \circ \a_0 \circ \trig_\A)(\head (\bar a), \a_1(\tail(\bar a))) & \text{(def.\ of $\y$ and $\interpr- = \beh_{(\A,\y)}$)}& \\
        & \hspace{5px} = (\balg \circ F(\interpr-) \circ \trig_\A)(\head (\bar a), \a_1(\tail(\bar a))) & \text{($\interpr-$ is $(F+G)$-alg.\ morph.)}& \\
        & \hspace{5px} = (\balg \circ \trig_\Z)((F'(\interpr-) \circ \head)(\bar a), \interpr{\a_1(\tail(\bar a))}) & \text{(naturality of $\trig$)}& \\
        & \hspace{5px} = (\balg \circ \trig_\Z)((F'(\interpr-) \circ \head)(\bar a), \interpr b) 
        & \text{(def.\ of $b$)}& \\
        & \hspace{5px} = (\balg \circ F(\interpr-) \circ \trig_\A)(\head(\bar a), b)  & \text{(naturality of $\trig$)}& \\
        & \hspace{7px} = \interpr{(\a_0 \circ \trig_\A)(\head(\bar a), b)} & \text{($\interpr-$ is $(F+G)$-alg. morph.)}&.
    \end{align*}
    Moreover:
    \begin{align*}
        & \majrk((\a_0 \circ \trig_\A)(\head (\bar a), b)) \\
        &\hspace{5px} = \max \{ \majrk(c) \mid c \in \Base_{F'}(\head (\bar a)) \cup \{b \} \} & \text{(\propref{prop:elemPropertiesOfDerivative} \labelcref{item:baseOfPlugin})}& \\
        &\hspace{5px} < \majrk(\a_1(\bar a)) & \text{($\majrk(b) < \majrk(\a_1(\bar a))$)}&,
    \end{align*}
    so by \thmref{thm:existenceOfNormalTerms}, there exists $c \coloneqq (\normal \circ \a_0 \circ \trig_\A)(\head (\bar a), b)) \in \Normal$ with $\interpr c = \interpr{\a_1(\bar a)}$ and: 
    \begin{equation*}
        \majrk(c) \leq \majrk((\a_0 \circ \trig_\A)(\head (\bar a), b)) < \majrk(\a_1(\bar a)).
    \end{equation*}
    This contradicts normality of $\a_1(\bar a)$. Hence there does not exist $b \in \A$ with:
    \begin{equation*}
        \interpr b = \interpr{\a_1(\tail(\bar a))} \quad \text{and} \quad \majrk(b) < \majrk(\a_1(\bar a)).
    \end{equation*}
    From the definition of major rank, we have $\majrk(\a_1(\tail(\bar a))) \leq \majrk(\a_1(\bar a))$, so the above statement implies:
    \begin{equation*}
        \forall b \in \A \qdot \interpr{b} = \interpr{\a_1(\tail(\bar a))} \to \majrk(b) \geq \majrk(\a_1(\bar a)) \geq \majrk(\a_1(\tail(\bar a))),
    \end{equation*}
    i.e., $\a_1(\tail(\bar a))$ has a least major rank among the terms with the same semantics.
    Together with $\minrk(\a_1(\tail(\bar a))) = 0$ we conclude that $\a_1(\tail(\bar a))$ satisfies condition \labelcref{item:normalityRank} of normality.
    Finally, $\a_1(\tail(\bar a))$ satisfies condition \labelcref{item:normalitySubterms} of normality, because:
    \begin{equation*}
        \subterm(\a_1(\tail(\bar a))) \subseteq \subterm(\a_1(\bar a)) \subseteq \Normal.
    \end{equation*}
\end{proof}

\begin{theorem}
\label{thm:uniquenessOfNormalTerms}
    For all $a, b \in \Normal$, if $\interpr a = \interpr b$ then $a = b$.
\end{theorem}
\begin{proof}
    We prove by induction on $(i, j)$ that if $a, b \in \Normal$ satisfy $\interpr a = \interpr b$ and $a \in \Rk_{(i,j)}$, then $a = b$. Suppose the property holds for $\Rk_{\prec(i,j)}$ and let $a, b \in \Normal$ satisfy $\interpr a = \interpr b$ and $a \in \Rk_{(i,j)}$. By condition \labelcref{item:normalityRank} of normality, $\rk(a) = \rk(b) = (i,j)$. We consider the following cases.
    \begin{itemize}
        \item Case 1, $a = \a_0(\bar a)$, $b = \a_1(\bar b)$, for some $\bar a \in F(\A)$, $\bar b \in G(\A)$. We show this case is impossible. From $\rk(a) = \rk(b)$ and $b \in \Stream$, it follows that $\minrk(a) = \minrk(b) = 0$. But since $a \in \Branch$, $\minrk(a) \geq 1$, which is a contradiction.
        \item Case 2, $a = \a_1(\bar a)$, $b = \a_0(\bar b)$, for some $\bar a \in G(\A)$, $\bar b \in F(\A)$. This case is symmetric to the previous one.
        \item Case 3, $a = \a_0(\bar a)$, $b = \a_0(\bar b)$, for some $\bar a, \bar b \in F(\A)$. Observe that:
        \begin{align*}
            F(\interpr-)(\bar a) &= (F(\interpr-) \circ \y)(a)
            & \text{(def.\ of $\y$)}& \\
            &= (F(\interpr-) \circ \y)(b)
            & \text{($\interpr- = \beh_{(\A,\y)}$)}& \\
            &= F(\interpr-)(\bar b)
            & \text{(def.\ of $\y$)}&.
        \end{align*}
        By the induction hypothesis, $\interpr-$ is monic on:
        \begin{equation*}
            \Base_F(\bar a) \cup \Base_F(\bar b) \subseteq \Rk_{\prec(i,j)} \cap \Normal,
        \end{equation*}
        so $F(\interpr-)$ is monic on $F(\Base_F(\bar a) \cup \Base_F(\bar b)) \ni \bar a, \bar b$. Now $F(\interpr-)(\bar a) = F(\interpr-)(\bar b)$ implies $\bar a = \bar b$, thus $a = b$.

        \item $a = \a_1(\bar a)$, $b = \a_1(\bar b)$, for some $\bar a, \bar b \in G(\A)$. 
        Our strategy is to show that $\interpr{\a_1(\bar a)} = \interpr{\a_1(\bar b)}$ implies $\head(\bar a) = \head(\bar b)$ and $\interpr{\a_1(\tail(\bar a))} = \interpr{\a_1(\tail(\bar b))}$. 
        In other words, we show that the kernel of $\interpr{-}\circ\a_1$ restricted to $\a_1^{-1}(\Normal\cap \Rk_{(i,j)})$ is a stream bisimulation. Then by stream coinduction
        $\interpr{\a_1(\bar{a})} = \interpr{\a_1(\bar{b})}$ will imply $\bar{a}=\bar{b}$, and so $a = b$.
         (See~\exref{ex:stream-coind} for stream bisimulation and coinduction.)

        We first prove that $\interpr{\a_1(\tail(\bar a))} = \interpr{\a_1(\tail(\bar b))}$. Observe that:
        \begin{align*}
            &\powerset(\interpr-)\big(\Base_{F'}(\head (\bar a)) \cup \{\a_1(\tail(\bar a))\}\big) \\
            &\hspace{6px}= (\powerset(\interpr-) \circ \Base_F \circ \trig_\A)(\head (\bar a), \a_1(\tail(\bar a)))
            & \text{(\propref{prop:elemPropertiesOfDerivative} \labelcref{item:baseOfPlugin})}& \\
            &\hspace{6px}= (\Base_F \circ F(\interpr-) \circ \trig_\A)(\head (\bar a), \a_1(\tail(\bar a)))
            & \text{(naturality of $\Base_F$)}& \\
            &\hspace{6px}= (\Base_F \circ F(\interpr-) \circ \y \circ \a_1)(\bar a)
            & \text{(def.\ of $\y$)}& \\
            &\hspace{6px}= (\Base_F \circ \z \circ \interpr- \circ \a_1)(\bar a))
            & \text{($\interpr-$ is $F$-coalg.\ morph.)}& \\
            &\hspace{6px}= (\Base_F \circ \z \circ \interpr- \circ \a_1)(\bar b))
            & \text{($\interpr{\a_1(\bar a)} = \interpr{\a_1(\bar b)}$)}& \\
            &\hspace{6px}= \hdots \\
            &\hspace{6px}= \powerset\big(\interpr-)(\Base_{F'}(\head (\bar b)) \cup \{\a_1(\tail(\bar b))\}\big)
            & \text{(as above)}&.
        \end{align*}
        Consequently, there exists:
        \begin{equation*}
            b_0 \in \Base_{F'}(\head(\bar b)) \cup \{\a_1(\tail(\bar b))\} \quad \text{such that} \quad \interpr{b_0} = \interpr{\a_1(\tail(\bar a))}.
        \end{equation*}
        By condition \labelcref{item:normalitySubterms} of normality and \lemref{lem:tailIsNormalWithSameMajRank}, respectively, we know $b_0 \in \Normal$.
        Again by \lemref{lem:tailIsNormalWithSameMajRank}, $\majrk(\a_1(\tail(\bar a))) = \majrk(\a_1(\bar a)) = i$ and $\a_1(\tail(\bar a)) \in \Normal$. Hence, by condition \labelcref{item:normalityRank} of normality:
        \begin{equation*}
            \majrk(\a_1(\tail(\bar a))) = \majrk(b_0) = i.
        \end{equation*}
        Since every $b_1 \in \Base_{F'}(\head(\bar b))$ has $\majrk(b_1) < \majrk(\a_1(\bar b)) = i$, this implies $b_0 \notin \Base_{F'}(\head(\bar b))$ and so $b_0 = \a_1(\tail(\bar b))$. Thus $\interpr{\a_1(\tail(\bar a))} = \interpr{\a_1(\tail(\bar b))}$.

        Next, we prove that $\head(\bar a) = \head(\bar b)$. Observe that:
        \begin{align*}
            &(F(\interpr-) \circ \trig_\A)(\head(\bar a), \a_1(\tail(\bar a))) \\
            &\hspace{6px} = \hdots \\
            &\hspace{6px} =  (\z \circ \interpr- \circ \a_1)(\bar a)
            & \text{(see above derivation)}& \\
            &\hspace{6px} = (\z \circ \interpr- \circ \a_1)(\bar b)
            & \text{($\interpr{\a_1(\bar a)} = \interpr{\a_1(\bar b)}$)}& \\
            &\hspace{6px} = (F\interpr- \circ \trig_\A)(\head(\bar b), \a_1(\tail(\bar b)))
            & \text{(def.\ of $\y$ and $\interpr- = \beh_{(\A,\y)}$)}& \\
            &\hspace{6px} = \trig_\Z(F'(\interpr-)(\head(\bar b)), \interpr{\a_1(\tail(\bar b))}) 
            & \text{(naturality of $\trig$)}& \\
            &\hspace{6px} = \trig_\Z(F'(\interpr-)(\head(\bar b)), \interpr{\a_1(\tail(\bar a))})
            & \text{($\interpr{\a_1(\tail(\bar a))} = \interpr{\a_1(\tail(\bar b))}$)}& \\
            &\hspace{6px} = (F(\interpr-) \circ \trig_\A)(\head(\bar b), \a_1(\tail(\bar a)))
            & \text{(naturality of $\trig$)}& .
        \end{align*}
        By the induction hypothesis, $\interpr-$ is monic on:
        \begin{equation*}
            \Base_{F'}(\head(\bar a)) \cup \Base_{F'}(\head(\bar b))\subseteq \Majrk_{<i} \cap \Normal.
        \end{equation*}
        Moreover, the fact that $\a_1(\tail(\bar a))$ is normal of major rank $i$ ensures that:
        \begin{equation*}
            \interpr{\a_1(\tail(\bar a))} \neq \interpr c \quad \text{for all } c \in \Base_{F'}(\head(\bar a)) \cup \Base_{F'}(\head(\bar b)), 
        \end{equation*}
        for otherwise we would get a violation of condition \labelcref{item:normalityRank} of normality.
        Therefore $\interpr-$ is also monic on:
        \begin{equation*}
            \Base_{F'}(\head(\bar a)) \cup \Base_{F'}(\head(\bar b))) \cup \{\a_1(\tail(\bar a))\}.
        \end{equation*}
        Now observe that:
        \begin{itemize}
            \item $F(\interpr-)$ is monic on $B \coloneqq F\big(\Base_{F'}(\head(\bar a)) \cup \Base_{F'}(\head(\bar b)) \cup \{\a_1(\tail(\bar a))\}\big)$;
            \item $\trig_\A(\head(\bar a), \a_1(\tail(\bar a))) \in B$, by \propref{prop:elemPropertiesOfDerivative} \labelcref{item:baseOfPlugin};
            \item $\trig_\A(\head(\bar b), \a_1(\tail(\bar a))) \in B$, by \propref{prop:elemPropertiesOfDerivative} \labelcref{item:baseOfPlugin};
            \item $(F(\interpr-) \circ  \trig_\A)(\head(\bar a), \a_1(\tail(\bar a))) = (F(\interpr-) \circ \trig_\A)(\head(\bar b), \a_1(\tail(\bar a)))$, proved above.
        \end{itemize}
        Thus $\trig_\A(\head(\bar a), \a_1(\tail(\bar a))) = \trig_\A(\head(\bar b), \a_1(\tail(\bar a)))$. But since $\a_1(\tail(\bar a))$ is not in $\Base_{F'}(\head(\bar a))$, \propref{prop:elemPropertiesOfDerivative} \labelcref{item:headInjectivityForPlugin} implies that $\head(\bar a) = \head(\bar b)$.
    \end{itemize}
\end{proof}

\begin{corollary}
\label{cor:normal-surj}
For all $a \in \Normal$, $\normal(a)=a$. Hence $\normal \colon \A \to \Normal$ is surjective.    
\end{corollary}
\begin{proof}
    Let $a \in \Normal$. By Existence of normal representatives, \thmref{thm:existenceOfNormalTerms}, we have $\interpr{\normal(a)} = \interpr{a}$. By Uniqueness of normal representatives, \thmref{thm:uniquenessOfNormalTerms}, this implies $\normal(a)=a$. 
\end{proof}


\section{Relating Thin Coalgebras and Term Behaviours}
\label{sec:thinCoalgVsThinTermBehaviour}

The aim of this section is to make a precise connection between thin coalgebras and term behaviours: we show in \thmref{thm:thinIFFrepresentable} that an $F$-coalgebra state is thin if and only if its behaviour is a term behaviour. This gives us two perspectives on the thinness property: the first is combinatorial and comes from directly interpreting the definition of infinite paths; the second is structural, it tells us how thin behaviours can be constructed from our syntax. Compare this to the characterisation of thin trees in \cite[Prop 6.12]{Skrzypczak:2016} 
via skeletons: a tree is thin if and only if it has a skeleton. Thus our thin terms serve as a more general and systematic way to express the idea behind skeletons.

By \propref{prop:morphismsPreservePathCount}, we have that a state in an arbitrary $F$-coalgebra is thin precisely when its behaviour is thin. Hence it suffices to prove that thin behaviours, i.e., states of $(\Z, \z)$ with countably many infinite paths, coincide with term behaviours, i.e., states of $(\Z, \z)$ with a term representative. We begin by showing that term behaviours are thin behaviours.

The following lemma conveys that if we split the successors of a state into a context together with a next state, then any successor occurring at least twice must also occur in that context.

\begin{lemma}
\label{lem:successorInContextOrMult1}
    Let $(X,\xi)$ be an $F$-coalgebra, $x \in X$ and $\xi(x) = \trig_X(\bar x', x_0)$. 
    For all $(y, k) \in \Suc(x)$, we have $y \in \Base_{F'}(\bar x')$ or $k = 0$.
\end{lemma}
\begin{proof}
    Recall that, by \propref{prop:elemPropertiesOfDerivative} \labelcref{item:baseOfPlugin}, $\Base_F(\xi(x)) = \Base_{F'}(\bar x') \cup \{ x_0 \}$. 
    Hence, for every successor $y$ of $x$, if $y \notin \Base_{F'}(\bar x')$ then $y=x_0$ and $y$ has multiplicity $1$.   
\end{proof}

\begin{proposition}
\label{prop:thinImpliesCountableTraces}
   If $z \in \Z$ is a term behaviour, then $z$ is thin behaviour, i.e., $z \in \thin \Z$. 
\end{proposition}
\begin{proof}
    By definition, the term behaviour $z$ has a representative $a\in \A$. We prove by induction on the rank of $a\in \A$ that $\InfPath(\interpr a)$ is countable. Suppose $a \in \Rk_{(i,j)}$ and that the property holds for all terms in $\Rk_{\prec(i,j)}$.
    \begin{itemize}
        \item Case $a = \a_0(\bar a)$ for some $\bar a \in F(\A)$. By the definition of rank, we have $\bar a \in F(\Rk_{\prec(i,j)})$, so the induction hypothesis holds for all terms in $\Base_F(\bar a)$. Since $F(\interpr-)(\bar a) = \z(z)$, for every successor $z'$ of $z$ there exists $b \in \Base_F(\bar a)$ with $z' = \interpr{b}$. Hence, by the induction hypothesis, $\InfPath(z')$ is countable. Now:
        \begin{equation*}
            \InfPath(z) = \bigcup_{(y,k) \in \Suc(z)} (z k) \cdot \InfPath(y)
        \end{equation*}
        is a countable union of countable sets, because $\Suc(z)$ is countable (this follows from the fact that analytic functors are finitary). Therefore $z$ is thin.
        \item Case $a = \a_1(\bar a)$ for some $\bar a \in G(\A)$. By the definition of rank, we have $\bar a \in G(\Rk_{\prec(i,j)})$, so the induction hypothesis holds for all terms in $\Base_G(\bar a)$. We have:
        \begin{equation*}
            z = \interpr a = (\interpr- \circ \a_1)(\bar a) = (\balg_1 \circ G(\interpr-)) (\bar a).
        \end{equation*}
        Let $\bar z \coloneqq G(\interpr-)(\bar a)$, $\bar z'_n \coloneqq (\head \circ \tail^{n})(\bar z)$ and $z_n \coloneqq (\balg_1 \circ \tail^n)(\bar z)$ for every $n \in \omega$. From the definition of $\balg$ it follows that:
        \begin{equation*}
            \z(z_n) = \trig_\Z(\bar z'_n, z_{n+1}).
        \end{equation*}
        We write $(z_n0)_{n \in \omega}$ for the path $z_0 0 z_1 0 z_2 \dotsc$.
        It follows from \lemref{lem:successorInContextOrMult1} that:
        \begin{equation*}
            \InfPath(z) = \{ (z_n0)_{n \in \omega} \} \: \cup 
            \bigcup_{n \in \omega} \bigcup_{\substack{(y, k) \in \Suc(z_n) \\ y \in \Base(\bar z'_n)}} (z_m 0)_{m < n} \cdot (z_nk) \cdot \InfPath(y).
        \end{equation*}
        This is because every infinite path from $z$ is either equal to $(z_n0)_{n \in \omega}$, or it diverges from it after $n$ many successors by going to $y \in \Base_{F'}(\bar z'_n)$. Now, by the inductive hypothesis, all $\InfPath(y)$ in the above union are countable. Since all $\Base_{F'}(\bar z'_n)$ are countable, we obtain $\InfPath(z)$ as a countable union of countably many paths. Therefore $z$ is thin.
    \end{itemize}
\end{proof}

Conversely, we show by contraposition that thin elements of the final $F$-coalgebra have a term representative.
That is, we show that if $z \in \Z$ does not have a term representative, i.e., $z \notin \terbe$, then there are uncountably many infinite paths starting from $z$. To this effect, we draw inspiration from the proof of Prop. 6.11 from \cite{Skrzypczak:2016}~($\Rightarrow$) 
and prove that
$\InfPath(z)$ contains a path structure similar to the full binary tree.
We obtain this path structure by iteratively constructing longer and longer finite paths, which become infinite paths in the limit. We begin with a technical result that helps us compute $\balg_1$ via the plug-in operation.

\begin{lemma}
\label{lem:sequencesOfContextsInZ}
    If $(z_m)_{m\in\omega} \in \Z^\omega$ and $(\bar z'_{m})_{m > 0} \in F'(\Z)^\omega$ satisfy $\trig_\Z(\bar z'_{m+1},z_{m+1}) = \z(z_m)$, for all $m \in \omega$, then $\balg_1((\bar z'_m)_{m > 0}) = z_0$.
\end{lemma}
\begin{proof}
    The key idea is to show that $z_n$ is bisimilar to $\balg_1( (\bar z_m')_{m > n})$, for all $n \in \omega$. More concretely, we show that there exists an $F$-coalgebra $(R, \rho)$ such that $R \subseteq \Z \times (\Z+G(\Z))$, $(z_n, \inj2((\bar z_m')_{m > 0})) \in R$, for all $n \in \omega$, and the following two squares commute:
    \begin{equation*}
        \begin{tikzcd}
        	\Z & R & & \Z \\
        	F(\Z) & F(R) & & F(\Z)
        	\arrow["\z"', from=1-1, to=2-1]
        	\arrow["\prj1"', from=1-2, to=1-1]
        	\arrow["{[\id_\Z,\balg_1] \circ \prj2}", from=1-2, to=1-4]
        	\arrow["\rho", from=1-2, to=2-2]
        	\arrow["\z", from=1-4, to=2-4]
        	\arrow["{F(\prj1)}", from=2-2, to=2-1]
        	\arrow["{F([\id_\Z,\balg_1] \circ \prj2)}"', from=2-2, to=2-4]
        \end{tikzcd}
    \end{equation*}
    Then the desired equality $z_0 = \balg_1((\bar z_m')_{m > 0})$ will follow from the fact that bisimilar elements of the final $F$-coalgebra $(\Z, \z)$ are equal (cf.~\thmref{thm:F-coinduction}).
    
    We define $(R, \rho)$ as follows:
    \begin{align*}
        R &\coloneqq \{ (z, \inj1(z)) \mid z \in \Z \} \cup \{ (z_n, \inj2((\bar z_m')_{m > n})) \mid n \in \omega \}, \\
        \rho(z, \inj1(z)) &\coloneqq (F(\langle \id_\Z, \inj1 \rangle) \circ \z)(z), \\
        \rho(z_n, \inj2((\bar z_m')_{m > n})) &\coloneqq \trig_R\big(F'(\langle \id_\Z, \inj1 \rangle)(\bar z_{n+1}'),(z_{n+1}, \inj2((\bar z_m')_{m > n+1}))\big).
    \end{align*}
    To show that the two squares commute, firstly, let $z \in \Z$. For the left square, we have:
    \begin{equation*}
        (F(\prj1) \circ \rho)(z, \inj1(z)) = (F(\prj1) \circ F(\langle \id_\Z, \inj1 \rangle) \circ \z)(z) = \z(z) = (\z \circ \prj1)(z, \inj1(z)),
    \end{equation*}
    and for the right square, we have:
    \begin{multline*}
        (F([\id_\Z, \balg_1] \circ \prj2) \circ \rho)(z, \inj1(z)) = (F([\id_\Z, \balg_1] \circ \prj2) \circ F(\langle \id_\Z, \inj1 \rangle) \circ \z)(z) \\
        = \z(z) = (\z \circ [\id_\Z, \balg_1]\circ \prj2)(z, \inj1(z)).
    \end{multline*}
    Secondly, let $n \in \omega$. We have:
    \begin{align*}
        &(F(\prj1) \circ \rho)(z_n, \inj2((\bar z_m')_{m > n})) \\
        &\hspace{5px} = (F(\prj1) \circ \trig_R)(F'(\langle \id_\Z, \inj1 \rangle)(\bar z_{n+1}'), (z_{n+1}, \inj2((\bar z_m')_{m > n+1}))) & \text{(def.\ of $\rho$)}& \\
        &\hspace{5px} = \trig_\Z((F'(\prj1) \circ F'(\langle \id, \inj1 \rangle))(\bar z_{n+1}'), \prj1((z_{n+1}, \inj2((\bar z_m')_{m > n+1})))) & \text{($\trig$ is natural)}& \\
        &\hspace{5px} = \trig_\Z(\bar z_{n+1}', z_{n+1}) \\
        &\hspace{5px} = \z(z_n) & \text{(assumption)}&\\
        &\hspace{5px} = (\z \circ \prj1)((z_{n}, \inj2((\bar z_m')_{m > n}))),
    \end{align*}
    and
    \begin{align*}
        &(F([\id_\Z, \balg_1] \circ \prj2) \circ \rho)(z_n, \inj2((\bar z_m')_{m > n})) \\
        & \hspace{5px} = (F([\id_\Z, \balg_1]) \circ F(\prj2) \circ \trig_R)\big(F'(\langle \id_\Z, \inj1 \rangle)(\bar z_{n+1}'),  \\
        & \hspace{5px}  \hspace{137px} (z_{n+1}, \inj2((\bar z_m')_{m > n+1}))\big) & \text{(def.\ of $\rho$)}& \\
        & \hspace{5px} = (F([\id_\Z, \balg_1]) \circ \trig_R)\big(F'(\inj1)(\bar z_{n+1}'), \inj2((\bar z_m')_{m > n+1})\big) & \text{($\trig$ is natural)}& \\
        & \hspace{5px} = \trig_\Z(\bar z_{n+1}', \balg_1((\bar z_m')_{m > n+1}))  & \text{($\trig$ is natural)}& \\
        & \hspace{5px} = (\z \circ \balg_1)((\bar z_m')_{m > n}) & \text{(coherence of $(\Z, \balg)$)}& \\
        & \hspace{5px} = (\z \circ [\id_\Z, \balg_1] \circ \prj2)(z_n, \inj2((\bar z_m')_{m > n})),
    \end{align*}
    where, in order to use coherence for the fourth equality, we notice that $\balg_0 = \z^{-1}$.
\end{proof}

The next lemma constitutes the step of the iterative process that will allow us to construct uncountably many paths from a behaviour without a representative. Recall that $\terbe$ denotes the set of term behaviours.

\begin{lemma}
\label{lem:twoNonThinChildren}
    Let $z \in \Z \setminus \terbe$. Then there exists a finite path from $z$ to some $z_0$ and two distinct pairs $(z_1,k_1), (z_2,k_2) \in \Suc(z_0)$ with $z_1, z_2 \notin \terbe$.
\end{lemma}
\begin{proof}
    Assume towards a contradiction that $z \notin \terbe$ and for every finite path from $z$ to some $z_0$, there is at most one pair $(z_1, k_1) \in \Suc(z_0)$ with $z_1 \notin \terbe$. We build by induction an infinite path $(z_0k_1z_1 \dotsc) \in \InfPath(z)$, with $z_n \notin \terbe$ for all $n \in \omega$, as follows:
    \begin{itemize}
        \item $z_0 \coloneqq z$.
        \item 
        Suppose $z_n$ is defined and $z_n \notin \terbe$. By assumption, $\Suc(z_n)$ contains at most one pair $(y, l)$ with $y \notin \terbe$. 
        We show that there exists exactly one such pair. Indeed, if we assumed that all successors of $z_n$ have a representative, it would imply $\z(z_n) \in F(\terbe)$, so by fixing some $f\colon \terbe \to \A$ with $\interpr- \circ f = \id_{\terbe}$, we would get:
        \begin{align*}
            &(\interpr- \circ \a_0 \circ F(f) \circ \z)(z_n) \\
            &\hspace{5px} = (\balg_0 \circ F(\interpr-) \circ F(f) \circ \z)(z_n) & \text{($\interpr-$ is $(F+G)$-alg.\ morph.)}& \\
            & \hspace{5px} = (\balg_0 \circ \z)(z_n) & \text{(choice of $f$)}& \\
            &\hspace{5px} = z_n & \text{($\balg_0 = \z^{-1}$)}.&
        \end{align*}
        But this would contradict $z_n \notin  \terbe$. Hence $\Suc(z_n)$ contains exactly one pair $(y, l)$ with $y \notin \terbe$ and necessarily, $l = 0$. We set $k_{n+1} \coloneqq 0$
        and $z_{n+1} \coloneqq y$.
    \end{itemize}
    Now for every $n \in \omega$, we have $z_{n+1} \in \Base_F(\z(z_n))$, hence (by \propref{prop:elemPropertiesOfDerivative} \labelcref{item:existenceForPlugin}) there exists $\bar z'_{n+1} \in F'(\Z)$ with $\trig_\Z(\bar z'_{n+1},z_{n+1}) = \z(z_n)$. 
    Notice that $z_{n+1} \notin \Base_{F'}(\bar z'_{n+1})$, because if we assumed otherwise, this would imply that $z_{n+1}$ is a successor of $z_n$ with multiplicity at least $2$ (by \lemref{lem:successorInContextOrMult1}), thus $(z_{n+1}, 0), (z_{n+1}, 1) \in \Suc(z_n)$, contradicting our assumption about $z_n$. 
    Hence $\Z \setminus \terbe$ and $\Base_{F'}(\bar z'_{n+1})$ are disjoint. Therefore
    $\bar z'_{n+1} \in F'(\terbe)$ for all $n \in \omega$, and so $(\bar z'_n)_{n\in\omega} \in G(\terbe)$. Now, by \lemref{lem:sequencesOfContextsInZ}, $\balg_1((\bar z'_{n})_{n\in\omega}) = z_0$. Hence:
    \begin{equation*}
        (\interpr- \circ \a_1 \circ G(f))((\bar z'_n)_{n\in\omega}) = \\
        (\balg_1 \circ G(\interpr-) \circ  G(f))((\bar z'_n)_{n\in\omega}) =
        \balg_1((\bar z'_n)_{n\in\omega}) = z,
    \end{equation*}
    which contradicts $z_0 = z \notin \terbe$.
\end{proof}

We now have the ingredients necessary to adapt the proof of Prop. 6.11 from \cite{Skrzypczak:2016}~($\Rightarrow$) to our setting.

\begin{proposition}
\label{prop:countableTracesImpliesThin}
    If $z$ is an element of $(\thin \Z, \thin \z)$, then $z$ is a term behaviour.
\end{proposition}
\begin{proof}
    We reason by contraposition. Suppose $z \notin \terbe$. By \lemref{lem:twoNonThinChildren}, there exists $z_0, z_1, z_2 \in Z$ such that there is a path from $z$ to $z_0$, and $(z_1,k_1),(z_2,k_2) \in \Suc(z_0)$ are distinct pairs with $z_1, z_2 \notin \terbe$. Hence, there exist two finite paths, from $z$ to $z_1$ and from $z$ to $z_2$, respectively, such that neither path is a prefix of the other. By applying \lemref{lem:twoNonThinChildren} again at $z_1$ and at $z_2$, we get four finite paths: 1) $z \dotsc z_1 \dotsc z_{11}$, 2) $z \dotsc z_1, \dotsc z_{12}$, 3) $z \dotsc z_2 \dotsc z_{21}$ and 4) $z \dotsc z_2 \dotsc z_{22}$, for some $z_{11}, z_{12}, z_{21}, z_{22} \notin \terbe$. Again, none of these paths is a prefix of any other path. After repeating this process for $\omega$ steps, we obtain uncountably many distinct infinite paths from $z$.
\end{proof}

By combining the two propositions above, we arrive at the correspondence between the two notions of thinness.

\begin{theorem}
\label{thm:thinIFFrepresentable}
    Let $(X,\xi)$ be an $F$-coalgebra and $x \in X$. Then $x$ is thin in $(X,\xi)$ if and only if its behaviour is a term behaviour in $\terbe$.
\end{theorem}
\begin{proof}
    By \propref{prop:morphismsPreservePathCount}, $x$ is thin in $(X,\xi)$ if and only if $\beh_{(X,\xi)}(x)$ is thin in $(\Z,\z)$. By \propref{prop:thinImpliesCountableTraces,prop:countableTracesImpliesThin}, the latter is equivalent to $\beh_{(X,\xi)}(x)$ being a term behaviour.
\end{proof}

This shows that term behaviour and thin behaviour coincides:

\begin{corollary}
  Let $(\thin \Z, \thin \z)$ be the final thin $F$-coalgebra.
  Then $\thin \Z = \terbe$.
\end{corollary}

From now on we will refer to elements in $\terbe$ (or, equivelently, in $\thin \Z)$ as
\emph{thin behaviours}. 
The above corollary, together with Corollary~\ref{cor:thinbeh} where we defined
the thin behaviour function $\tbeh$ via finality of $(\thin \Z, \thin \z)$,
now enables us to define a measure of the thinness of any given thin $F$-coalgebra.  

\begin{definition}
\label{def:thinRankCoalg}
    Let $(X,\xi)$ be a thin $F$-coalgebra and $x \in X$.
    The \emph{rank} of $x$, denoted $\rk(x)$, is the rank of the normal representative of $\tbeh_{(X,\xi)}(x)$.
\end{definition}

The above definition provides a measure of thinness of a thin element in an $F$-coalgebra. This opens up the possibility of proving properties of thin elements by induction on their rank.


\section{Axiomatisation of Thin Behaviours}
\label{sec:axiomatisationThinBeh}

In this section, we show that the coherence equation \eqref{eq:plugging} (from \defref{def:coherence}) axiomatises thin behaviours.
We define $\quotrel$ as the congruence generated by \eqref{eq:plugging} and consider the quotient $\quotmap \colon (\A, \a) \to (\Aquot, \aquot)$ of $(\A, \a)$ by $\quotrel$. We use the following strategy:
\begin{itemize}
    \item We prove that $\quotrel$
    is \emph{sound} for the semantics $\interpr-$, i.e., $a \quotrel b$ implies $\interpr a = \interpr b$ (\thmref{thm:soundnessOfQuot}). We do this by showing that $\interpr-\colon (\A, \a) \to (\Z, \z)$ factors through $\quotmap$. This will follow from the fact that $(\Aquot, \aquot)$ is an initial coherent algebra (\lemref{lem:quotientInitialCoherent}).

    \item We show that $\quotrel$ 
    is \emph{complete} for the semantics $\interpr-$, i.e., $\interpr a = \interpr b$ implies $a \quotrel b$. The proof relies on the property that every term $a \in \A$ can be \emph{normalised}, i.e., $a \quotrel \normal(a)$ (\thmref{thm:normalisation}). This will imply that if $\interpr a = \interpr b$, then $a$ and $b$ normalise to the same normal term.
\end{itemize}

As a consequence of soundness and completeness, we will arrive at our main result \corref{cor:thinImageAndQuotientIsomorphic}: the quotient $\interpr-\colon (\A, \a) \to (\thin \Z, \thin \z)$ is isomorphic to the quotient $\quotmap \colon (\A, \a) \to (\Aquot, \aquot)$ and hence thin behaviours $\thin \Z$ admit an inductive structure.

The quotient of $(\A,\a)$ by equation \eqref{eq:plugging} is formally defined as a coequalizer in the category $\Alg(F+G)$, in the following way.
Given a set $X$, we let $\Free(X)$ denote the free $(F+G)$-algebra over $X$, and
given an $(F+G)$-algebra $(C,\gamma)$ and a function $f\colon X \to C$, 
we let $\frext{f} \colon \Free(X) \to (C,\gamma)$ denote the free extension of $f$.
Note that free $(F+G)$-algebras exist due to \cite[Theorem~6.10]{AdamekMiliusMoss2018:FixedPointsOfFunctors}.

\begin{definition}
\label{def:equationQuotient}
    Denote by $\quotmap\colon (\A, \a) \to (\Aquot, \aquot)$ the coequaliser of the arrows $\frext{\a_1}$ and $\frext{(\a_0 \circ \branch_\a)}$ in $\Alg(F+G)$, as shown below. For $a, b \in \A$, we write $a \quotrel b$ if $\quotmap(a) = \quotmap(b)$.
    \begin{equation*}
        \begin{tikzcd}
        	{\Free(G(\A))} & (\A,\a) & {(\Aquot, \aquot)}
        	\arrow["\frext{\a_1}", shift left, from=1-1, to=1-2]
        	\arrow["\frext{(\a_0 \circ \branch_\a)}"', shift right, from=1-1, to=1-2]
        	\arrow["\quotmap", from=1-2, to=1-3]
        \end{tikzcd}
    \end{equation*}
\end{definition}

\subsection{Soundness of Coherence}

\begin{lemma}
\label{lem:quotientInitialCoherent}
    The quotient $(\Aquot, \aquot)$ is an initial coherent $(F+G)$-algebra.
\end{lemma}

\begin{proof}
    We first show that the quotient is coherent. To see this we calculate:
    \begin{align*}
        \aquot_0 \circ \branch_{\aquot} \circ G(\quotmap) &= \aquot_0 \circ F(\quotmap) \circ \branch_{\a} & \text{(\lemref{lem:branchFG})}& \\
        &= \quotmap \circ \a_0 \circ \branch_\a & \text{($\quotmap$ is $(F+G)$-alg.\ morph.)}&  \\
        &= \quotmap \circ \a_1 & \text{(def.\ of $\quotmap$)}& \\
        &= \aquot_1 \circ G (\quotmap) & \text{($\quotmap$ is $(F+G)$-alg.\ morph.)}&. 
    \end{align*}
    Because $\quotmap$ is surjective, we have that $G(\quotmap)$ is also surjective, and thus we can conclude that $\aquot_0 \circ \branch_{\aquot} = \aquot_1$ as required. 
    
    Now let $(C,\gamma)$ be a coherent $(F+G)$-algebra, i.e., $\gamma_1 = \gamma_0 \circ \branch_\gamma$.
    We will show that the initial $(F+G)$-algebra morphism
    $\ev_{(C,\gamma)} \colon (\A,\a) \to (C,\gamma)$ coequalises $\frext{\a_1}$ and $\frext{(\a_0 \circ \branch_\a)}$, i.e.,
    $\ev_{(C,\gamma)} \circ \frext{\a_1} = \ev_{(C,\gamma)} \circ \frext{(\a_0 \circ \branch_\a)}$.
    Consider the following diagram:
    \begin{equation*}
        \begin{tikzcd}
        	\A & {G(\A)} & {G(C)} & C \\
        	& {F(\A)} & {F(C)}
        	\arrow["{\ev_{(C,\gamma)}}"{description}, curve={height=-30pt}, from=1-1, to=1-4]
        	\arrow["{\a_1}"', from=1-2, to=1-1]
        	\arrow["{G(\ev_{(C,\gamma)})}", from=1-2, to=1-3]
        	\arrow["{\branch_\a}", from=1-2, to=2-2]
        	\arrow["{\gamma_1}", from=1-3, to=1-4]
        	\arrow["{\branch_\gamma}", from=1-3, to=2-3]
        	\arrow["{\a_0}", from=2-2, to=1-1]
        	\arrow["{F(\ev_{(C,\gamma)})}"', from=2-2, to=2-3]
        	\arrow["{\gamma_0}"', from=2-3, to=1-4]
        \end{tikzcd}
    \end{equation*}
    The middle square commutes by \lemref{lem:branchFG}, the triangle on the right commutes since $(C,\gamma)$
    is coherent, and the upper crescent and the outer shape commute since $\ev_{(C,\gamma)}$ is an $(F+G)$-algebra morphism.
    (The left triangle need not commute.)
    It follows that:
    \begin{equation*}
        \ev_{(C,\gamma)} \circ {\a_1} = \ev_{(C,\gamma)} \circ {(\a_0 \circ \branch_\a)},
    \end{equation*}
    that is, all
    generator pairs of the congruence are identified by $\ev_{(C,\gamma)}$.
    By the uniqueness of free extensions,
    it follows that
    $\ev_{(C,\gamma)} \circ \frext{\a_1} = \ev_{(C,\gamma)} \circ \frext{(\a_0 \circ \branch_\a)}$.
    Hence $\ev_{(C,\gamma)}\colon (\A,\a) \to (C,\gamma)$ is a cocone for the coequalizer $\quotmap\colon (\A,\a) \to (\Aquot,\aquot)$, so by the universal property, we obtain a unique $(F+G)$-algebra morphism:
    \begin{equation*}
        \overline{\ev_{(C,\gamma)}} \colon (\Aquot,\aquot) \to (C,\gamma) \quad \text{such that} \quad \overline{\ev_{(C,\gamma)}} \circ \quotmap = \ev_{(C,\gamma)}.
    \end{equation*}
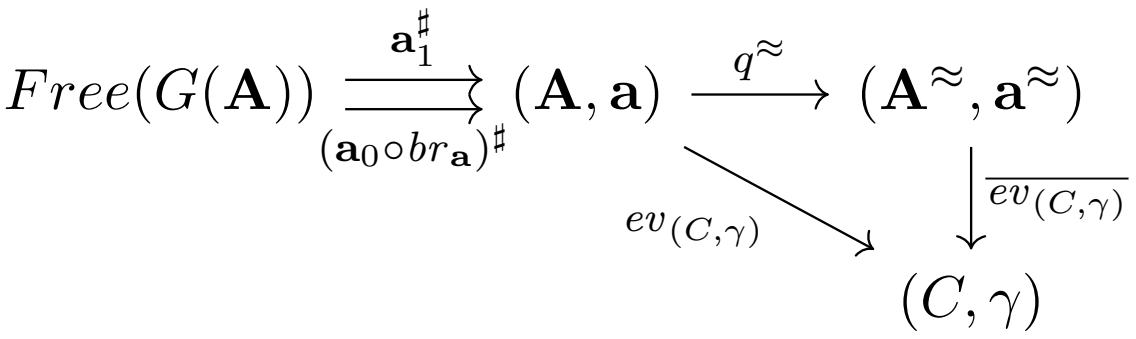
    \begin{equation*}
        \begin{tikzcd}
            {Free(G(\A))} & {(\A,\a)} & {(\Aquot,\aquot)} \\
            && (C,\gamma)
            \arrow["{\frext{(\a_0 \circ\branch_\a)}}"', shift right, from=1-1, to=1-2]
            \arrow["{\frext{\a_1}}", shift left, from=1-1, to=1-2]
            \arrow["\quotmap", from=1-2, to=1-3]
            \arrow["\ev_{(C,\gamma)}"', from=1-2, to=2-3]
            \arrow["{\overline{\ev_{(C,\gamma)}}}", from=1-3, to=2-3]
        \end{tikzcd}
    \end{equation*}
    Since $\ev_{(C,\gamma)}$ is unique and $\quotmap$ is an epi, $\overline{\ev_{(C,\gamma)}}$ is a unique $(F+G)$-algebra morphism from 
    $(\Aquot,\aquot)$ to $(C,\gamma)$.
\end{proof}

\begin{theorem}[Soundness of coherence]
\label{thm:soundnessOfQuot}
    The semantics factors uniquely through the coherence quotient as shown below.
    Hence, for all $a,b \in \A$,  $a \quotrel b$ implies $\interpr a = \interpr b$.
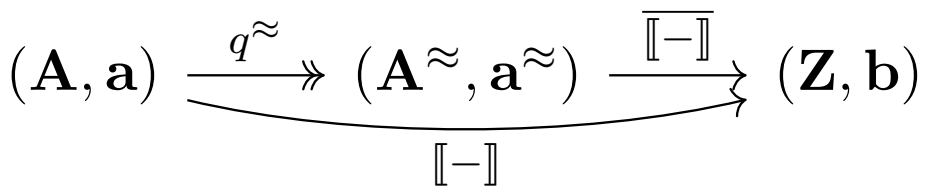
    \begin{center}
    \begin{tikzcd}
        {(\A,\a)} & {(\Aquot,\aquot)} & {( \Z, \balg)}
        \arrow["\quotmap", two heads, from=1-1, to=1-2]
        \arrow["{\interpr-}"', curve={height=12pt}, from=1-1, to=1-3]
        \arrow["{\overline{\interpr-}}", from=1-2, to=1-3]
    \end{tikzcd}
    \end{center}
\end{theorem}  
\begin{proof}
    Follows from the fact that $(\Aquot,\aquot)$ is an initial coherent algebra (\lemref{lem:quotientInitialCoherent}) and $(\Z, \z)$ is a coherent algebra (\lemref{lem:Z-beta-coh}). 
\end{proof}

\subsection{Normalisation}
Next, we prove the Normalisation theorem, which is the crucial ingredient for obtaining completeness.
Here it is useful to think of the coherence equation \eqref{eq:plugging} as a conversion rule between thin terms: the statement $a \quotrel b$ conveys that $a$ can be converted to $b$ by multiple (possible infinitely many) applications of the \eqref{eq:plugging} rule. The Normalisation theorem states that every term can be \emph{normalised}, i.e., converted to its corresponding normal term.

Given a term $a$ that we want to normalise, we can assume that its subterms are already normal, because they can be recursively normalised. We consider the cases $a \in \Branch$ and $a \in \Stream$ separately. We begin with the simpler $F$-term case.

\begin{lemma}
\label{lem:branchingWithNormalSubtermsIsNormalisable}
    For all $\bar a \in F(\Normal)$, we have $\a_0(\bar a) \quotrel \normal(\a_0(\bar a))$.
\end{lemma}
\begin{proof}
    Firstly, we claim that $\normal(\a_0(\bar a)) \quotrel \a_0(\bar b)$ for some $\bar b \in F(\Normal)$. If $\normal(\a_0(\bar a)) \in \Branch$, then $\normal(\a_0(\bar a)) = \a_0(\bar b)$ for some $\bar b \in F(\Normal)$, so the claim follows from reflexivity of $\quotrel$. Otherwise, $\normal(\a_0(\bar a)) = \a_1(\bar c)$ for some $\bar c \in G(\Normal)$. We have:
    \begin{align*}
        \normal(\a_0(\bar a)) &= \a_1(\bar c) & \text{(def.\ of $\bar c$)}& \\
        &\quotrel \a_0(\branch_\a(\bar c)) & \text{(coherence)}& \\
        &= \a_0(\trig_\A(\head(\bar c), \a_1(\tail(\bar c)))) & \text{(def.\ of $\branch$)}&.
    \end{align*}
    Moreover:
    \begin{align*}
        &\Base_F(\trig_\A(\head(\bar c), \a_1(\tail(\bar c)))) \\
        & \hspace{6px} = \Base_{F'}(\head (\bar c)) \cup \{ \a_1(\tail(\bar c)) \}) & \text{(\propref{prop:elemPropertiesOfDerivative} \labelcref{item:baseOfPlugin})}& \\
        & \hspace{6px} \subseteq \Normal& \text{(\lemref{lem:tailIsNormalWithSameMajRank})}.&
    \end{align*}
    Therefore we can take $\bar b \coloneqq \trig_\A(\head(\bar c), \a_1(\tail(\bar c)))$. This proves the claim.

    By applying soundness of $\quotrel$ (\thmref{thm:soundnessOfQuot}), we get:
    \begin{equation*}
        \interpr{\a_0(\bar b)} = \interpr{\normal(\a_0(\bar a))} = \interpr{\a_0(\bar a)}.
    \end{equation*}
    Since $\balg_0$ is an iso, we conclude $F(\interpr-)(\bar a) = F(\interpr-)(\bar b)$. We know by Uniqueness of normal representatives (\thmref{thm:uniquenessOfNormalTerms}) that $\interpr-$ is monic on $\Normal$. Now from the fact that $F$ preserves monos, we deduce $\bar a = \bar b$. Hence:
    \begin{equation*}
        \a_0(\bar a) = \a_0(\bar b) \quotrel (\normal \circ \a_0)(\bar a).
    \end{equation*}
    The statement now follows from reflexivity and transitivity of $\quotrel$.
\end{proof}

We proceed with the $G$-term case. Despite having coherence at our disposal, we cannot directly reduce this case to the $F$-term case, because the $G$-operation unfolds into infinitely many nested $F$-operations. The crucial property that allows normalisation to go through is that after finitely many unfolds we reach a term of lower major rank, which can be normalised recursively. To prove this property, we first develop useful comparisons between the rank of normal terms and their subterms.

\begin{lemma}
\label{lem:normalRanksRelations}
    Let $\bar a \in G(\Normal)$.
    \begin{enumerate}[label=(\roman*)]
        \item\label{item:normalTailInequality} $\rk((\normal \circ \a_1 \circ \tail)(\bar a)) \preceq \rk((\normal \circ \a_1)(\bar a))$. The inequality is strict if $(\normal \circ \a_1)(\bar a) \in \Branch$.

        \item\label{item:normalHeadInequality} $\sup \{ \rk(b) \mid b \in \Base_{F'}(\head(\bar a)) \} \preceq \rk((\normal \circ \a_1)(\bar a))$.
        \item\label{item:normalTailMajorRankInequality} $\majrk((\normal \circ \a_1 \circ \tail)(\bar a)) < \majrk((\normal \circ \a_1)(\bar a))$, if $(\normal \circ \a_1)(\bar a) = \a_1(\bar b)$, for some $\bar b \in G(\A)$ with $\head(\bar a) \neq \head(\bar b)$.
    \end{enumerate}
\end{lemma}
\begin{proof}
    \labelcref{item:normalTailInequality} Suppose $(\normal \circ \a_1)(\bar a) = \a_0(\bar b)$ for some $\bar b \in F(\A)$. We have:
    \begin{align*}
        F(\interpr-)(\bar b) &= (F(\interpr-) \circ \y \circ \a_0)(\bar b) & \text{(def.\ of $\y$)}& \\
        &= (F(\interpr-) \circ \y \circ \a_1)(\bar a) & \text{$(\interpr{\a_0(\bar b)} = \interpr{\a_1(\bar a)})$}& \\
        &= (F(\interpr-) \circ \trig_\A)(\head(\bar a), (\a_1 \circ \tail)(\bar a)) & \text{(def.\ of $\y$)}.&
    \end{align*}
    Therefore:
    \begin{align*}
        &\interpr{(\normal \circ \a_1 \circ \tail) (\bar a)} \\
        &\hspace{6px}= \interpr{(\a_1\circ \tail) (\bar a)} & \text{(def.\ of $\normal$)}& \\
        & \hspace{6px} \in \powerset(\interpr-)(\{ (\a_1\circ \tail) (\bar a) \} ) \\
        &\hspace{6px}\subseteq \powerset(\interpr-)(\Base_F(\trig_\A(\head(\bar a), (\a_1\circ \tail) (\bar a)))) & \text{(\propref{prop:elemPropertiesOfDerivative} \labelcref{item:baseOfPlugin})}& \\
        &\hspace{6px}= \Base_F((F(\interpr-) \circ \trig_\A)(\head(\bar a), (\a_1\circ \tail) (\bar a))) & \text{($\Base_F$ is natural)}& \\
        &\hspace{6px}= \Base_F(F(\interpr-)(\bar b)) & \text{(above derivation)}& \\
        &\hspace{6px}= \powerset(\interpr-)(\Base_F(\bar b)) & \text{($\Base_F$ is natural)}.&
    \end{align*}
    Since $\{(\normal \circ \a_1 \circ \tail)(\bar a) \} \cup \Base_F(\bar b) \subseteq \Normal$, Uniqueness of normal representatives (\thmref{thm:uniquenessOfNormalTerms}) implies that:
    \begin{equation*}
        (\normal \circ \a_1 \circ \tail)(\bar a) \in \Base_F(\bar b) = \subterm((\normal \circ \a_1)(\bar a)).
    \end{equation*}
    Hence $\rk((\normal \circ \a_1 \circ \tail)(\bar a)) < \rk((\normal \circ \a_1)(\bar a))$.

    Now suppose $(\normal \circ \a_1)(\bar a) = \a_1(\bar c)$ for some $\bar c \in G(\A)$. 
    We compute:
    \begin{align*}
        &(F(\interpr- \circ \trig_\A)(\head(\bar c), (\a_1 \circ \tail)(\bar c)) \\
        &\hspace{6px}= (F(\interpr-) \circ \y \circ \a_0 \circ \trig_\A)(\head (\bar c), (\a_1 \circ \tail)(\bar c)) & \text{(def.\ of $\y$)}& \\
        &\hspace{6px}= (F(\interpr-) \circ \y \circ \a_1)(\bar c) & \text{(def.\ of $\y$)}& \\
        &\hspace{6px}= (F(\interpr-) \circ \y \circ \a_1)(\bar a) & \text{($\interpr{\a_1(\bar c)} = \interpr{\a_1(\bar a)}$)}& \\
        &\hspace{6px}= (F(\interpr-) \circ \trig_\A)(\head(\bar a), (\a_1 \circ \tail)(\bar a)) & \text{(def.\ of $\y$)}.&
    \end{align*}
    Therefore:
    \begin{align*}
        &\interpr{(\normal \circ \a_1 \circ \tail) (\bar a)} \\
        &\hspace{6px} = \dotsc \\
        &\hspace{6px} \in \Base_F((F(\interpr-) \circ \trig_\A)(\head(\bar a), (\a_1\circ \tail) (\bar a))) & \text{(as previous case)}& \\
        &\hspace{6px} = \Base_F((F(\interpr-) \circ \trig_\A)(\head(\bar c), (\a_1\circ \tail) (\bar c))) & \text{(above derivation)}& \\
        &\hspace{6px} = (\powerset (\interpr-) \circ \Base_F \circ \trig_\A)(\head(\bar c), (\a_1\circ \tail) (\bar c))) & \text{($\Base_F$ is natural)}& \\
        &\hspace{6px} = \powerset (\interpr-)(\Base_{F'}(\head(\bar c)) \cup \{ (\a_1\circ \tail) (\bar c) \}) & \text{(\propref{prop:elemPropertiesOfDerivative} \labelcref{item:baseOfPlugin})}.&
    \end{align*}
    By \lemref{lem:tailIsNormalWithSameMajRank}, we have that $(\a_1\circ \tail) (\bar c) \in \Normal$. Analogously to the previous case, we get:
    \begin{equation*}
        (\normal \circ \a_1 \circ \tail)(\bar a) \in \Base_{F'}(\head(\bar c)) \cup \{ (\a_1 \circ \tail)(\bar c) \}.
    \end{equation*}
    If $(\normal \circ \a_1 \circ \tail)(\bar a) \in \Base_{F'}(\head(\bar c))$, the desired inequality follows immediately. If $(\normal \circ \a_1 \circ \tail)(\bar a) = (\a_1 \circ \tail)(\bar c)$, the inequality follows from \lemref{lem:tailIsNormalWithSameMajRank}.

    \labelcref{item:normalHeadInequality} Suppose $(\normal \circ \a_1)(\bar a) = \a_0(\bar b)$ for some $\bar b \in F(\A)$. Using the derivations above:
    \begin{multline*}
        (\powerset(\interpr-) \circ \Base_F)(\bar b) =
        (\powerset (\interpr-) \circ \Base_F \circ \trig_\A)(\head(\bar a), (\a_1 \circ \tail)(\bar a)) =\\
        \powerset (\interpr-) (\Base_{F'}(\head(\bar a)) \cup \{ (\a_1 \circ \tail)(\bar a)\}).
    \end{multline*}
    From $\Base_{F'}(\head(\bar a)) \subseteq \Normal$ and Uniqueness (\thmref{thm:uniquenessOfNormalTerms}), it follows that:
    \begin{equation*}
        \Base_{F'}(\head(\bar a)) \subseteq \Base_F(\bar b) = \subterm((\normal \circ \a_1)(\bar a)),
    \end{equation*}
    which implies the desired inequality.

    Now suppose $(\normal \circ \a_1)(\bar a) = \a_1(\bar c)$ for some $\bar c \in G(\A)$. Analogously to above, we get:
    \begin{equation*}
        \mathcal P\interpr-(\Base_{F'}(\head(\bar c)) \cup \{ (\a_1 \circ \tail)(\bar c)\}) = \mathcal P\interpr-(\Base_{F'}(\head(\bar a)) \cup \{ (\a_1 \circ \tail)(\bar a)\}).
    \end{equation*}
    By Uniqueness (\thmref{thm:uniquenessOfNormalTerms}) we get $\Base_{F'}(\head(\bar a)) \subseteq \Base_{F'}(\head(\bar c)) \cup \{ (\a_1 \circ \tail)(\bar c)\}$, and the desired inequality follows.

    \labelcref{item:normalTailMajorRankInequality} By assumption, $(\normal \circ \a_1)(\bar a) = \a_1(\bar b)$ for some $\bar b \in G(\A)$, and $\head(\bar a) \neq \head (\bar b)$. Since:
    \begin{equation*}
    \interpr{(\a_0 \circ \trig_\A)(\head(\bar a), (\normal \circ \a_1 \circ \tail)(\bar a))} = \interpr{(\a_0 \circ \trig_\A)(\head(\bar b), (\a_1 \circ \tail)(\bar b))},
    \end{equation*}    
    we can reason as above to obtain:
    \begin{gather*}
        (F\interpr- \circ \trig_\A)(\head(\bar a), (\normal \circ \a_1 \circ \tail)(\bar a)) = (F\interpr- \circ \trig_\A)(\head(\bar b), (\a_1 \circ \tail)(\bar b)), \\
        \mathcal P\interpr-(\Base_{F'}(\head(\bar a)) \cup \{(\normal \circ \a_1 \circ \tail)(\bar a)\}) = \mathcal P\interpr-(\Base_{F'}(\head(\bar b)) \cup \{(\a_1 \circ \tail)(\bar b)\}).
    \end{gather*}
    By Uniqueness (\thmref{thm:uniquenessOfNormalTerms}), these equations turn into:
    \begin{gather*}
        \trig_\A(\head(\bar a), (\normal \circ \a_1 \circ \tail)(\bar a)) = \trig_\A(\head(\bar b), (\a_1 \circ \tail)(\bar b)), \\
        \Base_{F'}(\head(\bar a)) \cup \{(\normal \circ \a_1 \circ \tail)(\bar a)\} = \Base_{F'}(\head(\bar b)) \cup \{(\a_1 \circ \tail)(\bar b)\}.
    \end{gather*}
    If $(\normal \circ \a_1 \circ \tail)(\bar a) \in \Base_{F'}(\head(\bar b))$, this implies the desired inequality. Otherwise $(\normal \circ \a_1 \circ \tail)(\bar a) = (\a_1 \circ \tail)(\bar b)$, which is impossible, because \propref{prop:elemPropertiesOfDerivative}~\labelcref{item:headInjectivityForPlugin} would contradict the assumption $\head(\bar a) \neq \head (\bar b)$. 
\end{proof}

The next lemma witnesses the crucial property that the major rank of a $G$-term becomes sufficiently low, i.e., no greater than the major rank of the corresponding normal term, at some point down the stream.

\begin{lemma}
\label{lem:streamTailsReachesLowMajorRank}
    If $\bar a \in G(\Normal)$ and $\majrk((\normal \circ \a_1)(\bar a)) = i$, then there exists $k\in \omega$ with $\majrk((\a_1 \circ \tail^k) (\bar a)) \leq i$.
\end{lemma}
\begin{proof}
    Firstly, we claim that there exist some $k_0 \in \omega$ such that $(\normal \circ \a_1 \circ \tail^{k_0}) (\bar a) \in \Stream$. For if $(\normal \circ \a_1 \circ \tail^k) (\bar a) \in \Branch$ for all $k\in\omega$, by \lemref{lem:normalRanksRelations}~\labelcref{item:normalTailInequality}, we would get $\rk((\normal \circ \a_1 \circ \tail^{k+1}) (\bar a)) \prec \rk((\normal \circ \a_1 \circ \tail^k) (\bar a))$ for all $k \in \omega$, so:
    \begin{equation*}
        \rk((\normal \circ \a_1 \circ \tail^0) (\bar a)) \succ \rk((\normal \circ \a_1 \circ \tail^1) (\bar a)) \succ \dotsb \succ
        \rk((\normal \circ \a_1 \circ \tail^{k}) (\bar a)) \succ \dotsb,
    \end{equation*}
    would contradict the well-foundedness of $\prec$. Thus let $(\normal \circ \a_1 \circ \tail^{k_0})(\bar a) = \a_1(\bar b)$ for some $\bar b \in G(\A)$.
    
    Assume towards a contradiction that $\majrk((\a_1 \circ \tail^{k})(\bar a)) > i$ for all $k \in \omega$. By \lemref{lem:normalRanksRelations}~\labelcref{item:normalTailInequality}:
    \begin{multline*}
        \majrk((\normal \circ \a_1 \circ \tail^{k_0}) (\bar a)) \leq \majrk((\normal \circ \a_1 \circ \tail^{k_0-1}) (\bar a))  \\
        \leq \dotsb \leq \majrk((\normal \circ \a_1 \circ \tail^0) (\bar a)) = i.
    \end{multline*}
    Therefore $\bar b \neq \tail^{k_0}(\bar a)$. Without loss of generality, assume $\head(\bar b) \neq \head(\tail^{k_0}(\bar a))$. Since $\majrk((\a_1 \circ \tail^{k_0+1})(\bar a)) > i$, there exists $k_1 > k_0$ with:
    \begin{equation*}
        \sup\{\majrk(c) \mid c \in \Base_{F'}((\head \circ \tail^{k_1})(\bar a)\} \geq i.
    \end{equation*}
    By \lemref{lem:normalRanksRelations}~\labelcref{item:normalHeadInequality}, $\majrk((\normal \circ \a_1 \circ \tail^{k_1})(\bar a)) \geq i$. By \lemref{lem:normalRanksRelations}~\labelcref{item:normalTailInequality}:
    \begin{multline*}
        i \leq \majrk((\normal \circ \a_1 \circ \tail^{k_1}) (\bar a)) \leq \majrk((\normal \circ \a_1 \circ \tail^{k_1-1}) (\bar a))  \\
        \leq \dotsb \leq \majrk((\normal \circ \a_1 \circ \tail^{k_0+1}) (\bar a)).
    \end{multline*}
    Finally, by \lemref{lem:normalRanksRelations}~\labelcref{item:normalTailMajorRankInequality}:
    \begin{equation*}
        i \leq \majrk((\normal \circ \a_1 \circ \tail^{k_0+1})(\bar a)) < \majrk((\normal \circ \a_1 \circ \tail^{k_0})(\bar a)) \leq i,
    \end{equation*}
    which is a contradiction. 
\end{proof}

\begin{theorem}[Normalisation]
\label{thm:normalisation}
    For all $a \in \A$, $a \quotrel \normal(a)$.
\end{theorem}
\begin{proof}
    We proceed by induction on $\rk(a)$. Suppose that $a \in \Rk_{(i,j)}$ and that for all $b \in \Rk_{\prec(i,j)}$ we have $b \quotrel \normal(b)$.
    \begin{itemize}
        \item Let $a = \a_0(\bar a)$ for some $\bar a \in F(\A)$. By the induction hypothesis, $(\quotmap \circ \normal)(b) = \quotmap(b)$ for all $b \in \Base_F(\bar a) \subseteq \Rk_{\prec(i,j)}$. Hence:
        \begin{align*}
            \a_0(\bar a) &\quotrel (\a_0 \circ F(\normal))(\bar a) & \text{(\lemref{lem:subtermPreservationImpliesTermPreservation} with $f \coloneqq \normal$, $B \coloneqq \Rk_{\prec(i,j)}$, $g \coloneqq \quotmap$)}& \\
            &\quotrel (\normal \circ \a_0 \circ F(\normal))(\bar a) & \text{(\lemref{lem:branchingWithNormalSubtermsIsNormalisable})}& \\
            &= (\normal \circ \a_0)(\bar a) & \text{($\interpr{(\a_0 \circ F(\normal))(\bar a)} = \interpr{\a_0(\bar a)}$ plus Uniqueness)},&
        \end{align*}
        where the identity $\interpr{(\a_0 \circ F(\normal))(\bar a)} = \interpr{\a_0(\bar a)}$ follows from \lemref{lem:subtermPreservationImpliesTermPreservation} with $f\coloneqq \normal$, $g \coloneqq \interpr-$.
        
        \item Let $a = \a_1(\bar a)$ for $\bar a \in G(\A)$. By the induction hypothesis, $(\quotmap \circ \normal)(b) = \quotmap(b)$ for all $b \in \Base_G(\bar a) \subseteq \Majrk_{<i}$. Let $\bar b \coloneqq G(\normal)(\bar a)$. By applying \lemref{lem:subtermPreservationImpliesTermPreservation} with $f \coloneqq \normal$, $g \coloneq \interpr-$, we get $\interpr{\a_1(\bar a)} = \interpr{\a_1(\bar b)}$. By applying \lemref{lem:subtermPreservationImpliesTermPreservation} with $f \coloneqq \normal$, $g \coloneqq \quotmap$, we get $\a_1(\bar a) \quotrel \a_1(\bar b)$. If $\a_1(\bar b) \in \Normal$, we are done. Otherwise, by condition \labelcref{item:normalityRank} of normality (\defref{def:normalTerm}), $\rk((\normal \circ \a_1)(\bar b)) < \rk(\a_1(\bar b))$. And since $\minrk(\a_1(\bar b)) = 0$, this implies
        \begin{equation*}
            \majrk((\normal \circ \a_1)(\bar b)) < \majrk(\a_1(\bar b)) \leq i.
        \end{equation*}
        By \lemref{lem:streamTailsReachesLowMajorRank}, there exists $k \in \omega$ such that:
        \begin{equation*}
            \majrk((\a_1 \circ \tail^k) (\bar b)) \leq \majrk((\normal \circ \a_1)(\bar b)) < i.
        \end{equation*}
        We prove that $(\a_1 \circ \tail^l) (\bar b) \quotrel (\normal \circ \a_1 \circ \tail^l) (\bar b)$ by induction on $l \leq k$ in descending order, i.e., for $l = k, k-1, \dotsc, 0$.
        \begin{itemize}
            \item Base case $l = k$. Since $\majrk((\a_1 \circ \tail^k) (\bar b)) < i$, we have $(\a_1 \circ \tail^k) (\bar b) \quotrel (\normal \circ \a_1 \circ \tail^k) (\bar b)$ by the outer induction hypothesis.
            \item Suppose $(\a_1 \circ \tail^{l+1}) (\bar b) \quotrel (\normal \circ \a_1 \circ \tail^{l+1})(\bar b)$, we show that $(\a_1 \circ \tail^{l})(\bar b) \quotrel (\normal \circ \a_1 \circ \tail^{l})(\bar b)$:
            \begin{align*}
                &(\a_1 \circ \tail^l) (\bar b) \\
                &\hspace{4px} \quotrel (\a_0 \circ \trig_\A)((\head \circ \tail^l) (\bar b), (\a_1 \circ \tail \circ \tail^l) (\bar b)) & \text{(Soundness)}& \\
                &\hspace{4px} \quotrel (\a_0 \circ F(\normal) \circ \trig_\A)((\head \circ \tail^l) (\bar b), (\a_1 \circ \tail \circ \tail^l) (\bar b)) & \text{(see below)}& \\
                &\hspace{4px} \quotrel (\normal \circ \a_0 \circ F(\normal) \circ \trig_\A)((\head \circ \tail^l) (\bar b),(\a_1 \circ \tail \circ \tail^l) (\bar b)) & \text{(\lemref{lem:branchingWithNormalSubtermsIsNormalisable})}& \\
                &\hspace{4px} = (\normal \circ \a_1 \circ \tail^l) (\bar b) & \text{(see below)},&
            \end{align*}
            where the third line follows by applying the inner induction hypothesis and \lemref{lem:subtermPreservationImpliesTermPreservation} with $f \coloneqq \normal$, $g \coloneqq \quotmap$, and the fifth line follows from Uniqueness because the two terms have the same semantics.
        \end{itemize}
        This completes the inner induction. Consequently, for $l = 0$ we have $(\normal \circ \a_1)(\bar b) \quotrel \a_1(\bar b)$, so:
        \begin{equation*}
            (\normal \circ \a_1)(\bar a) = (\normal \circ \a_1)(\bar b) \quotrel \a_1(\bar b) \quotrel \a_1(\bar a),
        \end{equation*}
        where the (first) equality follows from $\interpr{\a_1(\bar a)} = \interpr{\a_1(\bar b)}$ and Uniqueness of normal representatives (\thmref{thm:uniquenessOfNormalTerms}). 
    \end{itemize}
\end{proof}

\subsection{Completeness of Coherence}
Having Soundness of coherence (\thmref{thm:soundnessOfQuot}) and Normalisation (\thmref{thm:normalisation}) at our disposal, we are ready to prove that coherence is complete for the semantics.
\begin{theorem}[Completeness of coherence]
    The factorisation map $\overline{\interpr-}$ in the following diagram is injective. Hence, for all $a, b \in \A$, $\interpr a = \interpr b$ implies $a \quotrel b$.
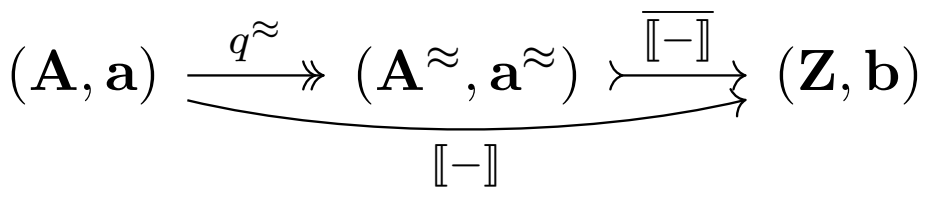
    \begin{center}
    \begin{tikzcd}
        {(\A,\a)} & {(\Aquot,\aquot)} & {( \Z, \balg)}
        \arrow["\quotmap", two heads, from=1-1, to=1-2]
        \arrow["{\interpr-}"', curve={height=12pt}, from=1-1, to=1-3]
        \arrow["{\overline{\interpr-}}", tail, from=1-2, to=1-3]
    \end{tikzcd}
    \end{center}
\label{thm:completeness}
\end{theorem}
\begin{proof}
    We first prove that $(\thin \Z, \thin \balg) \cong (\Normal, \anormal)$ for a suitable $(F+G)$-algebra structure $\anormal$. Let $\iota\colon \Normal \to \A$ be the inclusion map. Our strategy is to show that:
    \begin{equation*}
        \begin{tikzcd}
            {(\A,\a)} & {(\Normal, \anormal)} & {(\Z,\balg)}
            \arrow["\normal", two heads, from=1-1, to=1-2]
            \arrow["{\interpr- \circ \iota}", tail, from=1-2, to=1-3]
        \end{tikzcd}
    \end{equation*}
    is an epi-mono factorisation of $\interpr-\colon (\A, \a) \to (\Z,\balg)$ in $\Alg(F+G)$, and use the fact that all factorisations are isomorphic. Since epi-mono factorisations in $\Set$ lift to $\Alg(F+G)$ (see, e.g., \cite[Lemma~3.5]{wissmann:MinimalityNotionsViaFactorizationSystems}), it suffices to show that:
    \begin{equation*}
        \begin{tikzcd}
        	\A & \Normal & \Z
        	\arrow["\normal", two heads, from=1-1, to=1-2]
                \arrow["{\interpr- \circ \iota}", tail, from=1-2, to=1-3]
        \end{tikzcd}
    \end{equation*}
    is an epi-mono factorisation of $\interpr-$ in $\Set$.
    We have $\interpr- = \interpr- \circ \iota\circ \normal$
    from the fact that for all $a \in \A$, $\interpr{\normal(a)} = \interpr{a}$ (\thmref{thm:existenceOfNormalTerms}). Moreover, $\normal$ is surjective by \corref{cor:normal-surj}, and
    $\interpr- \circ \iota$ is injective by Uniqueness of normal representatives (\thmref{thm:uniquenessOfNormalTerms}). Hence $(\thin \Z, \thin \balg) \cong (\Normal, \anormal)$ for some $\anormal\colon F(\Normal) + G(\Normal) \to \Normal$.

    Now by Soundness of coherence (\thmref{thm:soundnessOfQuot}), we get that $\normal\colon (\A, \a) \to (\Normal, \anormal)$ factors through $(\Aquot, \aquot)$ as shown below:
    
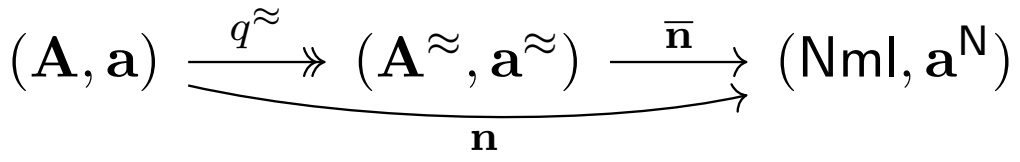
\begin{center}
    \begin{tikzcd}
        {(\A,\a)} & {(\Aquot,\aquot)} & {( \Normal, \anormal)}
        \arrow["\quotmap", two heads, from=1-1, to=1-2]
        \arrow["{\normal}"', curve={height=12pt}, from=1-1, to=1-3]
        \arrow["{\overline{\normal}}", from=1-2, to=1-3]
    \end{tikzcd}
    \end{center}
    and it suffices to prove that $\overline{\normal}$ is injective (by uniqueness of factorisations, $\overline{\interpr-}$ is injective if and only if $\overline \normal$ is injective). In other words, we are to show that 
    $\overline{\normal}(\quotmap(a)) = \overline{\normal}(\quotmap(b))$ implies $a \quotrel b$. 
    We have:
    \begin{equation*}
        a \quotrel \normal(a) = \overline \normal (\quotmap(a)) = \overline\normal (\quotmap(b)) = \normal(b) \quotrel b,
    \end{equation*}
    where the first and the last equality follow from Normalisation (\thmref{thm:normalisation}).
\end{proof}

As a corollary, we arrive the main result of this paper.

\begin{corollary}
\label{cor:thinImageAndQuotientIsomorphic}
    The $(F+G)$-algebras $(\thin \Z, \thin \balg)$ and $(\Aquot, \aquot)$ are isomorphic. Hence thin behaviours form an initial coherent $(F+G)$-algebra.
\end{corollary}
\begin{proof}
    By Completeness of coherence, we have an injective map:
    \begin{equation*}
        \overline{\interpr{-}}: (\Aquot, \aquot) \to (\Z,\balg) \quad \text{with} \quad \overline{\interpr-} \circ \quotmap = \interpr-.
    \end{equation*}
    Since $\thin \Z = \Im(\interpr-)$, we have that $\overline{\interpr-}$ restricts to a surjective map from $(\Aquot, \aquot)$ onto $(\thin \Z, \thin \balg)$. We conclude $(\Aquot, \aquot) \cong (\thin \Z, \thin \balg)$, which by \lemref{lem:quotientInitialCoherent} is an initial coherent $(F+G)$-algebra.
\end{proof}

\corref{cor:thinImageAndQuotientIsomorphic} allows us to define an algebraic notion of recognition of languages of thin behaviours.

\begin{definition}
\label{def:recognitionByCoherentAlgebras}
    Let $\algebra C = (C, \gamma, U)$ be a coherent $(F+G)$-algebra $(C,\gamma)$ with an associated \emph{recognising set} $U \subseteq C$. By the initiality of $(\thin{\Z},\thin{\balg})$ there is a unique $(F+G)$-algebra morphism $\tev_{(C,\gamma)} \colon (\thin{\Z},\thin{\balg}) \to (C, \gamma)$. We say that $\algebra C$ \emph{recognises} the language of thin behaviours $\Lang(\algebra C) \coloneqq \tev_{(C,\gamma)}^{-1}(U) \subseteq \thin{\Z}$.
\end{definition}

Trivially, $(\Z,\balg)$ recognises any $L \subseteq \thin{\Z}$ by taking $U=L$.
In~\cite{ChernevEtAlUnambiguousAutomata}, we characterise those languages $L \subseteq \thin{\Z}$ that are recognised by finite coherent algebras.

We conclude this section with an example showing that \corref{cor:thinImageAndQuotientIsomorphic} fails for $F = \finpowerset$.

\begin{example}
\label{ex:powerset-failure}
    Recall the finitary covariant power set functor $\finpowerset$ from \exref{ex:morphismPreservationFailure}. Just as for the bag functor $\Bag$, it is reasonable to define the type of one-hole contexts $\finpowerset' \coloneqq \finpowerset$. The plug-in is then defined as $\trig_X(Y, x) \coloneqq Y \cup \{ x \}$. One can then define the functor $G$, the initial $(F+G)$-algebra and the semantics $\interpr-$ in the same way as we did for analytic functors in \Cref{sec:alg-thin-rep}. However, we show that \corref{cor:thinImageAndQuotientIsomorphic} \emph{does not} hold for $\finpowerset$. Consider the terms $a_1 \coloneqq \a_1((\emptyset)_{n \in \omega})$ and $a_2 \coloneqq \a_1((a_1)_{n \in \omega})$. They are represented graphically in \Cref{fig:powersetExample}.
    \begin{figure}
        \centering
        \begin{subfigure}[b]{0.40\textwidth}
            \centering
            \scalebox{0.5}{
                \hspace{-0px}
                \sffamily
\large
\begin{tikzpicture}
    \draw[streamLine] (0, -0.5) -- (0, 0);
    \draw[streamLine] (0, 0) -- (0, 1);
    \draw[streamLine] (0, 1) -- (0, 2);
    \draw[streamLine] (0, 2) -- (0, 3);
    \draw[streamLine] (0, 3) -- (0, 4);
    \filldraw[color=white] (0-0.1,0-0.1) rectangle ++(0.2,0.2);
    \draw[draw=blue] (0-0.1,0-0.1) rectangle ++(0.2,0.2);
    \filldraw[color=white] (0-0.1,1-0.1) rectangle ++(0.2,0.2);
    \draw[draw=blue] (0-0.1,1-0.1) rectangle ++(0.2,0.2);
    \filldraw[color=white] (0-0.1,2-0.1) rectangle ++(0.2,0.2);
    \draw[draw=blue] (0-0.1,2-0.1) rectangle ++(0.2,0.2);
    \filldraw[color=white] (0-0.1,3-0.1) rectangle ++(0.2,0.2);
    \draw[draw=blue] (0-0.1,3-0.1) rectangle ++(0.2,0.2);
    \node[stream] at (0, 4) {$G$};
    \node at (0, -1) {${\vdots}$};
\end{tikzpicture}
            }
            \caption{$a_1$}
        \end{subfigure}
        \begin{subfigure}[b]{0.40\textwidth}
            \centering
            \scalebox{0.5}{
                \hspace{30px}
                \sffamily
\large
\begin{tikzpicture}
    \draw[streamLine] (0, 0.5) -- (0, 1);
    \draw[streamLine] (0, 1) -- (0, 2);
    \draw[streamLine] (0, 2) -- (0, 3);
    \draw[streamLine] (0, 3) -- (0, 4);
    \node at (0, 0) {${\vdots}$};
    \node at (1, -0.5) {${\vdots}$};            

    \draw[dashed] (1, 3.5) -- (0, 4);
    \draw[streamLine] (1, 3.5) -- (2, 3);
    \draw[streamLine] (2, 3) -- (2.5, 2.75);
    \node at (3, 2.5) {$ \rotatebox[origin=c]{65}{\vdots}$};

    \draw[dashed] (1, 2.5) -- (0, 3);
    \draw[streamLine] (1, 2.5) -- (2, 2);
    \draw[streamLine] (2, 2) -- (2.5, 1.75);
    \node at (3, 1.5) {$ \rotatebox[origin=c]{65}{\vdots}$};

    \draw[dashed] (1, 1.5) -- (0, 2);
    \draw[streamLine] (1, 1.5) -- (2, 1);
    \draw[streamLine] (2, 1) -- (2.5, 0.75);
    \node at (3, 0.5) {$ \rotatebox[origin=c]{65}{\vdots}$};

    \draw[dashed] (1, 0.5) -- (0, 1);
    \draw[streamLine] (1, 0.5) -- (2, 0);
    \draw[streamLine] (2, 0) -- (2.5, -0.25);
    \node at (3, -0.5) {$ \rotatebox[origin=c]{65}{\vdots}$};

    \node[stream] at (0, 4) {$G$};
    \filldraw[color=white] (0-0.1,1-0.1) rectangle ++(0.2,0.2);
    \draw[draw=blue] (0-0.1,1-0.1) rectangle ++(0.2,0.2);
    \filldraw[color=white] (0-0.1,2-0.1) rectangle ++(0.2,0.2);
    \draw[draw=blue] (0-0.1,2-0.1) rectangle ++(0.2,0.2);
    \filldraw[color=white] (0-0.1,3-0.1) rectangle ++(0.2,0.2);
    \draw[draw=blue] (0-0.1,3-0.1) rectangle ++(0.2,0.2);

    \node[stream] at (1, 3.5) {$G$};
    \filldraw[color=white] (2-0.1,3-0.1) rectangle ++(0.2,0.2);
    \draw[draw=blue] (2-0.1,3-0.1) rectangle ++(0.2,0.2);

    \node[stream] at (1, 2.5) {$G$};
    \filldraw[color=white] (2-0.1,2-0.1) rectangle ++(0.2,0.2);
    \draw[draw=blue] (2-0.1,2-0.1) rectangle ++(0.2,0.2);

    \node[stream] at (1, 1.5) {$G$};
    \filldraw[color=white] (2-0.1,1-0.1) rectangle ++(0.2,0.2);
    \draw[draw=blue] (2-0.1,1-0.1) rectangle ++(0.2,0.2);

    \node[stream] at (1, 0.5) {$G$};
    \filldraw[color=white] (2-0.1,0-0.1) rectangle ++(0.2,0.2);
    \draw[draw=blue] (2-0.1,0-0.1) rectangle ++(0.2,0.2);
\end{tikzpicture}
            }
            \vspace{7px}
            \caption{$a_2$}
        \end{subfigure}
        \caption{Terms $a_1$ and $a_2$, for $F = \finpowerset$.
        }
        \label{fig:powersetExample}
    \end{figure}
    Notice that $\interpr{a_1} = \interpr{a_2}$, because $\finpowerset$ does not distinguish the number of successors.
    Consequently, if \corref{cor:thinImageAndQuotientIsomorphic} was to hold, $a_1$ and $a_2$ would have to be identified in the initial coherent $(F+G)$-algebra.
    However, we disprove this by constructing a coherent $(F+G)$-algebra where $a_1$ and $a_2$ are not identified. Let $V$ be the set of terms $a \in \A$ such that $a$ contains a nested subterm of the form $\a_1((\bar b'_n)_{n \in \omega})$ where $\bar b_n' \neq \emptyset$ for infinitely many $n \in \omega$ (here the ``nested subterm'' relation is the reflexive transitive closure of the subterm relation). For instance, one readily sees that $a_1 \notin V$, while $a_2 \in V$. Define the $(F+G)$-algebra $(C,\gamma)$ as follows:
    \begin{align*}
        C &\coloneqq \{ V, A \setminus V \}, \\ 
        \gamma_0(\bar c) &\coloneqq \begin{cases}
            V & \text{if $V \in \bar c$} \\
            A \setminus V & \text{otherwise},
        \end{cases} \\
        \gamma_1((\bar c'_n)_{n \in \omega}) &\coloneqq \begin{cases}
            V & \text{if $V \in \bar c'_n$ for some $n$ or} \\
            & \hspace{10px} \text{$\bar c'_n \neq \emptyset$ for infinitely many $n$}, \\
            A \setminus V & \text{otherwise}.
        \end{cases}
    \end{align*}
    It is now straightforward to verify that $(C,\gamma)$ is coherent and that the unique $(F+G)$-morphism $\ev_{(C,\gamma)} \colon (\A,\a) \to (C,\gamma)$ satisfies $\ev(a) = V$ if and only if $a \in V$.
    Now observe that:
    \begin{equation*}
        A \setminus V = \ev(a_1) \neq \ev(a_2) = V,
    \end{equation*}
    so if $\quotmap\colon (\A, \a) \to (\Aquot, \aquot)$ is an initial coherent algebra, then 
    $\quotmap(a_1) \neq \quotmap(a_2)$. Since $\interpr{a_1} = \interpr{a_2}$, this means 
    that $(\thin \Z, \thin \balg)$ cannot be an initial coherent algebra.
\end{example}


\section{Connections to Classical Thin Trees}
\label{sec:CBrankVsNormalTerms}

In this section, we connect our approach to specifying thin behaviours using terms in $A$
with the treatment of thin trees in descriptive set theory~\cite{kechris:descriptiveSetTheory}. In the latter, thin trees are characterised in terms of the topological notions of Cantor-Bendixson derivative and Cantor-Bendixson rank.
We recall from \exref{ex:polyn-functors} that, for a \emph{polynomial} functor $F$, the elements of the final $F$-coalgebra can be seen as $F$-trees. In this case, both the major rank of the normal representative of an $F$-tree and the Cantor-Bendixson rank of a tree count the nesting level of the infinite branches. 
We prove in \thmref{thm:CB} that the two ranks coincide.

A minor technicality here is that, on a formal level, the definition of $F$-trees differs from the classic, topological definition of trees~\cite{kechris:descriptiveSetTheory}. Classically, a tree is a prefix-closed subset of $\Sigma^*$ for some alphabet $\Sigma$. An $F$-tree can be translated to a classic tree by forgetting the $I$-labels.

For the rest of this section, we fix a polynomial functor $FX = \bigsqcup_{i \in I} X^{n_i}$, where $n_i$ are natural numbers, and use the notation $(i, (x_k)_{k \in n_i})\in FX$ and $(i, j, (x_k)_{k \neq j}) \in F'X$. Moreover, we identify elements of the final $F$-coalgebra $(\Z,\z)$ with $F$-trees.

\subsection{Preliminaries on Classic Trees}

We first recall the relevant definitions from descriptive set theory and fix notation.
For more details, see \cite{kechris:descriptiveSetTheory,Skrzypczak:2016,GoyThinTrees}.

Let $\Sigma$ be an arbitrary set called the alphabet.
For a finite or infinite word $w \in \Sigma^* \cup \Sigma^\omega$,
$\Pref{w}$ denotes the set of prefixes of $w$:
$\Pref{w} = \{ u \in \Sigma^* \mid \exists v \in  \Sigma^* \cup \Sigma^\omega: w = uv \}$.
For $L \subseteq \Sigma^* \cup \Sigma^\omega$, we define
$\Pref{L} = \bigcup_{w \in L} \Pref{w}$.
Furthermore, for $u \in \Sigma^*, uL = \{ uv \mid v \in L \}$ and
$u^{-1}L = \{ v \in \Sigma^* \cup \Sigma^\omega \mid uv \in L \}$.
For $w \in \Sigma^\omega$ and $n \in \omega$, the prefix of $w$ of length $n$ is denoted 
$\restr{w}{n}$.

A \emph{tree $\tree$ over $\Sigma$} is a prefix-closed subset of $\Sigma^*$, i.e., 
$\Pref{\tree}\subseteq \tree$.
We denote with $\Trees$ the set of all trees over $\Sigma$.
For a tree $\tree\in \Trees$, we define the set of infinite branches of $\tree$ as 
$\infbr{\tree}= \{ w \in \Sigma^\omega \mid \Pref{w} \subseteq \tree\}$.    

For $\tree\in \Trees$ and $u \in \tree$, note that
$u^{-1}\tree$ is the subtree of $\tree$ rooted at $u$,
$uu^{-1}\tree$ is the subset of $\tree$ (generally not a tree) 
consisting of words in $\tree$ with prefix $u$,
and
$\Pref{u} \cup uu^{-1}\tree= \Pref{uu^{-1}\tree}$ is the tree obtained by restricting to nodes along $u$ 
and the subtree $u^{-1}\tree$. 

Let $\tree\in \Trees$. We say that an infinite branch $w \in \infbr{\tree}$ is \emph{isolated} if there exists $n \in \omega$ s.t. 
$\restr{w}{n}\Sigma^\omega \cap \infbr{\tree}= \{w\}$. 
Informally, $w$ is isolated if for some $n \in \omega$, the subtree of $\tree$ rooted at $\restr{w}{n}$ is non-branching, i.e., each node has exactly one child.
The \emph{Cantor-Bendixson derivative} (CB-derivative or derivative, for short) of $\infbr{\tree}$ is the subset $\infbr{\tree}' \subseteq \infbr{\tree}$ defined as
\begin{equation}
    \infbr{\tree}' = \infbr{\tree}\setminus\{ w \in \infbr{\tree}\mid w \text{ is isolated} \}
\end{equation}
The derivative can be iterated.
\begin{align*}
    \derivIter{\infbr{\tree}}{0} &= \infbr{\tree},  \\
    \derivIter{\infbr{\tree}}{\ord+1} &= ({\derivIter{\infbr{\tree}}{\ord}})', \\
    \derivIter{\infbr{\tree}}{\lambda} &= \bigcap_{\ord < \lambda} \derivIter{\infbr{\tree}}{\ord} \quad \text{if $\lambda$ is a limit ordinal}.
\end{align*}
\begin{remark}
    The above definition of the CB-derivative is equivalent to the one from topology~\cite{kechris:descriptiveSetTheory} using the topological space on $\Sigma^\omega$ where  $\{ u\Sigma^\omega \mid u \in \Sigma^*\}$ (``cylinder sets'') is the basis. With this topology, isolated infinite branches in $\infbr{\tree} \subseteq \Sigma^\omega $ are precisely those that are isolated in the subspace topology on $\infbr{\tree}$ inherited from $\Sigma^\omega$.
\end{remark}

\begin{lemma}
\label{lem:inf-br-subtree}
    Let $t \in T(\Sigma)$, $u$ be a subtree of $t$ and $w$ be an infinite branch in $u$. Then $w$ is isolated in $[t]$ if and only if $w$ is isolated in $[u]$.
\end{lemma}
\begin{proof}
    Consider the topological definition of isolated branches, i.e., a branch is isolated when it has an open neighbourhood that is a singleton set. Let $\mathcal T$ and $\mathcal U$ be the topological spaces on $[t]$ and $[u]$, respectively. We have that $[u]$ is an open set in $\mathcal T$, therefore a set $S \in [t]$ is open in $\mathcal T$ if and only if $S \cap [u]$ is open in $\mathcal U$. It now follows that $w$ has a singleton open neighbourhood in $\mathcal T$ if and only if $w$ has a singleton open neighbourhood in $\mathcal U$. Hence $w$ is isolated in $[t]$ if and only if it is isolated in $[u]$.
\end{proof}

The sequence $\derivIter{\infbr{\tree}}{\ord}$ for all ordinals $\ord$ is decreasing and hence stabilises.
The \emph{Cantor-Bendixson rank (CB-rank)} of a tree $\tree$, denoted $\CB{\tree}$, is defined as the least ordinal $\ord$ such that $\derivIter{\infbr{\tree}}{\ord}=\derivIter{\infbr{\tree}}{\ord+1}$.
We can also define a derivative on trees in $T(\Sigma)$ by taking
$\tree' = \Pref{\infbr{\tree}'}$. It follows that for all ordinals $\ord$, $\derivIter{\infbr{\tree}}{\ord} = \infbr{\derivIter{\tree}{\ord}}$, i.e., the derivative operation commutes with taking infinite branches.
We observe that for a finitely branching tree $\tree$, the derivative of $t$ is obtained by
removing from $\tree$ all nodes $u$ 
such that $u^{-1}\tree$ has finitely many (finite or infinite) branches.
This is the derivative notion used in \cite[Section 6.1.4]{Skrzypczak:2016}.
We note that for $F$-trees, which are finitely branching, the derivative in \cite{Skrzypczak:2016} and our CB-derivative lead to the same rank.

For trees $\tree$ over a countable alphabet $\Sigma$, we have the classic result that links CB-rank 
and having countably many infinite branches, cf.~\cite{kechris:descriptiveSetTheory,Skrzypczak:2016}. 
\begin{lemma}\label{lem:thin-countably}
For a countable alphabet $\Sigma$ and $\tree\in T(\Sigma)$, we have 
$\derivIter{\infbr{\tree}}{\CB{{\tree}}} = \emptyset$
iff
$\infbr{\tree}$ is countable.
\end{lemma}
Given a countable $\Sigma$, a tree $\tree\in T(\Sigma)$ is \emph{thin} if it satisfies any of the two equivalent conditions from \lemref{lem:thin-countably}.

An $F$-tree $\tau \in \Z$ can be formally modelled as a function $\tau : t \to I$, where $t \in T(\omega)$ and for all $u \in t$, if $\tau(u) = i$ then $u$ has exactly $n_i$ children $u0, \ldots, u(n_i-1)$.

\subsection{Encoding and Rank}

In order to obtain a set-theoretic description of terms as trees,
we define an encoding of terms from $\A$ in $T(\omega)$ by induction, i.e., by using initiality of $\A$.

\begin{definition}\label{def:alg-trees}
    We define an $(F+G)$-algebra structure $\phi=[\phi_0,\phi_1] \colon (F+G)(T(\omega)) \to T(\omega)$ as follows:
    \begin{align*}
        & \phi_0\colon FT(\omega) \to T(\omega), \quad  (i,(\tree_k)_{k \in n_i}) \mapsto \{\epsilon\} \cup \bigcup\limits_{k \in n_i} k \tree_k \\
        & \phi_1 \colon G T(\omega) \to T(\omega), \quad (C_i)_{i \in \omega} \mapsto \\
        & \hspace{110px} \bigcup\limits_{n \in \omega} (d_{T(\omega)}(C_i))_{i \in \{0,\ldots,n-1\}} p(C_n)
    \end{align*}
where $d_{T(\omega)}$ is a component of the natural transformation
$d_X \colon F'X \to \omega$ given by $d_X(i,k, - )=k$,  
and $p : F' T(\omega) \to T(\omega)$ maps $(i,j,(\tree_k)_{k \ne j})$ to $\{\epsilon\} \cup \bigcup_{k \ne j}k \tree_k$.
(Note that the codomain of $d$ is the constant functor with value $\omega$.)

We denote by $\encA: (\A,\a) \to (T(\omega),\phi)$ the unique $(F+G)$-algebra morphism obtained from initiality of $(\A,\a)$. 
\end{definition}
The intuition here is that $d$ extracts from a context the direction where the hole is located. Thus, 
$(d_{T(\omega)}(C_i))_{i \in \omega}$ extracts the required infinite branch $w$ along which the $\omega$-tree $p(C_n)$ is glued at position $\restr{w}{n}$.
Hence the tree $\phi_1((C_i)_{i \in \omega})$ is given as a decomposition along the infinite branch encoded in $(C_i)_{i \in \omega}$. 

Now let $\dom\colon \Z \to T(\omega)$ be the map that sends $\tau\colon \tree\to I$ to $\dom(\tau)=\tree$. We will show in \lemref{lem:encA-dom} that $\encA$ factors via $\dom$. 
    For this, we make use of the coinduction principle obtained from the final $F$-coalgebra (\thmref{thm:F-coinduction}).
    First, the abstract definition of $F$-bisimulation instantiates as follows for polynomial functors $F$.
    \begin{definition}[$F$-bisimulation]
    Given an $F$-coalgebra $(X,\xi)$, a relation $R \subseteq X \times X$ is an \emph{$F$-bisimulation}
    if for all $(x,y) \in R$ where $\xi(x) = (i_x, x_0, \ldots, x_{{n_{i_x}}-1})$ and  $\xi(y) = (i_y, y_0, \ldots, y_{{n_{i_y}}-1})$,
    we have that $i_x = i_y =:i$ and for all $j \in n_i$, $(x_j,y_j) \in R$.
    \end{definition}

We use the next lemma to prove \lemref{lem:encA-dom}.
    \begin{lemma}
    \label{lem:inf-branch-decomp}
        Let  $\bar{z} = (\bar{z}'_j)_{j \in \omega} \in G\Z = (F'\Z)^\omega$, 
        let $\tau := \balg_1(\bar{z})$ and let $w := (d_\Z)^\omega(\bar{z}) \in \omega^\omega$ 
        be the infinite branch of $\tau$ encoded in $\bar{z}$.
        For all $m \in \omega$, $\balg_1( (\bar{z}'_j)_{j \geq m} ) = (\restr{w}{m})^{-1}\tau$.
    \end{lemma}
    \begin{proof}
        We prove that the relation
        $R := \Delta_\Z \cup \{ (\balg_1( (\bar{z}'_j)_{j \geq m} ) , (\restr{w}{m})^{-1}\tau) \mid m \in \omega\}$
        is an $F$-bisimulation. (Here, $\Delta_\Z$ is the equality relation on $\Z$.) 
        By $F$-coinduction (\thmref{thm:F-coinduction}), then $R \subseteq \Delta_\Z$  and the result follows.  
        For $(z_1,z_2) \in \Delta_\Z$, the $F$-bisimulation condition holds trivially.
        For $(\balg_1( (\bar{z}'_j)_{j \geq m} ) , (\restr{w}{m})^{-1}\tau) \in R$, we compute as follows.
        By the definition of $w$, we have:
        \[
        \z((\restr{w}{m})^{-1}\tau)  =  \trig_\Z(\bar{z}'_m, (\restr{w}{m+1})^{-1}\tau )
        \]
        On the other hand, since $[\balg_0,\balg_1]$ is coherent, we have:
        \[
        \z(\balg_1( (\bar{z}'_j)_{j \geq m} )) = \trig_\Z(\bar{z}'_m, \balg_1( (\bar{z}'_j)_{j \geq m+1}))
        \]
        Since $( \balg_1( (\bar{z}'_j)_{j \geq m+1} , (\restr{w}{m+1})^{-1}\tau) \in R$ and the other subtrees are related by identity,
        the $F$-bisimulation condition holds.
    \end{proof}
\begin{lemma}
    \label{lem:encA-dom} 
We have: $\encA = \dom \circ \interpr{-}$. 
\end{lemma}
\begin{proof}
Recall that $\encA \colon (\A,\a) \to (T(\omega),\phi)$ and $\interpr{-}\colon (\A,\a) \to (\Z,\balg)$ are $(F+G)$-algebra morphisms, and $\dom \colon \Z \to T(\omega)$.
It suffices to prove that $\dom$ is an $(F+G)$-algebra morphism from $(\Z,\balg)$ to $(T(\omega),\phi)$,
since then $\dom \circ \interpr{-}$ is also an $(F+G)$-algebra morphism, hence by initiality of $(\A,\a)$,
it follows that  $\encA = \dom \circ \interpr{-}$. 

To prove that $\dom$ is an $(F+G)$-algebra morphism from $(\Z,\balg)$ to $(T(\omega),\phi)$,
we must prove:
\begin{enumerate}
\item For all $\bar{z} \in F\Z$, $\phi_0((F \dom)(\bar{z})) = \dom(\balg_0(\bar{z}))$.
\item For all $\bar{z} \in G\Z$, $\phi_1((G \dom)(\bar{z})) = \dom(\balg_1(\bar{z}))$.
\end{enumerate}
To prove item 1, let $\tau = (i, (\tau_j)_{j \in n_i}) := \balg_0(\bar{z})$. 
That is, the root of $\tau$ is labelled $i$, and the children of $\tau$
are $(\tau_j)_{j \in n_i}$.
Then we have,
$\phi_0((F\dom)(\bar{z})) = \phi_0((F\dom)(\z(\tau))) = \{\emptyword\} \cup \bigcup_{j \in n_i} j \dom(\tau_j) = \dom(\tau) = \dom(\balg_0(\z(\tau)))$,
where the last identity holds since $\balg_0=\z^{-1}$.

To prove item 2, let $\bar{z} = (\bar{z}'_j)_{j \in \omega} \in G\Z$.
By definition of $\phi_1$,
\begin{multline*}
    \phi_1((G \dom)(\bar{z})) = \phi_1((F'\dom)^\omega(\bar{z})) = 
    \bigcup_{n \in \omega} \restr{((d_{T(\omega)} \circ F'\dom)^\omega(\bar{z}))}{n} p((F'\dom)(\bar{z}'_n)).
\end{multline*}
First note that by naturality of $d$, $d_{T(\omega)} \circ F'\dom = d_\Z$.
Let $\tau := \balg_1(\bar{z})$. Then
$w := (d_{T(\omega)} \circ F'\dom)^\omega(\bar{z})$ is the infinite branch of $\tau$ encoded in $\bar{z}$.
We can decompose $\tree:= \dom(\tau)$ along $w$:
\[
 \tree= \Pref{w} \cup \bigcup_{n \in \omega} (\restr{w}{n})(\restr{w}{n})^{-1}t.
\]
We must then show that
\[
 \bigcup_{n \in \omega} (\restr{w}{n}) p((F'\dom)(\bar{z}'_n)) = \Pref{w} \cup \bigcup_{n \in \omega} (\restr{w}{n})(\restr{w}{n})^{-1}t.
\]

$(\subseteq)$: Let $u = (\restr{w}{n})v$ where $n \in \omega$ and $v \in p((F'\dom)(\bar{z}'_n))$. 
Assume that $\bar{z}'_n = (i,k, (\tau_j)_{j \in n_i\setminus \{k\}})$.
Then $(F'\dom)(\bar{z}'_n) = (i,k, (\dom(\tau_j))_{j \in n_i\setminus \{k\}})$.
If $v = \emptyword$ then $u = \restr{w}{n}  \in \Pref{w}$, hence
$u \in \dom(\tau)$.
If $v = j \dom(\tau_j)$ for some $j \in n_i\setminus \{k\}$ then
$u \in  (\restr{w}{n}) j \dom(\tau_j)$.
From \lemref{lem:inf-branch-decomp}, it follows that $\tau_j$ is the subtree of $\tau$ rooted at $ (\restr{w}{n})j$.
Hence $u \in \dom(\tau)$.

$(\supseteq)$:
If $u \in \Pref{w}$, then $u = \restr{w}{n}$ for some $n \in \omega$, and since $\emptyword \in p((F'\dom)(\bar{z}'_n))$ for all $n \in \omega$,
it follows that $u \in (\restr{w}{n}) p((F'\dom)(\bar{z}'_n))$.
Assume now that 
$u \in (\restr{w}{n})(\restr{w}{n})^{-1}\tree$ for $n \in \omega$,
i.e., $u = (\restr{w}{n})v$ for some $v \in (\restr{w}{n})^{-1}\tree$.
Assume further that $n$ is maximal, i.e., for all $m > n$,  $u \notin (\restr{w}{m})(\restr{w}{m})^{-1}\tree$,
and that $\bar{z}'_n = (i,k, (\tau_j)_{j \in n_i\setminus \{k\}})$. (If \emph{no} maximal $n$ exists, then it must be that $u \in \Pref{w}$.)
We must show that for some $j \in n_i\setminus \{k\}$, $v \in j \dom(\tau_j)$. 
By \lemref{lem:inf-branch-decomp}, 
$(\restr{w}{n})^{-1}\tree= \dom(\balg_1(\bar{z}'_j)_{j \geq n}) = \dom(\trig_\Z(\bar{z}'_n, \balg_1( (\bar{z}'_j)_{j \geq n+1})))$.
Since $n$ is maximal, by \lemref{lem:inf-branch-decomp}, $v \notin ({w}_{n+1})\dom(\balg_1((\bar{z}'_j)_{j \geq n+1}))$.
It follows that for some $j \in n_i\setminus \{k\}$, $v \in j \dom(\tau_j)$. Hence $v \in p((F'\dom)(\bar{z}'_n))$.
\end{proof}

We can now state and prove the result that connects the major rank of a normal term with the Cantor-Bendixson rank of the associated tree. This result further motivates our choice of normal terms as a natural one. (Note that \thmref{thm:CB} does not hold if $a$ is not normal.) 

    \begin{lemma}
    \label{lem:CBonF'}
    For $C \in F' T(\omega)$, $\CB{p(C)} = \sup\{\CB{\tree} \mid \tree\in \Base_{F'}(C)\}$.
    \end{lemma}
    \begin{proof}
        Say $C = (i,j,(\tree_k)_{k \ne j})$, then $p(C)=\{\epsilon\} \cup \bigcup_{k \ne j}k \tree_k$ and $\Base_{F'}(C) = \{t_k \mid k \ne j\}$. We now have
        \begin{equation*}
\CB{p(C)} = \CB{\{\epsilon\} \cup \bigcup_{k \ne j}k \tree_k} = \\
\sup \{\CB{t_k} \mid k \ne j\} = \sup \{\CB{\tree} \mid \tree\in \Base_{F'}(C)\}
        \end{equation*}
        where the second equality uses \lemref{lem:inf-br-subtree}.
    \end{proof}

\begin{theorem}
    \label{thm:CB}
For all $a \in \Normal$, $\encA(a)$ is thin and $\CB{\encA(a)} = \majrk(a)$.
\end{theorem}
\begin{proof}
    We prove the statement by induction on the structure of $a \in \Normal$.
    \begin{enumerate}
        \item $a = \a_0(i,(a_k)_{k \in \{0,\ldots,n_i-1\}}) \in \Branch$. Writing $\tree_k = \encA(a_k)$, the induction hypothesis gives $[\tree_k]$ is thin and $\CB{\tree_k} = \majrk(a_k)$ for $k \in \{0,\ldots,n_i-1\}$. We have:
        \begin{equation*}
            [\encA(a)]  =  [\{\epsilon\} \cup \bigcup\limits_{k \in \{0,\ldots,n_i-1\}} k \tree_k]
             =  \bigcup\limits_{k \in \{0,\ldots,n_i-1\}} k [\tree_k]
        \end{equation*}
Note that, by \lemref{lem:inf-br-subtree}, an infinite branch is isolated in $[\encA(a)]$ or in one of its derivatives iff its suffix is isolated in the respective $k[t_k]$ or the corresponding derivative. As a result, we have
        \begin{equation*}
            [\encA(a)]' = \bigcup\limits_{k \in \{0,\ldots,n_i-1\}} k [\tree_k]'
        \end{equation*}
        and so since each $[\tree_k]$ is thin, so is $[\encA(a)]$. We also have:
        \begin{multline*}
            \CB{\encA(a)} =  \sup\{\CB{\tree_k} \mid k \in \{0,\ldots,n_i-1\} \} \\
            = \sup \{\majrk(a_k) \mid k \in \{0,\ldots,n_i-1\}\} = \majrk(a).
        \end{multline*}

        \item $a = \a_1((\bar a_n')_{n \in \omega})\in \Stream$. We have $\majrk (a) = \alpha + 1$ where $\alpha := \sup \{ \majrk(b) \mid b \in \Base_{F'}(\bar a_n'), \,n \in \omega \}$. The induction hypothesis gives $\CB{\encA(b)} = \majrk(b)$ for all $b \in \Base_{F'}(\bar a_n')$ and $n\in \omega$. Writing $C_n := (F' \encA)(\bar a_n')$ and $w = (d_{T(\omega)}(C_n))_{n \in \omega}$ for the main branch of $\encA(a)$, the definition of $\encA$ gives
        \begin{equation*}
        \encA(a) = \bigcup\limits_{n \in \omega}\restr{w}{n} p(C_n)
        \end{equation*}
and therefore
  \begin{equation}
    \label{eqn:enca}
        [\encA(a)] = \{w\} \cup \bigcup\limits_{n \in \omega} \restr{w}{n} [p(C_n)].
        \end{equation}
    Note that, by \lemref{lem:inf-br-subtree}, an infinite branch different from $w$ is isolated in $[\encA(a)]$ or in one of its derivatives iff it is isolated in the respective $\restr{w}{n} [p(C_n)]$ or the corresponding derivative.         

We now have (using \lemref{lem:CBonF'} and the induction hypothesis):
\begin{multline*}
\CB{p(C_n)} = \sup\{\CB{\tree} \mid \tree\in \Base_{F'}(C_n)\} 
= \sup\{\CB{\tree} \mid \tree\in \Base_{F'}((F'\encA)(\bar a_n'))\} \\
= \sup\{\CB{\encA(b)} \mid b \in \Base_{F'}(\bar a_n') \} 
 = \sup \{ \majrk(b) \mid b \in \Base_{F'}(\bar a_n') \} \le \alpha
\end{multline*}

Using $[p(C_n)]^{(\alpha)} = \emptyset$, we obtain $[\encA]^{(\alpha)} \subseteq \{w\}$, so $[\encA(a)]^{(\alpha+1)} = \emptyset$ and $\CB{\encA(a)} \le \alpha+1$. 

To show $\CB{\encA(a)} \ge \alpha+1$, note that, since $a$ is normal and $\majrk(a) = \alpha+1$, 
        for each \emph{successor} ordinal $\beta < \alpha + 1$, for infinitely-many $n \in \omega$, there exists a normal term $b_n \in \Base_{F'}(\bar a_n')$
        with $\majrk(b_n) \ge \beta$. (If this was not the case, one could exhibit a representative for $\interpr{a}$ with major rank lower than $\beta$.) Using the inductive hypothesis we obtain, for each successor ordinal $\beta < \alpha + 1$, $\CB{p(C_n)} \ge \CB{\encA(b_n)} \ge \beta$ for infinitely-many $n\in\omega$. It then follows that $(\bigcup\limits_{n \in \omega} \restr{w}{n} [p(C_n)])^{(\beta)} \ne \emptyset$ for all successor ordinals $\beta < \alpha + 1$, and as a result, that $w$ is not an isolated branch in any of $[\encA(a)]^{(\beta)}$. In other words, $\CB{\encA(a)} \ge \alpha+1$. This concludes the proof also for the case $a \in \Stream$.
     \end{enumerate}
\end{proof}

As a result, in the case of polynomial functors, our notion of rank of a thin element (\defref{def:thinRankCoalg}) recovers the Cantor-Bendixson rank of the associated standard tree.
\begin{corollary}
\label{cor:ranks}
    For $\tau \in \Z$ with $\rk(\tau) = (r_{\mathrm{major}}, r_{\mathrm{minor}})$, we have $r_{\mathrm{major}} = \CB{dom(\tau)}$.
\end{corollary}


\section{Conclusion}
\paragraph*{Summary}
In this paper, we introduced the notion of a thin $F$-coalgebra for an analytic set functor $F$. To do this, we
introduced the notion of a path through a coalgebra for an analytic functor and defined thin coalgebras as those whose states give rise to at most countably many paths. As a first result we obtained a combinatorial characterisation of thin coalgebras in terms of counting cycles, which is verifiable in linear time (\propref{prop:thin-cycles}).

We proceeded with a syntactic characterisation of thin coalgebra behaviours. We defined a syntax of thin terms as an initial $(F+G)$-algebra and equipped this syntax with equivalent operational and denotational semantics. We showed that an element of the final $F$-coalgebra is thin precisely when it has a thin term representative (\thmref{thm:thinIFFrepresentable}). Furthermore, we established an inductive structure of thin behaviours (\corref{cor:thinImageAndQuotientIsomorphic}) by giving a sound and complete axiomatisation of thin term semantics by the coherence equation \eqref{eq:plugging}. In order to obtain these results, we developed a theory of normal thin terms with the crucial properties: Existence and Uniqueness of normal representatives (\thmref{thm:existenceOfNormalTerms,thm:uniquenessOfNormalTerms}, respectively), and Normalisation (\thmref{thm:normalisation}).

Finally, in the instance of polynomial functors, we showed that the rank of the normal representative of thin behaviours refines the Cantor-Bendixson rank of thin trees (\corref{cor:ranks}).

\paragraph*{Future Work}
We believe that the formulations of thin terms, ranks and normal terms should be investigated further. Given the prominence of induction on the rank in our proofs, it would be beneficial to have a more categorical definition of the major and minor rank. A natural approach is to try to express the ranks in terms of the initial sequence of $(\A, \a)$, instead of the current subterm-based definition. Perhaps this could be achieved with a different signature (i.e., functor) for $(\A, \a)$ and/or with a modified notion of normal terms. One idea\footnote{Due to Corina C\^irstea, personal communication.} is to define the $G$-functor over the category of $F$-algebras and embed the coherence equation into the functor.

We saw two negative results for the attempt to extend the thin coalgebra framework to the finitary power-set functor: failure of invariance under morphisms (\exref{ex:morphismPreservationFailure}) and failure of the axiomatisation by coherence (\exref{ex:powerset-failure}). This leads us to believe that one cannot develop a well-behaved theory of thin $F$-coalgebras over $\Set$ much beyond analytic functors $F$. Hence we would like to have a more general result about the failure of our inductive characterisation for thin coalgebras for non-analytic functors with derivatives. A possible approach would be to adapt \exref{ex:powerset-failure} to a general functor that does not satisfy \propref{prop:elemPropertiesOfDerivative} \labelcref{item:headInjectivityForPlugin} (this is the main elementary property that fails for the finitary power-set functor). In addition, it would be interesting to look for functors that satisfy the proposition but are not analytic.

It should be noted that Lehtinen and Lhote~\cite{LehtinenLohte2025} prove a collapse of the \emph{parity index hierarchy} for tree automata over thin trees in the setting of \emph{unranked unordered trees} -- the latter are instances of coalgebras for the power-set functor (with $\Sigma$-labelled edges). In that setting, the class of thin structures is not closed under bisimilarity, while automaton acceptance is invariant under bisimilarity. This indicates that their results could be extended to a larger (bisimilarity-closed) class of trees beyond thin trees. Interestingly, the authors introduce an alternative characterisation of the Cantor-Bendixson rank of a tree via so-called \emph{patterns}~\cite[Definitions~5,6]{LehtinenLohte2025}. As patterns are also definable on graphs, it would be worthwhile to compare the definition of ranks via patters to our coalgebra ranks from \defref{def:thinRankCoalg}.

Despite the negative results for the finitary power-set functor, it seems promising that the theory of thin coalgebras could be extended in a different direction: by considering base categories other than $\Set$. For instance, there exist generalisations of analytic functors over groupoids~\cite{kock2012} and presheaf categories~\cite{FioreAnalyticFunctorPresheaf}. One could look into whether the definition of the syntax and semantics of thin term behaviours is possible in those settings, and then attempt to prove the axiomatisation of the semantics. Note that the strategy of defining thin coalgebras via thin terms could be successful even if there do not exist any sensible notions of a path in a coalgebra.

\bibliographystyle{fundam}
\bibliography{references}

\end{document}